\documentclass[aps,prb,reprint,groupedaddress,amsmath,amssymb,floatfix]{revtex4-2}
\usepackage[T1]{fontenc}
\usepackage{mathtools}
\usepackage{amsthm}
\usepackage{graphicx}
\usepackage{tikz}
\usetikzlibrary{arrows.meta}
\usepackage{bm,braket,array}
\usepackage[all]{xy}
\usepackage{slashed}
\usepackage[colorlinks=true,citecolor=blue,linkcolor=blue,urlcolor=blue]{hyperref}
\graphicspath{{./}{./figs/}}

\let\OriginalBibitemNoStop\bibitemNoStop
\renewcommand{\bibitemNoStop}{\unskip\OriginalBibitemNoStop}

\newtheorem{thm}{Theorem}[section]
\newtheorem{prop}[thm]{Proposition}

\theoremstyle{definition}
\newtheorem{dfn}[thm]{Definition}
\theoremstyle{remark}
\newtheorem{rem}[thm]{Remark}

\newcommand{\im}{{\rm im\,}}

\newcommand{\Tr}{{\rm Tr\,}}

\newcommand{\ch}{{\rm ch\,}}

\newcommand{\sgn}{{\rm sgn\,}}
\newcommand{\p}{\partial}
\newcommand{\lto}{\longrightarrow}
\DeclareRobustCommand{\wt}{\widetilde}
\DeclareRobustCommand{\wh}{\widehat}
\newcommand{\coker}{{\rm Coker\,}}

\newcommand{\ua}{\uparrow}
\newcommand{\da}{\downarrow}
\newcommand{\s}{{\sigma}}

\newcommand{\G}{{\Gamma}}
\newcommand{\C}{\mathbb{C}}

\newcommand{\Q}{\mathbb{Q}}
\newcommand{\R}{\mathbb{R}}
\newcommand{\Z}{\mathbb{Z}}

\newcommand{\bx}{{\bm{x}}}

\newcommand{\bk}{{\bm{k}}}

\newcommand{\bp}{{\bm{p}}}

\begin{document}
\title{Lattice anomaly in free fermions}
\author{Ken Shiozaki}
\email{ken.shiozaki@yukawa.kyoto-u.ac.jp}
\affiliation{Center for Gravitational Physics and Quantum Information, Yukawa Institute for Theoretical Physics, Kyoto University, Kyoto 606-8502, Japan}
\date{\today}

\begin{abstract}
We study the classification of non-onsite quasilocal internal symmetries in $d$-dimensional free-fermion systems and their dynamical consequences for the ground state.
By characterizing non-onsite symmetries as onsite symmetries projected onto energetically isolated subspaces in standalone $d$-dimensional systems or detached boundary subspaces in $(d+1)$ dimensions, we derive an exact sequence relating the classification groups of gapped Hamiltonians and unitary transformations.
As a consequence of the exact sequence, when all symmetries commute with the single-particle Hamiltonian, any non-onsite symmetry is compatible with a trivial insulating state. 
By contrast, in the presence of a particle-hole-like or chiral-like symmetry that anticommutes with the Hamiltonian (including the antisymmetry condition in Majorana fermions), any nontrivial non-onsite internal symmetry forbids a trivial insulating state and enforces either a gapless or a nontrivial invertible gapped state.
Within this framework, we determine the classification and dynamical consequences of non-onsite symmetries across the ten Altland--Zirnbauer classes.
As an application, we show that under internal symmetries without charge conjugation, making the particle-number $U(1)$ symmetry non-onsite never detaches bulk-boundary spectral flow and cannot enforce gaplessness on a standalone free-fermion lattice.
\end{abstract}

\maketitle

\section{Introduction}

In quantum many-body systems on a discrete lattice, locality-preserving symmetry operators are defined as unitary transformations mapping local operators to local operators, called quantum cellular automata (QCAs)~\cite{Gross2012,Po2017,Fidkowski2019,FreedmanHastings2020,HaahFidkowskiHastings2023}.
In recent years, obstructions to making a QCA symmetry action onsite~\cite{ElseNayak2014,KapustinSopenko2025} (referred to as lattice anomalies~\cite{TuLongElse2025,CzajkaGeikoThorngren2025,ChavdaKobayashi2026}) have been shown to include symmetry classes specific to lattice systems that have no counterpart in 't~Hooft anomalies of continuum field theories~\cite{Shirley2025,TuLongElse2025,CzajkaGeikoThorngren2025,ChavdaKobayashi2026,JonesSopenkoThorngren2026}.
Let $G$ be a finite group and consider a QCA representation $U: G \to \mathrm{QCA}_d$.
Here $\mathrm{QCA}_d$ denotes the group of equivalence classes of QCAs on a $d$-dimensional lattice modulo adding auxiliary onsite degrees of freedom (ancillas) and deformations by finite-depth quantum circuits.
The group $\mathrm{QCA}_d$ itself has a nontrivial topological classification; for instance, in one-dimensional bosonic systems it is characterized by the Gross--Nesme--Vogts--Werner (GNVW) index valued in the multiplicative group $\Q_+$ of positive rational numbers, where $p/q \in \Q_+$ represents the ratio of right-moving to left-moving local Hilbert-space dimensions transported across a cut~\cite{Gross2012}.
When each $U(g)$ ($g \in G$) belongs to the trivial class as a $d$-dimensional QCA, one can define a truncation $U_A(g)$ to a $d$-dimensional disk $A$, which however need not obey the group multiplication law near the boundary $\p A$.
Indeed, the operator $\Omega_A(g,h)$ defined by $U_A(g) U_A(h) = \Omega_A(g,h) U_A(gh)$ gives a QCA supported near the $(d-1)$-dimensional boundary $\p A$, and if this defines a nontrivial $2$-cocycle in $\mathrm{QCA}_{d-1}$, there arises an obstruction to making the symmetry onsite that is specific to the lattice and absent in the continuum.
Furthermore, even when $\Omega_A(g,h)$ is trivial as a $(d-1)$-dimensional QCA, truncating it again to a $(d-1)$-dimensional disk $B$ inside $\p A$ inductively defines higher obstructions valued in $\mathrm{QCA}_{d-2}$, yielding a hierarchical classification of lattice anomalies down to zero-dimensional $U(1)$ phases $H^{d+2}(G, U(1))$~\cite{ElseNayak2014,KapustinSopenko2025,Shirley2025,TuLongElse2025,CzajkaGeikoThorngren2025,ChavdaKobayashi2026}.

One basic question about a symmetry is what dynamical consequences it imposes on the low-energy states and ground states of the system. 
In spin systems (bosonic systems with finite-dimensional local Hilbert spaces), lattice anomalies that become trivial in the continuum limit, such as the two-dimensional $H^2(G, \Q_+)$ obstruction, have been shown to be compatible with symmetric gapped Hamiltonians admitting a unique trivial product ground state, even though the symmetry can neither be made onsite nor gauged~\cite{Shirley2025,TuLongElse2025}.
Similarly, in particle-number-conserving $U(1)$-symmetric free-fermion systems, it was shown that a non-onsite symmetry is compatible with a trivial atomic insulator state~\cite{Shirley2025,TuLongElse2025,ChavdaKobayashi2026}.

However, the situation is different in fermionic systems. 
For example, a non-onsite $\Z_4^F$ quasilocal symmetry in two spatial dimensions can carry a lattice anomaly under which any symmetry-compatible invertible state has a half-integer chiral central charge $c_- \in \Z + 1/2$, forbidding a trivial insulating state~\cite{KobayashiInamuraShiozaki2026}.
Non-onsite symmetries of massless fermions also have a long history in lattice gauge theory~\cite{NielsenNinomiya1981,GinspargWilson1982,Kaplan1992,Neuberger1998,Luscher1998,Luscher1999}.
In overlap and Ginsparg--Wilson formulations on Euclidean spacetime lattices~\cite{GinspargWilson1982,Neuberger1998}, where $\psi$ and $\bar\psi$ are independent Grassmann fields, the action admits an exact non-onsite chiral symmetry that forbids mass terms~\cite{Luscher1998,Luscher1999,ClancyKaplanSingh2024}.
By contrast, in spatial lattice Hamiltonians on finite-dimensional local Hilbert spaces, implementing the chiral $U(1)$ symmetry of Weyl fermions in three spatial dimensions by finite-depth quantum circuits is ruled out~\cite{FidkowskiXu2023}, and any quantized quasilocal $U(1)$ free-fermion charge admits a symmetric gapped state~\cite{NielsenNinomiya1981,GioiaThorngren2026}.
On the Euclidean side, this no-go corresponds to a topological obstruction to reflection positivity in overlap Weyl fermions~\cite{LuShao2026b}.
Related Hamiltonian approaches to chiral and anomalous gapless fermions include unquantized Ginsparg--Wilson charges~\cite{CreutzHorvathNeuberger2002,HayataNakayamaYamamoto2023,GioiaThorngren2026,Singh2025}, non-Abelian Onsager algebras~\cite{ChatterjeePaceShao2025,GioiaThorngren2026}, and interacting models with auxiliary bosonic or rotor degrees of freedom~\cite{Metlitski2019,DharanikotaFidkowski2026,LuShao2026}.

The purpose of this paper is to establish a general theory of such ground-state constraints arising from lattice anomalies in free-fermion systems.
Our main result is that, when a non-onsite symmetry belongs to a nontrivial lattice-anomaly class, it is always stably compatible with a trivial atomic insulator state if all symmetries commute with the single-particle Hamiltonian. 
By contrast, if there is a particle-hole-like or chiral-like symmetry that anticommutes with the single-particle Hamiltonian (including the particle-hole symmetry originating from the redundancy of single-particle Bogoliubov--de Gennes (BdG) Hamiltonians in Majorana fermion systems), a trivial insulating state is forbidden, and the ground state is forced to be either gapless (corresponding to gapless-enforcing Lieb--Schultz--Mattis (LSM)-type constraints under lattice translation and crystalline symmetries~\cite{LiebSchultzMattis1961,Oshikawa2000,Hastings2004,Parameswaran2013,WatanabePoVishwanathZaletel2015,PoWatanabeJianZaletel2017,ShiozakiXiongGomi2023,ElseThorngren2020,YaoKobayashi2026}) or a nontrivial invertible gapped phase (LSM-type constraints that enforce a symmetry-protected nontrivial invertible gapped phase~\cite{PoWatanabeZaletelVishwanath2016,Lu2017,LuRanOshikawa2020,ShiozakiXiongGomi2023,ElseThorngren2020,JiangChengQiLu2021,YaoKobayashi2026,ChavdaKobayashi2026,KobayashiInamuraShiozaki2026,Shiozaki2026}).

The underlying physical picture of this paper is to realize a $d$-dimensional non-onsite symmetry on the boundary of an onsite-symmetric system in $(d+1)$ spatial dimensions via a nontrivial unitary transformation~\cite{ChenLiuWen2011,LevinGu2012,ChenGuLiuWen2013,ElseNayak2014,PotterWangMetlitskiVishwanath2017,LongElse2025,Shirley2025,TuLongElse2025,CzajkaGeikoThorngren2025,JonesSopenkoThorngren2026}.
From this viewpoint, a $d$-dimensional non-onsite symmetry is characterized by a $(d+1)$-dimensional quasilocal Gaussian unitary $V$ commuting with the onsite symmetries.
Acting on a trivial onsite-symmetric Hamiltonian $H_0$, $V$ yields a bulk Hamiltonian $H_V = V H_0 V^\dag$ that can be topologically nontrivial~\cite{GongGuaita2021}.
Because $V$ serves as a localized Wannier basis in the bulk, $H_V$ has no spectral flow between the boundary and bulk spectra~\cite{AltlandBrouwer2024}.
The boundary states can therefore be energetically detached from the bulk~\cite{PotterWangMetlitskiVishwanath2017,AltlandBrouwer2024,Nakamura2025,Shiozaki2024} to form a $d$-dimensional boundary Hilbert space ${\cal H}_{\rm bdy}$, onto which the $(d+1)$-dimensional onsite $G$ symmetry restricts.
Whenever ${\cal H}_{\rm bdy}$ admits a $d$-dimensional localized Wannier basis preserving a subgroup $G_0 \subset G$ regarded as strictly onsite, this restriction realizes a non-onsite $G$ symmetry on a standalone $d$-dimensional lattice.
In particular, since at least the trivial subgroup $\{1\} \subset G$ must be onsite, ${\cal H}_{\rm bdy}$ must have vanishing Chern numbers.

When the bulk Hamiltonian $H_V$ is nontrivial as a $(d+1)$-dimensional invertible phase, bulk-boundary correspondence protects the gaplessness of the boundary system ${\cal H}_{\rm bdy}$, yielding a gapless-enforcing LSM-type theorem.
On the other hand, when $H_V$ is trivial while the $(d+1)$-dimensional unitary $V$ is nontrivial, composing it with a symmetric adiabatic deformation from $H_V$ back to $H_0$ constructs an adiabatic cycle characterized by $V$.
Because of the triviality of the bulk, ${\cal H}_{\rm bdy}$ on the half-space boundary can split into a direct sum ${\cal H}_{\rm bdy}^+ \oplus {\cal H}_{\rm bdy}^-$ of unoccupied and occupied states. 
In the presence of a particle-hole-like or chiral-like symmetry the two subspaces are related by the symmetry, and the nontriviality of the bulk adiabatic cycle forces the occupied subspace ${\cal H}_{\rm bdy}^-$ into a nontrivial invertible phase, yielding an LSM-type theorem that enforces a nontrivial invertible phase.

Another consequence of our framework is a no-go result when the fermion particle-number symmetry $U(1)^F$ (or its finite subgroup $\Z_4^F$) itself is made non-onsite.
In arbitrary spatial dimensions, we show that for any finite internal fermionic symmetry group containing $\Z_4^F$ as a normal subgroup without charge-conjugating symmetries, relaxing $\Z_4^F$ from onsite to non-onsite cannot enforce gaplessness on a standalone free-fermion lattice.

The remainder of this paper is organized as follows.
In Sec.~\ref{sec:motivating_examples}, we examine concrete examples of enforced gaplessness and enforced nontrivial invertible phases. 
In Sec.~\ref{sec:strong_formulation} we formulate both mechanisms in a unified manner via a long exact sequence connecting Gaussian unitary groups and Gaussian state groups.
In Sec.~\ref{sec:examples}, we determine the lattice anomalies and their dynamical consequences across the ten Altland--Zirnbauer (AZ) classes, and prove the invariance of spectral flow under non-onsite $U(1)$ symmetries.
In Sec.~\ref{sec:rigorous}, we provide a rigorous real-space formulation via quasilocal operators without assuming translation symmetry.

\section{Motivating examples}
\label{sec:motivating_examples}

Before turning to the general framework, we examine two concrete examples on a translation-invariant two-dimensional ($d=2$) square lattice $\Lambda = \Z^2$ to illustrate the mechanisms by which a non-onsite symmetry enforces (i) a gapless state and (ii) a gapped nontrivial invertible phase.

\subsection{Gapless state enforced by a non-onsite chiral symmetry}
\label{subsec:motivating_gapless}

We first consider an example in which a unitary symmetry anticommuting with the single-particle Hamiltonian itself carries nontrivial topological number.
The standard Wilson--Dirac Hamiltonian
\begin{align}
  H_W(\bk) = \sin k_x\,\s_x + \sin k_y\,\s_y - (1 - \cos k_x - \cos k_y)\,\s_z
  \label{eq:Wilson_Dirac_2D}
\end{align}
has an energy gap over the entire torus $T^2$ and its flattened Hamiltonian 
\begin{align}
  \hat \gamma(\bk) := \sgn H_W(\bk) = \frac{H_W(\bk)}{\|H_W(\bk)\|}
  \label{eq:nononsite_chiral_2D}
\end{align}
is quasilocal in the real space and generates a $\Z_2$ symmetry satisfying $\hat \gamma^\dag = \hat \gamma$ and $\hat \gamma^2 = 1$.
The projections $P_\gamma^\pm = (1 \pm \hat \gamma)/2$ onto its eigenspaces carry first Chern numbers $\ch(P_\gamma^-) = +1$ and $\ch(P_\gamma^+) = -1$ (more generally, any integer $n \in \Z$ can be realized by stacking), and thus it realizes a nontrivial lattice anomaly that cannot be made onsite. 

Let us consider a quasilocal Hamiltonian $H$ satisfying the anticommutation condition by $\hat \gamma$: 
\begin{align}
  \hat \gamma H \hat \gamma^{-1} = -H.
  \label{eq:chiral_anticomm_2D}
\end{align}
This is a non-onsite chiral symmetry. 
Suppose that $H$ has a gap around $E = 0$.
Then the flattened Hamiltonian $Q := \sgn H$ is also a quasilocal and $\{Q, \hat \gamma\} = 0$ implies $Q P_\gamma^- Q^\dag = P_\gamma^+$.
That is, $Q$ gives an isomorphism between $\im P_\gamma^-$ and $\im P_\gamma^+$, so their Chern numbers must agree: 
\begin{align}
  \ch(P_\gamma^+) = \ch(P_\gamma^-).
\end{align}
On the other hand, since the Chern number of the total lattice system is zero, $\ch(P_\gamma^+) + \ch(P_\gamma^-) = 0$, which yields $\ch(P_\gamma^-) = 0$, contradicting $\ch(P_\gamma^-) \neq 0$.
Therefore, whenever $\ch(P_\gamma^-) \neq 0$, every quasilocal Hamiltonian $H$ satisfying Eq.~\eqref{eq:chiral_anticomm_2D} is necessarily gapless.

\begin{figure}[t]
  \centering
  \includegraphics[width=0.72\columnwidth]{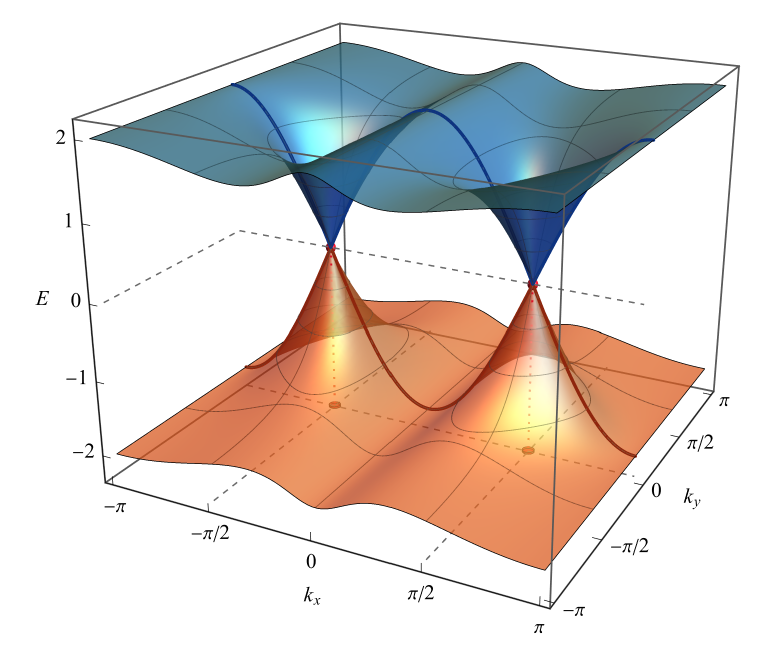}
  \caption{Example of the energy dispersion $E(\bk)$ of a Hamiltonian $H$ anticommuting with the non-onsite chiral symmetry $\hat \gamma$ in Eq.~\eqref{eq:nononsite_chiral_2D}.}
  \label{fig:chiral_dirac_cones}
\end{figure}

For instance, a symmetric Hamiltonian $H = i[\s_x, \hat \gamma]$ shows the band dispersion is plotted in Fig.~\ref{fig:chiral_dirac_cones}.
The appearance of two Dirac points is not accidental.
In a basis where $\hat \gamma = {\rm diag}(1,-1)$, the determinant of the off-diagonal block of $H$ gives a section of the line bundle $(\det\im P_\gamma^-)^* \otimes \det\im P_\gamma^+$, whose first Chern number is $\ch(P_\gamma^+) - \ch(P_\gamma^-) = -2$.
Accordingly, no Hamiltonian invertible throughout the Brillouin zone exists. 
The total vorticity of its gapless points is fixed to $-2$, producing two Dirac cones~\cite{Shiozaki2024}.

\subsection{Invertible phase enforced by a non-onsite unitary symmetry and particle-hole symmetry}
\label{subsec:motivating_gapped}

Next, we consider an example in which gapped symmetric Hamiltonians exist, yet every symmetric gapped ground state belongs to a nontrivial invertible phase~\cite{KobayashiInamuraShiozaki2026,Shiozaki2026}.
Again on a two-dimensional lattice, consider a projective representation of $G = \Z_2^U \times \Z_2^C$, generated by a unitary symmetry $\hat U$ and an antiunitary particle-hole symmetry $\hat C$, obeying
\begin{align}
  \hat U^2 = -1, \qquad \hat C^2 = +1, \qquad \hat C \hat U = \hat U \hat C.
  \label{eq:Z2U_Z2C_algebra}
\end{align}
The symmetry conditions on the single-particle Hamiltonian $H$ are
\begin{align}
  \hat U H \hat U^{-1} = +H, \qquad \hat C H \hat C^{-1} = -H.
  \label{eq:Z2U_Z2C_H}
\end{align}

From $\hat U^2 = -1$, one obtains a Hermitian unitary $i\hat U$ ($(i\hat U)^\dag = i\hat U$, $(i\hat U)^2 = 1$), and the projection $P_{iU}^- = (1 - i\hat U)/2$ onto its eigenvalue $-1$ (namely $\hat U = -i$) defines a Chern number $m := \ch(P_{iU}^-) \in \Z$.
Since $\hat C$ is antiunitary, $\hat C(i\hat U)\hat C^{-1} = -i\hat U$, i.e., $\hat C P_{iU}^- \hat C^{-1} = 1 - P_{iU}^-$.
%Because complex conjugation flips the Chern number, $\ch(1 - P_{iU}^-) = -\ch(P_{iU}^-) = -m$, so the Chern number of the total space vanishes automatically as $\ch(P_{iU}^-) + \ch(1 - P_{iU}^-) = 0$ for any $m \in \Z$.
Indeed, setting $\hat C = {\cal K}$ on a two-orbital square lattice and defining, for $m \in \Z$,
\begin{align}
  i\hat U(\bk) &:= \frac{\bm{d}(\bk)}{\|\bm{d}(\bk)\|} \cdot \bm{\s}, \notag\\
  \bm{d}(\bk) &= \big(\sin (m k_x),\; 1 - \cos (m k_x) - \cos k_y,\; -\sin k_y\big)
  \label{eq:Z4F_explicit_2D}
\end{align}
constructs a quasilocal symmetry action satisfying $\hat C(i\hat U(\bk))\hat C^{-1} = -i\hat U(-\bk)$ and $\ch(P_{iU}^-) = m$.
Since any onsite representation satisfies $\ch(P_{iU}^-) = 0$, $m \neq 0$ gives a nontrivial lattice anomaly.

In contrast to the previous example, a gapped quasilocal Hamiltonian satisfying Eq.~\eqref{eq:Z2U_Z2C_H} always exists: for instance, setting $H := +i\hat U$ immediately gives $H^2 = 1$ and satisfies Eq.~\eqref{eq:Z2U_Z2C_H}.
Given any $H$ satisfying Eq.~\eqref{eq:Z2U_Z2C_H}, assume that $H$ is gapped and write $\sgn H = 1 - 2 P_H^-$, where $P_H^-$ is the projection onto the occupied bands of $H$. 
From $[i\hat U, H] = 0$, we have $[P_{iU}^-, P_H^-] = 0$, and the composite Hermitian unitary operator $M := (i\hat U)\sgn H$ satisfies $M^2 = 1$ and
\begin{align}
  \hat C M \hat C^{-1} &= \big(\hat C(i\hat U)\hat C^{-1}\big)\big(\hat C(\sgn H)\hat C^{-1}\big) \notag\\
  &= (-i\hat U)(-\sgn H) = M.
\end{align}
Thus the eigenprojection $P_{iUH}^-$ defined by $M = 1 - 2 P_{iUH}^-$ is invariant under the antiunitary symmetry $\hat C$ with $\hat C^2 = +1$ (AZ class AI), $\hat C P_{iUH}^- \hat C^{-1} = P_{iUH}^-$, from which it follows that
\begin{align}
  \ch(P_{iUH}^-) = 0.
  \label{eq:ch_PiUH_zero}
\end{align}

Expanding $1 - 2 P_{iUH}^- = (1 - 2 P_{iU}^-)(1 - 2 P_H^-)$ gives $P_{iUH}^-$ as a sum of mutually orthogonal projections,
\begin{align}
  P_{iUH}^- &= P_{iU}^- + P_H^- - 2 P_{iU}^- P_H^- \notag\\
  &= P_{iU}^-(1 - P_H^-) \oplus (1 - P_{iU}^-) P_H^-.
\end{align}
Noting the decomposition $P_{iU}^- = P_{iU}^-(1 - P_H^-) \oplus P_{iU}^- P_H^-$, comparing the Chern numbers of both sides, and using Eq.~\eqref{eq:ch_PiUH_zero}, we obtain
\begin{align}
  \ch\!\big(P_H^{(-i)}\big) - \ch\!\big(P_H^{(+i)}\big) = \ch(P_{iU}^-).
  \label{eq:sector_Chern_diff}
\end{align}
Here we have written $P_H^{(i)} = P_H^- P_{iU}^-$ and $P_H^{(-i)} = P_H^- (1 - P_{iU}^-)$ for the projections decomposing the occupied space of $H$ into the eigenspaces of $iU = \pm i$.
In particular, the total Chern number of all occupied bands, $\ch(P_H^-) = \ch(P_H^{(-i)}) + \ch(P_H^{(+i)}) = m + 2\ch(P_H^{(+i)})$, obeys the parity constraint
\begin{align}
  \ch(P_H^-) \equiv \ch(P_{iU}^-) \pmod{2}.
  \label{eq:mod2_Chern_pinning}
\end{align}

Equations~\eqref{eq:sector_Chern_diff} and \eqref{eq:mod2_Chern_pinning} reveal two levels of nontriviality depending on the value of the lattice anomaly $m \in \Z$:
\begin{itemize}
  \item When $m$ is odd, Eq.~\eqref{eq:mod2_Chern_pinning} forces $\ch(P_H^-)$ to be odd.
  Consequently, the occupied bands carry a nonzero Chern number even after forgetting the commuting symmetry $\hat U$.
  \item When $m \neq 0$ is even, the Hamiltonian itself can become trivial once the $U$ symmetry is forgotten.
  Nevertheless, Eq.~\eqref{eq:sector_Chern_diff} imposes $\ch(P_H^{(-i)}) - \ch(P_H^{(+i)}) = m$ on every symmetric gapped Hamiltonian, so the occupied band $\im P_H^-$ can never admit a localized Wannier basis preserving the subgroup $G_+ = \Z_2^U$, and therefore belongs to a nontrivial invertible phase protected by $\Z_2^U$ symmetry.
\end{itemize}

In the next section, we construct a general theory determining when a gapless state is enforced and when a nontrivial invertible phase is enforced for arbitrary spatial dimensions and symmetry data.

\section{Classification and dynamical consequences of non-onsite symmetries}
\label{sec:strong_formulation}

In this section, we formulate the classification of non-onsite symmetries and their dynamical consequences in free-fermion systems only on strong phases, modulo weak phases arising from stacks of lower-dimensional phases. 
In this section, we focus on the physical interpretation and leave the technical details to Sec.~\ref{sec:rigorous}. 

\subsection{Symmetry data and classification groups}

We begin by introducing the symmetry data and classification groups of strong phases.
Let $G$ be a finite group, $\phi: G \to \{\pm 1\}$ a homomorphism specifying whether $g \in G$ acts unitarily ($\phi_g = +1$) or antiunitarily ($\phi_g = -1$), and $z \in Z^2(G, U(1)_\phi)$ a $2$-cocycle, where $U(1)_\phi$ is the $G$-module with left action $g \cdot \alpha = \alpha^{\phi_g}$ ($\alpha \in U(1)$).

On the single-particle Hilbert space over a $d$-dimensional lattice $\Lambda$, let $\Pi_x$ denote the orthogonal projection onto site $x \in \Lambda$.
All operators $X$ considered in this paper are at most quasilocal, meaning that $\| \Pi_x X \Pi_y \| \leq C e^{-\|x-y\|/\xi}$ holds for site-independent constants $C, \xi > 0$.
Operators $X_0$ satisfying $[\Pi_x, X_0] = 0$ for all sites $x \in \Lambda$ are called onsite operators. 
Below we attach a subscript $0$ to onsite operators to distinguish them from quasilocal operators.

A quasilocal internal $G$-symmetry action on the single-particle Hilbert space is given as a $z$-projective representation
\begin{align}
  \hat g \hat h = z(g,h) \widehat{gh}, \qquad g,h \in G.
\end{align}
Fixing a local basis, each operator is written as $\hat g = u_g {\cal K}^{(1-\phi_g)/2}$ in terms of complex conjugation ${\cal K}$ and a quasilocal unitary operator $u_g$.
To describe particle-hole-like and chiral-like symmetries anticommuting with the single-particle Hamiltonian, we introduce a homomorphism $c: G \to \{\pm 1\}$ and define the normal subgroup $G_+ := \ker c = \{g \in G \mid c_g = +1\}$~\cite{FreedMoore2013}.
We say that a quasilocal unitary operator $V$ is $G$-symmetric and that a quasilocal Hamiltonian $H$ is $(G,c)$-symmetric if
\begin{align}
  \hat g V \hat g^{-1} = V, \qquad
  \hat g H \hat g^{-1} = c_g H \qquad (g \in G),
  \label{eq:sym_V_H}
\end{align}
respectively.
When $c_g \equiv +1$ (i.e., $\hat g H \hat g^{-1} = H$), we simply say that $H$ is $G$-symmetric.
Note that the homomorphism $c$ enters only the symmetry condition on the Hamiltonian and is not part of the data $(G, \phi, z)$. 

For a gapped Hamiltonian $H$, we denote by $\sgn H = H/\sqrt{H^2}$ the flattened Hamiltonian and by $P^+$ and $P^-$ the orthogonal projections onto the unoccupied and occupied states of $H$, respectively, so that $\sgn H = P^+ - P^-$.

Following the notation of Ref.~\cite{GongGuaita2021}, we introduce the classification groups of strong gapped phases in $d$ spatial dimensions under an onsite symmetry $\hat g_0$. 
%(Abelian groups of stable equivalence classes modulo adding onsite auxiliary systems, symmetry- and gap-preserving continuous deformations, and stacks of lower-dimensional phases).
We denote by $\mathrm{fGS}_{(G,c)}^d$ (fermionic Gaussian states) the classification group of $(G,c)$-symmetric gapped Hamiltonians $H$ satisfying Eq.~\eqref{eq:sym_V_H} with $\hat g = \hat g_0$ modulo weak phases. 
In particular, we write $\mathrm{fGS}_G^d := \mathrm{fGS}_{(G,1)}^d$ when $c_g \equiv +1$, and $\mathrm{fGS}_{G_+}^d$ when the symmetry is restricted to the subgroup $G_+$.
When no symmetry with $c_g = -1$ is present, elements of $\mathrm{fGS}_G^d$ are equivalently represented by orthogonal projections $P$ on the Hilbert space satisfying the $G$ symmetry
\begin{align}
  \hat g P \hat g^{-1} = P \qquad (g \in G).
\end{align}
This projection representation is related to the Hamiltonian representation via $P = (1 - \sgn H)/2$.
Similarly, we denote by $\mathrm{fGU}_G^d$ (fermionic Gaussian unitaries) the classification group of quasilocal unitary operators $V$ commuting with the onsite symmetry $\hat g_0$ ($\hat g_0 V \hat g_0^{-1} = V$) modulo untiaries given by stacking lower-dimensional ones.

\subsection{Homomorphisms and the long exact sequence}
\label{subsec:exact_sequence}

There are four physically natural homomorphisms among the classification groups $\mathrm{fGS}_{(G,c)}^d$, $\mathrm{fGS}_{G_+}^d$, $\mathrm{fGS}_G^d$, and $\mathrm{fGU}_G^{d+1}$:
\begin{enumerate}
  \item \emph{State-generation map $\pi: \mathrm{fGU}_G^{d+1} \to \mathrm{fGS}_{(G,c)}^{d+1}$}~\cite{GongGuaita2021}.

  Fixing a $(d+1)$-dimensional onsite-symmetric reference Hamiltonian $H_0 = P_0^+ - P_0^-$ satisfying $\hat g_0 H_0 \hat g_0^{-1} = c_g H_0$, for any $G$-symmetric quasilocal unitary $V$ the operator $H_V := V H_0 V^\dag$ again defines a $(G,c)$-symmetric gapped Hamiltonian.
  The assignment $[V] \mapsto [H_V]$ defines the homomorphism $\pi$.

  \item \emph{Forgetful map $f_c: \mathrm{fGS}_{(G,c)}^d \to \mathrm{fGS}_{G_+}^d$}~\cite{Shiozaki2024}.

  This map forgets the symmetries with $c_g = -1$ anticommuting with the Hamiltonian and retains only the commuting subgroup $G_+ = \ker c$, sending $[H] \mapsto [P^-]$.

  \item \emph{Boundary map $\p: \mathrm{fGU}_G^{d+1} \xrightarrow{\sim} \mathrm{fGS}_G^d$}.

  Let $x_{d+1} \in \Z$ be the $(d+1)$th coordinate of the $(d+1)$-dimensional lattice, and let $\Pi_{\geq R} := \sum_{x_{d+1}\geq R}\Pi_x$ be the projection onto the half-space $x_{d+1} \geq R$.
  For $R$ much larger than the localization length $\xi$ of a quasilocal unitary $V$, the self-adjoint operator
  \begin{align}
    \tilde P_{\rm bdy} := \Pi_{\geq 0} - V \Pi_{\geq R} V^\dag
    \label{eq:Pbdy_def}
  \end{align}
  is exponentially localized near $x_{d+1} = 0$ with range $R$ and is close to an  orthogonal projection as it is bounded as $\|(\tilde P_{\rm bdy})^2 - \tilde P_{\rm bdy}\| \leq \mathrm{poly}(R)\, e^{- R/\xi}$.
  Consequently, the spectrum of $\tilde P_{\rm bdy}$ develops a gap around $1/2$ and accumulates near $1$ and $0$, allowing one to define a $G$-symmetric orthogonal projection $P_{\rm bdy}$ ($\hat g_0 P_{\rm bdy} \hat g_0^{-1} = P_{\rm bdy}$) onto the eigenspace near $1$.
  %\footnote{As another standard construction, the same map $\p$ is defined by the index of the compression to the half-space (Toeplitz operator) $T_V := \Pi_{\geq 0} V \Pi_{\geq 0}$~\cite{KellendonkRichterSchulzBaldes2002,Kitaev2006,ProdanSchulzBaldes2016,Kubota2017,AlldridgeMaxZirnbauer2020}. Specifically, in a translation-invariant system, $T_V(\bk_\parallel)$ forms a family of Fredholm operators on the one-dimensional half-space labeled by the boundary-parallel momentum $\bk_\parallel \in T^d$, and its family index $-\operatorname{Ind}(T_V) = [\operatorname{coker} T_V] - [\ker T_V]$ gives $\p([V]) \in \mathrm{fGS}_G^d$.}.

  Conversely, for a $d$-dimensional $G$-symmetric projection $P$, using the right-shift operator $\hat S$ along $x_{d+1}$ ($\hat S\ket{x_{d+1}} = \ket{x_{d+1}+1}$), the unitary
  \begin{align}
    U(P) := (1 - P) \otimes 1 + P \otimes \hat S
    \label{eq:SSH_unitary}
  \end{align}
  satisfies $\Pi_{\geq 0} - U(P)\Pi_{\geq 0}U(P)^\dag = P \otimes \ket{0}\bra{0}$ and gives the inverse map $\p^{-1}$.

  \item \emph{Induction map $\iota: \mathrm{fGS}_{G_+}^d \to \mathrm{fGS}_G^d$ (when $G_+ \subsetneq G$)}.

  Fixing an element $\gamma \in G \setminus G_+$ with $c_\gamma = -1$, forming the direct sum $P \oplus \hat\gamma_0 P \hat\gamma_0^{-1}$ of a $G_+$-symmetric $d$-dimensional projection $P$ with its $\gamma$-conjugate partner induces a class $\iota([P]) \in \mathrm{fGS}_G^d$ symmetric under the full group $G$.
\end{enumerate}

Putting these maps together, for $G_+ \subsetneq G$, we obtain the following commutative diagram and long exact sequence (proved in Sec.~\ref{sec:rigorous}):
\begin{widetext}
\begin{align}
  \xymatrix@C=2.4em@R=2.2em{
    \ar[r] & \mathrm{fGS}_{(G,c)}^d \ar[r]^-{f_c} &
    \mathrm{fGS}_{G_+}^d \ar[r]^-{\p^{-1}\circ\iota} \ar[dr]_-{\iota} &
    \mathrm{fGU}_G^{d+1} \ar[r]^-{\pi} \ar[d]^-{\p}_-{\wr} &
    \mathrm{fGS}_{(G,c)}^{d+1} \ar[r]^-{f_c} &
    \mathrm{fGS}_{G_+}^{d+1} \ar[r] & \\
    & & & \mathrm{fGS}_G^d & & &
  }
  \label{eq:5term_exact}
\end{align}
\end{widetext}
Below, we unpack the physical meaning and dynamical consequences that follow from this exact sequence.

Note that the long exact sequence~\eqref{eq:5term_exact} itself also holds trivially when $G_+ = G$, by taking $\pi$ to be the zero map and $f_c$ and $\iota$ to be the identity maps.

\subsection{Wannierizability, detachability, disentanglability, and lattice anomalies}
\label{subsec:triality_anomaly}

First, exactness of Eq.~\eqref{eq:5term_exact} at $\mathrm{fGS}_{(G,c)}^{d+1}$,
\begin{align}
  \im \pi = \ker f_c \;\subset\; \mathrm{fGS}_{(G,c)}^{d+1},
  \label{eq:triality}
\end{align}
expresses the equivalence of three concepts in the $(d+1)$-dimensional bulk:
\begin{itemize}
  \item Disentanglability~\cite{GongGuaita2021},
  \item Wannierizability~\cite{AltlandBrouwer2024,Nakamura2025,Shiozaki2024},
  \item Detachability~\cite{PotterWangMetlitskiVishwanath2017,AltlandBrouwer2024,Nakamura2025,Shiozaki2024}.
\end{itemize}

First, $[H] \in \im\pi$ means that $[H] = [V H_0 V^\dag]$ holds for an onsite $(G,c)$-symmetric Hamiltonian $H_0 = P_0^+ - P_0^-$ and a $G$-symmetric quasilocal unitary $V \in \mathrm{fGU}_G^{d+1}$ ($\hat g_0 V \hat g_0^{-1} = V$).
In other words, it admits a representative that can be disentangled into an onsite insulating state by a symmetric Gaussian unitary (\emph{disentanglability}~\cite{GongGuaita2021}).

Second, $[H] \in \ker f_c$ means that upon forgetting the $c_g = -1$ symmetries, the topological obstructions of the occupied {\it and} unoccupied states vanish so that each admits a $G_+$-symmetric localized Wannier basis up to stable equivalence (\emph{Wannierizability}~\cite{AltlandBrouwer2024,Nakamura2025,Shiozaki2024}).
Indeed, in $H_V = V H_0 V^\dag$, the operator $W_- := V P_0^-$ maps the onsite orbitals of $P_0^-$ onto an occupied Wannier basis.
Conversely, if one can find a $G_+$-symmetric quasilocal partial isometry $W_-$ ($W_-^\dag W_- = P_0^-$, $W_- W_-^\dag = P^-$, $\hat g_0 W_- \hat g_0^{-1} = W_-$ for $g \in G_+$) from the negative projection $P_0^-$ of an onsite $(G,c)$-symmetric reference $H_0 = P_0^+ - P_0^-$ (with $P_0^+ = \hat\gamma_0 P_0^- \hat\gamma_0^{-1}$ for a representative $\gamma \in G \setminus G_+$) to $P^-$, then setting
\begin{align}
  V := \hat\gamma_0 W_- \hat\gamma_0^{-1} + W_-
\end{align}
immediately yields a disentangler $V \in \mathrm{fGU}_G^{d+1}$ satisfying $\hat g_0 V \hat g_0^{-1} = V$ ($g \in G$) and $V H_0 V^\dag = \sgn H$.

Third, Wannierizability is known to be equivalent to detachability, namely the spectral separation of boundary states from the bulk spectrum~\cite{AltlandBrouwer2024,Nakamura2025,Shiozaki2024}.
Indeed, when the occupied and unoccupied states of the $(d+1)$-dimensional bulk are Wannierizable while preserving $G_+$ symmetry, open-boundary conditions in the original basis can be viewed as a particular boundary condition in the Wannier basis.
In the Wannier basis, in-gap states may appear, but no stable spectral flow of boundary states exists~\cite{AltlandBrouwer2024}.
Moreover, any in-gap states that appear are pinned within the gap by the $\gamma$ symmetry.

Let $P_{\rm ingap}$ denote the projection onto the detached in-gap boundary states of $H_V = V H_0 V^\dag$ on the half-space $x_{d+1} \geq 0$.
Terminating $H_V$ by keeping the interior Wannier states $\im(V \Pi_{\geq R} V^\dag)$ at the bulk energies $\pm 1$ and leaving the remaining boundary states in the gap gives $[P_{\rm ingap}] = [P_{\rm bdy}]$ for $P_{\rm bdy}$ in Eq.~\eqref{eq:Pbdy_def}.
Changing symmetric boundary terms near $x_{d+1} = 0$ can shift $[P_{\rm ingap}]$ by $\im\iota$, by moving $\gamma$-paired boundary states into or out of the bulk spectrum.
Restricting the $(d+1)$-dimensional onsite symmetry $\hat g_0$ onto ${\cal H}_{\rm bdy} := \im P_{\rm bdy}$ realizes a $d$-dimensional symmetry action $\hat g := P_{\rm bdy} \hat g_0 P_{\rm bdy}$, which can be non-onsite.

By the isomorphism $\p: \mathrm{fGU}_G^{d+1} \xrightarrow{\sim} \mathrm{fGS}_G^d$, such boundary symmetry actions are classified by $\mathrm{fGU}_G^{d+1} \cong \mathrm{fGS}_G^d$.
Here we distinguish a realization on the boundary of a $(d+1)$-dimensional bulk from a realization in a standalone $d$-dimensional lattice system.

\paragraph{Boundary of a \texorpdfstring{$(d+1)$}{(d+1)}-dimensional bulk.}
On the boundary of a $(d+1)$-dimensional half-space, ${\cal H}_{\rm bdy} = \im P_{\rm bdy}$ is embedded in a $(d+1)$-dimensional bulk lattice on which the entire symmetry group $G$ acts onsite.
Hence ${\cal H}_{\rm bdy}$ itself need not admit a $d$-dimensional localized Wannier basis, and every element of $\mathrm{fGS}_G^d \cong \mathrm{fGU}_G^{d+1}$ can be realized on the boundary.
For instance, in $d = 2$, ${\cal H}_{\rm bdy}$ can carry a nonzero Chern number on the surface of a three-dimensional chiral-symmetric topological insulator~\cite{PotterWangMetlitskiVishwanath2017,AltlandBrouwer2024}.

\paragraph{Standalone \texorpdfstring{$d$}{d}-dimensional lattice system.}
By contrast, realizing the system on a standalone $d$-dimensional lattice without a parent bulk requires ${\cal H}_{\rm bdy}$ itself to admit a $d$-dimensional localized Wannier basis.
Moreover, which subgroup $G_0 \subset G$ acts onsite in this $d$-dimensional basis enters as part of the physical setup.
For particle-number-conserving complex fermions where all symmetries in $G$ may be non-onsite, one takes the trivial subgroup $G_0 = \{1\}$; Wannierizability as a $d$-dimensional complex lattice still requires the class in $\mathrm{fGS}_{\{1\}}^d$, such as the Chern number in even dimensions, to vanish.
For Majorana fermions or BdG Hamiltonians, the antiunitary particle-hole symmetry $\hat C$ with $\hat C^2 = +1$ arises from the redundancy of the single-particle description and must remain onsite, corresponding to $G_0 = \Z_2^C$.
Here, although $\hat C$ anticommutes with the Hamiltonian, it commutes with the subspace projection $P_{\rm bdy}$, so $\mathrm{fGS}_{\Z_2^C}^d = \mathrm{fGS}_{(\Z_2^C, 1)}^d$ classifies $\hat C$-invariant projections.
More generally, one may choose a larger subgroup $G_0 \subset G$ when specific physical symmetries, such as time reversal $G_0 = \Z_2^T$, are kept onsite.

The subspace ${\cal H}_{\rm bdy} = \im P_{\rm bdy}$ admits a $d$-dimensional localized Wannier basis with $G_0$ acting onsite upon forgetting $G \setminus G_0$ if and only if $[P_{\rm bdy}]$ lies in the kernel of the forgetful map $f_{G \to G_0}: \mathrm{fGS}_G^d \to \mathrm{fGS}_{G_0}^d$.
Accordingly, the lattice-anomaly classification group of standalone $d$-dimensional free fermions with onsite subgroup $G_0 \subset G$ is given by
\begin{align}
  &\mathrm{Anom}_{\rm lat}^d(G \mid G_0; \phi, z) \notag\\
  &\;\cong\;
  \wt{\mathrm{fGS}}_{G \mid G_0}^d
  := \ker\!\left(f_{G \to G_0}: \mathrm{fGS}_G^d \to \mathrm{fGS}_{G_0}^d\right) \notag\\
  &\;\cong\; \wt{\mathrm{fGU}}_{G \mid G_0}^{d+1}
  := \ker\!\left(f_{G \to G_0}: \mathrm{fGU}_G^{d+1} \to \mathrm{fGU}_{G_0}^{d+1}\right).
  \label{eq:lattice_anomaly_group}
\end{align}
When $G_0 = \{1\}$, we abbreviate $\mathrm{Anom}_{\rm lat}^d(G,\phi,z) := \mathrm{Anom}_{\rm lat}^d(G \mid \{1\}; \phi, z)$, $\wt{\mathrm{fGS}}_G^d := \wt{\mathrm{fGS}}_{G \mid \{1\}}^d$, and $f_G := f_{G \to \{1\}}$.
This is the free-fermion counterpart of the characterization of $d$-dimensional many-body lattice anomalies by $(d+1)$-dimensional unitaries~\cite{Shirley2025,TuLongElse2025,CzajkaGeikoThorngren2025,ChavdaKobayashi2026,JonesSopenkoThorngren2026}.

\subsection{Dynamical consequences: Enforced gaplessness and enforced invertible phases}
\label{subsec:dynamical_consequences}

We now determine what ground states a $d$-dimensional Hamiltonian $H$ satisfying $(G,c)$ symmetry under the action $\hat g = \hat g_0|_{\im P}$ can realize on the Hilbert space ${\cal H} = \im P$ defined by a nontrivial projection $[P] \neq 0 \in \mathrm{fGS}_G^d$ on a $d$-dimensional lattice.
The outcome splits depending on whether $G_+ = G$ or $G_+ \subsetneq G$.

The discussion below applies equally when $f_{G \to G_0}([P]) \neq 0 \in \mathrm{fGS}_{G_0}^d$, i.e., for a general detached boundary subspace ${\cal H} = \im P$ admitting no $G_0$-onsite localized basis.

\paragraph{When all symmetries commute with the Hamiltonian (\texorpdfstring{$G_+ = G$}{G+ = G}, i.e., \texorpdfstring{$c_g \equiv +1$}{cg = +1}).}
In this case, no symmetry exchanges the occupied and unoccupied subspaces.
Given any nontrivial lattice anomaly $[P] \in \wt{\mathrm{fGS}}_{G \mid G_0}^d$, the trivial Hamiltonian $H = +1$ leaving all states in ${\cal H}$ unoccupied commutes with every non-onsite symmetry $\hat g$ and has the zero-particle vacuum as a symmetric gapped ground state~\cite{Shirley2025}.
Hence, when $c_g \equiv +1$, every free-fermion lattice anomaly is stably compatible with a trivial insulating state.

\paragraph{When anticommuting symmetries are present (\texorpdfstring{$G_+ \subsetneq G$}{G+ != G}, i.e., \texorpdfstring{$\exists \gamma \in G,\ c_\gamma = -1$}{exists gamma in G, c_gamma = -1}).}
In this case, $\hat\gamma$ maps the occupied subspace $\im P^-$ and unoccupied subspace $\im P^+$ of $H$ bijectively onto each other ($\hat\gamma P^- \hat\gamma^{-1} = P^+$).
If ${\cal H}$ admitted a $(G,c)$-symmetric gapped Hamiltonian whose occupied states were $G_+$-Wannierizable, combining the occupied Wannier basis with its image under $\hat\gamma$ would yield a localized basis of the entire space ${\cal H}$ on which the full group $G$ acts onsite, implying $[P] = 0$.
By contraposition, whenever $[P] \neq 0$, all $G_+$-Wannierizable symmetric gapped ground states (trivial insulating states) are forbidden.
Thus, for any onsite subgroup $G_0 \subset G$ (including $G_0 = \Z_2^C$ in Majorana systems, where $c|_{G_0} \not\equiv +1$), a nontrivial lattice anomaly $[P] \neq 0 \in \wt{\mathrm{fGS}}_{G \mid G_0}^d$ necessarily yields a nontrivial dynamical consequence.

Furthermore, by the exact sequence~\eqref{eq:5term_exact}, $\mathrm{fGS}_G^d$ sits in the short exact sequence
\begin{align}
  0 \lto \im\iota \lto \mathrm{fGS}_G^{d} \xrightarrow{\;\pi \circ \p^{-1}\;} \im\pi \lto 0, 
  \label{eq:SES_anomaly}
\end{align}
which is not split in general, and the dynamical consequences imposed by $[P] \neq 0$ fall into two types:

\begin{itemize}
  \item \emph{Enforced gaplessness ($[P] \notin \im\iota$, i.e., $(\pi \circ \p^{-1})([P]) \neq 0$)}:
  If a $(G,c)$-symmetric gapped Hamiltonian $H$ was present on ${\cal H} = \im P$, then $P = P^+ \oplus P^-$ and $P^+ = \hat\gamma P^- \hat\gamma^{-1}$ would give $[P] = \iota([P^-]) \in \im\iota$, a contradiction.
  Every $(G,c)$-symmetric Hamiltonian on ${\cal H}$ is therefore gapless.
  From the $(d+1)$-dimensional perspective ($[V] = \p^{-1}([P])$), this corresponds to the bulk Hamiltonian $H_V = V H_0 V^\dag$ belonging to a nontrivial $(G,c)$-symmetric topological phase ($\pi([V]) \neq 0$) whose anomalous boundary states cannot be gapped.

  \item \emph{Enforced nontrivial invertible phase ($0 \neq [P] \in \im\iota$, i.e., $(\pi \circ \p^{-1})([P]) = 0$)}:
  Since $[P] \in \im\iota$, a representative ${\cal H} = \im P$ splits into a $G_+$-symmetric subspace $\im P^-$ and its $\gamma$-partner $\im P^+ = \hat\gamma(\im P^-)$, so $H = P^+ - P^-$ gives a $(G,c)$-symmetric gapped Hamiltonian.
  For any $(G,c)$-symmetric gapped Hamiltonian on ${\cal H}$, its occupied projection $P^-$ satisfies $\iota([P^-]) = [P]$.
  Because $[P] \neq 0$, we must have $[P^-] \neq 0 \in \mathrm{fGS}_{G_+}^d$, meaning that every symmetric gapped ground state belongs to a nontrivial $d$-dimensional $G_+$-symmetric invertible phase.
  Moreover, since $\ker\iota = \im f_c$ by Eq.~\eqref{eq:5term_exact}, stacking an onsite-symmetric $(G,c)$ gapped state shifts $[P^-]$ by $\im f_c$, so $[P^-]$ is uniquely determined in the quotient
  \begin{align}
    \coker f_c \;=\; \mathrm{fGS}_{G_+}^d / \im f_c \;\cong\; \im\iota.
    \label{eq:coset_pinning}
  \end{align}
\end{itemize}

In particular, upon restricting to the lattice-anomaly group $\wt{\mathrm{fGS}}_{G \mid G_0}^d = \ker f_{G \to G_0}$ in Eq.~\eqref{eq:lattice_anomaly_group}, enforced invertible phases are classified by the subgroup $\im\iota \cap \wt{\mathrm{fGS}}_{G \mid G_0}^d$, and enforced gaplessness is classified by the quotient image $(\pi \circ \p^{-1})(\wt{\mathrm{fGS}}_{G \mid G_0}^d) \subset \ker f_c$.

\section{Computational method and examples}
\label{sec:examples}

\subsection{Computing the homomorphisms}
\label{subsec:calc_method}

Here we describe a systematic method for computing the classification groups and homomorphisms $\iota$, $\pi \circ \p^{-1}$, and $f_c$ appearing in Eqs.~\eqref{eq:5term_exact} and \eqref{eq:SES_anomaly}, as well as the forgetful map $f_{G \to G_0}$ imposing the full-lattice condition, by reducing them to extension problems for Dirac Hamiltonians and Clifford algebra representations~\cite{Kitaev2009,Ryu2010,MorimotoFurusaki2013}.
The key idea is to start from the $(d+1)$-dimensional classification group $\mathrm{fGS}_{(G,c)}^{d+1}$, impose a chiral symmetry $\Sigma$ and a $\Z_2$ symmetry $Z$ step by step to realize $\mathrm{fGU}_G^{d+1} \cong \mathrm{fGS}_G^d$ and $\mathrm{fGS}_{G_+}^d$, and thereby compute all homomorphisms as symmetry-forgetting maps.

First, the starting group $\mathrm{fGS}_{(G,c)}^{d+1}$ is formulated via a $(d+1)$-dimensional Dirac Hamiltonian
\begin{align}
  H(\bk) &= \sum_{i=1}^{d+1} k_i \gamma_i + m \G_0, \notag\\
  \{\gamma_i, \gamma_j\} &= 2\delta_{ij}, \quad \{\gamma_i, \G_0\} = 0, \quad \G_0^2 = 1,
  \label{eq:Dirac_fGS_d1}
\end{align}
subject to the symmetry condition $\hat g H(\bk) \hat g^{-1} = c_g H(\phi_g \bk)$, namely as the extension problem for the mass term $\G_0$ under the Clifford-generator relations
\begin{align}
  \hat g \gamma_i \hat g^{-1} &= \phi_g c_g \gamma_i \quad (i = 1, \dots, d+1), \notag\\
  \hat g \G_0 \hat g^{-1} &= c_g \G_0 \quad (g \in G).
  \label{eq:Clifford_fGS_d1}
\end{align}
Denoting the space of mass terms $\G_0$ (the classifying space) by ${\cal M}_0$, its connected components relative to a reference $\G_0^{\rm ref}$ give $\pi_0({\cal M}_0) = \mathrm{fGS}_{(G,c)}^{d+1}$.
In particular, the forgetful map $f_c: \mathrm{fGS}_{(G,c)}^{d+1} \to \mathrm{fGS}_{G_+}^{d+1}$ dropping the $c_g = -1$ symmetries $G \setminus G_+$ is obtained by restricting the symmetry $G \to G_+$~\cite{Shiozaki2024}.

In the first step, we impose on $H(\bk)$ an additional unitary chiral symmetry $\Sigma$ ($\Sigma^\dag = \Sigma$, $\Sigma^2 = 1$) commuting with $G$,
\begin{align}
  \Sigma H(\bk) \Sigma^{-1} = -H(\bk), \qquad
  \hat g \Sigma = \Sigma \hat g \quad (g \in G).
  \label{eq:Sigma_cond}
\end{align}
In a basis diagonalizing $\Sigma = \sigma_z = {\rm diag}(1, -1)$, the Hamiltonian takes the off-diagonal block form
\begin{align}
  H(\bk) = \begin{pmatrix}
    0 & V(\bk)^\dag \\
    V(\bk) & 0
  \end{pmatrix}_\s.
  \label{eq:H_tilde_V}
\end{align}
Choosing the trivial reference mass term $\Gamma_0^{\rm ref} = \sigma_x$, the symmetry operators take the block-diagonal form
\begin{align}
  \hat g = \begin{pmatrix}
    \hat g_0 & 0 \\
    0 & c_g \hat g_0
  \end{pmatrix}_\s,
\end{align}
in which the $G$-symmetry condition on the Hamiltonian coincides with
\begin{align}
  \hat g_0 V(\bk) \hat g_0^{-1} = V(\phi_g \bk) \qquad (g \in G).
\end{align}
Consequently, the classifying space ${\cal M}_1 \subset {\cal M}_0$ of mass terms subject to Eq.~\eqref{eq:Sigma_cond} gives $\pi_0({\cal M}_1) = \mathrm{fGU}_G^{d+1}$.
Here, the inclusion ${\cal M}_1 \hookrightarrow {\cal M}_0$ forgetting $\Sigma$ yields the homomorphism $\pi: \mathrm{fGU}_G^{d+1} \to \mathrm{fGS}_{(G,c)}^{d+1}$, while restricting the symmetry to the onsite subgroup $G_0 \subset G$ while keeping $\Sigma$ gives the forgetful map $f_{G \to G_0}: \mathrm{fGU}_G^{d+1} \to \mathrm{fGU}_{G_0}^{d+1}$.

In the second step, when $G_+ \subsetneq G$, we add a unitary $\Z_2$ symmetry $Z$ ($Z^\dag = Z$, $Z^2 = 1$) satisfying
\begin{align}
  [Z, H(\bk)] = 0, \quad
  \hat g Z = c_g Z \hat g \;\; (g \in G), \quad
  \Sigma Z = Z \Sigma.
  \label{eq:Z_cond}
\end{align}
Specifically, setting $Z = \tau_z$ in the representation with $\Sigma = \s_z$ and $\Gamma_0^{\rm ref} = \s_x$, the commutation condition $[Z, H(\bk)] = 0$ is equivalent to $[V(\bk), \tau_z] = 0$, so $V$ decomposes into the $\tau_z = \pm 1$ eigenspaces as $V = {\rm diag}(V_+, V_-)_\tau$.
Moreover, since $\hat g Z = c_g Z \hat g$ is equivalent to $\hat g_0 \tau_z = c_g \tau_z \hat g_0$, for a representative $\gamma \in G \setminus G_+$ the operator $\hat\gamma$ exchanges the $Z = +1$ and $Z = -1$ sectors, and the Hamiltonian is uniquely induced from its $Z = +1$ component $H_{Z=1}(\bk)$ as $H(\bk) = H_{Z=1}(\bk) \oplus \big(-\hat\gamma H_{Z=1}(\phi_\gamma\bk)\hat\gamma^{-1}\big)$.
The classification problem thus reduces to that of $(d+1)$-dimensional systems on the $Z = +1$ sector with $G_+$ symmetry and chiral symmetry $\Sigma$, giving $\pi_0({\cal M}_2) = \mathrm{fGU}_{G_+}^{d+1} \cong \mathrm{fGS}_{G_+}^d$, and the inclusion ${\cal M}_2 \hookrightarrow {\cal M}_1$ forgetting $Z$ coincides with the induction map $\p^{-1} \circ \iota$ sending $V_+$ to $V_+ \oplus (\hat\gamma_0 V_+ \hat\gamma_0^{-1})$ (corresponding to $\iota: \mathrm{fGS}_{G_+}^d \to \mathrm{fGS}_G^d$ in $d$ dimensions).

In summary, taking $\pi_0$ of the chain of inclusions of mass-term classifying spaces
\begin{widetext}
\begin{align}
  \xymatrix@C=5.6em{
    {\cal M}_2\; \ar@{^{(}->}[r]^-{\;\text{forget $Z$}\;} &
    \;{\cal M}_1\; \ar@{^{(}->}[r]^-{\;\text{forget $\Sigma$}\;} &
    \;{\cal M}_0\; \ar@{^{(}->}[r]^-{\;\text{forget $G\setminus G_+$}\;} &
    \;{\cal M}_{G_+}
  }
  \label{eq:classifying_space_chain}
\end{align}
\end{widetext}
allows us to compute all homomorphisms in the exact sequence
\begin{align}
  \mathrm{fGS}_{G_+}^d \;\xrightarrow{\;\p^{-1}\circ\iota\;}\;
  \mathrm{fGU}_G^{d+1} \;\xrightarrow{\;\;\pi\;\;}\;
  \mathrm{fGS}_{(G,c)}^{d+1} \;\xrightarrow{\;\;f_c\;\;}\;
  \mathrm{fGS}_{G_+}^{d+1}
\end{align}
uniformly as symmetry-forgetting maps.
In particular, by exactness of Eq.~\eqref{eq:5term_exact}, the three-term chain ${\cal M}_2 \hookrightarrow {\cal M}_1 \hookrightarrow {\cal M}_0$ alone immediately determines (without computing $\mathrm{fGS}_{(G,c)}^d$ or ${\cal M}_{G_+}$ separately) the enforced invertible phases as $\im\iota \cong \coker f_c^d \cong \im\big(\pi_0({\cal M}_2) \to \pi_0({\cal M}_1)\big)$ and the enforced gaplessness as $\im\pi = \ker f_c^{d+1} = \im\big(\pi_0({\cal M}_1) \to \pi_0({\cal M}_0)\big)$.
Furthermore, denoting by ${\cal M}_{1, G_0}$ the classifying space retaining only the onsite subgroup $G_0 \subset G$ and $\Sigma$ (with ${\cal M}_\varnothing := {\cal M}_{1, \{1\}}$ when $G_0 = \{1\}$), the lattice-anomaly group on the full lattice is given by $\wt{\cal M}_{1, G \mid G_0} := \ker\big(\pi_0({\cal M}_1) \to \pi_0({\cal M}_{1, G_0})\big)$; restricted to this subgroup, enforced invertible phases are given by $\im\big(\pi_0({\cal M}_2) \to \pi_0({\cal M}_1)\big) \cap \wt{\cal M}_{1, G \mid G_0}$ and enforced gaplessness by $\im\big(\wt{\cal M}_{1, G \mid G_0} \to \pi_0({\cal M}_0)\big)$.

\subsection{The ten AZ classes}
\label{subsec:AZ_10classes}

Using the method of Sec.~\ref{subsec:calc_method}, we determine the connected components and homomorphisms of the classifying-space chain ${\cal M}_2 \hookrightarrow {\cal M}_1 \hookrightarrow {\cal M}_0$ (together with ${\cal M}_1 \hookrightarrow {\cal M}_{1, G_0}$) across the ten AZ classes~\cite{AltlandZirnbauer1997,Schnyder2008,Kitaev2009,Ryu2010}.
In the AZ classes, the symmetry group $G$ is generated by combinations of time reversal $T$ ($\phi_T = -1$, $c_T = +1$, $\hat T^2 = \pm 1$), particle-hole symmetry $C$ ($\phi_C = -1$, $c_C = -1$, $\hat C^2 = \pm 1$), and chiral symmetry $\G$ ($\phi_\G = +1$, $c_\G = -1$, $\hat\G^2 = +1$), and forgetting the $c_g = -1$ symmetries reduces $G_+$ to one of the three Wigner--Dyson classes $\{\mathrm{A}, \mathrm{AI}, \mathrm{AII}\}$.
Below, we denote the standard classifying spaces of the complex AZ classes ($s = 0, 1 \leftrightarrow \mathrm{A}, \mathrm{AIII}$) and real AZ classes ($s = 0, 1, \dots, 7 \leftrightarrow \mathrm{AI}, \mathrm{BDI}, \mathrm{D}, \mathrm{DIII}, \mathrm{AII}, \mathrm{CII}, \mathrm{C}, \mathrm{CI}$) by $C_q$ ($q \bmod 2$; $\pi_0(C_0) = \Z$, $\pi_0(C_1) = 0$) and $R_q$ ($q \bmod 8$; $\pi_0(R_q) = \Z, \Z_2, \Z_2, 0, 2\Z, 0, 0, 0$ for $q = 0, \dots, 7$), respectively.
In this notation, the classifying space of class $s$ in $D$ spatial dimensions is $C_{s - D}$ or $R_{s - D}$~\cite{Kitaev2009,Ryu2010,MorimotoFurusaki2013}.

In the three Wigner--Dyson classes (A, AI, and AII), $G_+ = G$ ($c_g \equiv +1$), so $f_c = {\rm id}$ and every non-onsite symmetry is compatible with a trivial insulating ground state (Sec.~\ref{subsec:dynamical_consequences}).
Below, we evaluate the remaining seven classes with $G_+ \subsetneq G$ in four groups.

\subsubsection{Class AIII}
Here ${\cal M}_0$ is $(d+1)$-dimensional class AIII classifying space $C_{1 - (d+1)}$.
When $d$ is odd, ${\cal M}_2$, ${\cal M}_1$, ${\cal M}_0$, and ${\cal M}_\varnothing$ are all $C_1$ with trivial $\pi_0 = 0$; we therefore consider $d = 2m$.
Then $\pi_0({\cal M}_0) = \Z$ is measured by the $(d+1)$-dimensional winding number with respect to $\hat\G$, $W_{d+1}^\G[H] \propto \int_{\mathrm{BZ}^{d+1}}\Tr\big(\hat\G(H^{-1}\mathrm{d}H)^{d+1}\big) \in \Z$.
\begin{itemize}
  \item \emph{${\cal M}_1$ and the forgetful map ${\cal M}_1 \to {\cal M}_0$}:
  Since $[\hat\G, \Sigma] = 0$ by Eq.~\eqref{eq:Sigma_cond}, the unitary $U := \hat\G\Sigma$ ($U^\dag = U$, $U^2 = +1$) satisfies $[U, H(\bk)] = 0$ and $[U, \hat\G] = [U, \Sigma] = 0$.
  The projections $P_\pm := \frac{1 \pm \hat\G\Sigma}{2}$ decompose the system into two independent $U = \pm 1$ class AIII sectors, identifying $\pi_0({\cal M}_1) \cong \Z \oplus \Z$ via the pair $(W_{d+1}^+, W_{d+1}^-) = (n, m)$ of $\hat\G$-winding numbers in the two sectors.
  Forgetting $\Sigma$, the total $\hat\G$-winding number is the sum $W_{d+1}^\G = W_{d+1}^+ + W_{d+1}^-$, so $\pi_0({\cal M}_1) \to \pi_0({\cal M}_0)$ is given by $(n, m) \mapsto n + m$.

  \item \emph{${\cal M}_2$ and the induction map ${\cal M}_2 \to {\cal M}_1$}:
  Adding $Z$ as in Eq.~\eqref{eq:Z_cond} ($[Z, H(\bk)] = 0$, $\hat\G Z = -Z\hat\G$, $\Sigma Z = Z\Sigma$), $Z U = -U Z$ implies that $Z$ exchanges the $U = +1$ and $U = -1$ sectors while commuting with $H(\bk)$.
  From $Z\hat\G Z^{-1} = -\hat\G$, the $\hat\G$-winding numbers of the two sectors are locked to opposite signs, $W_{d+1}^- = -W_{d+1}^+$, and the map $\pi_0({\cal M}_2) \to \pi_0({\cal M}_1)$ from $\pi_0({\cal M}_2) \cong \Z$ (class $\mathrm{AIII}_{d+1}$ defined by $\Sigma$ on the $Z = +1$ sector) is $1 \mapsto (1, -1)$.

  \item \emph{Symmetry forgetting ${\cal M}_1 \to {\cal M}_\varnothing$}:
  In ${\cal M}_\varnothing$ (class $\mathrm{AIII}_{d+1}$, $\pi_0({\cal M}_\varnothing) = \Z$), obtained by dropping the original chiral symmetry $\hat\G$ and keeping only $\Sigma$, the relation $\Sigma = U\hat\G = (P_+ - P_-)\hat\G$ shows that the winding number with respect to $\Sigma$ is the difference $W_{d+1}^{\Sigma} = W_{d+1}^+ - W_{d+1}^-$.
  Thus $\pi_0({\cal M}_1) \to \pi_0({\cal M}_\varnothing)$ is $(n, m) \mapsto n - m$, yielding the diagram:
  \begin{widetext}
  \begin{align}
    \xymatrix@C=4.8em@R=2.2em{
      & \pi_0({\cal M}_\varnothing) = \Z & \\
      \pi_0({\cal M}_2) = \Z \ar[r]^-{1\,\mapsto\,(1,-1)} &
      \pi_0({\cal M}_1) = \Z \oplus \Z \ar[u]_-{(n,m)\,\mapsto\,n-m} \ar[r]^-{(n,m)\,\mapsto\,n+m} &
      \pi_0({\cal M}_0) = \Z
    }
    \label{eq:AIII_diagram}
  \end{align}
  \end{widetext}
  On a general detached boundary subspace, enforced invertible phases are classified by $\im(1 \mapsto (1, -1)) \cong \Z$ and enforced gaplessness by $\im((n, m) \mapsto n + m) = \Z$.
  When the $G_0 = \{1\}$ full-lattice condition is imposed in $d = 2m \geq 2$, however, $\wt{\cal M}_1 = \ker((n, m) \mapsto n - m) = \Z(1, 1)$, so enforced invertible phases vanish as $\Z(1, -1) \cap \Z(1, 1) = 0$, and enforced gaplessness becomes $2\Z \subset \Z$ via $(1, 1) \mapsto 2$.
\end{itemize}

\subsubsection{Class D (\texorpdfstring{$\hat C^2 = +1$}{C\textasciicircum 2 = +1}) and class C (\texorpdfstring{$\hat C^2 = -1$}{C\textasciicircum 2 = -1})}
Here ${\cal M}_0$ is $(d+1)$-dimensional class D ($R_{2 - (d+1)}$) or class C ($R_{6 - (d+1)}$).
Imposing $\{\Sigma, H(\bk)\} = 0$ and $[\hat C, \Sigma] = 0$ in the first step, the antiunitary operator $\hat T' := \hat C\Sigma$ acts as an effective time-reversal symmetry satisfying $\hat T' H(\bk)(\hat T')^{-1} = +H(-\bk)$ and $(\hat T')^2 = \hat C^2 = \pm 1$.
Hence ${\cal M}_1$ is $(d+1)$-dimensional class BDI ($R_{1 - (d+1)}$, for class D) or class CII ($R_{5 - (d+1)}$, for class C).
Adding $Z$ in the second step ($[Z, H(\bk)] = 0$, $\hat C Z = -Z\hat C$, $\Sigma Z = Z\Sigma$), $\hat C$ exchanges the $Z = +1$ and $Z = -1$ sectors, leaving only the chiral symmetry $\Sigma$ within the $Z = +1$ sector; hence ${\cal M}_2$ is $(d+1)$-dimensional class AIII ($C_{1 - (d+1)}$) for both classes.
Forgetting $\hat C$ and keeping only $\Sigma$ likewise gives ${\cal M}_\varnothing = C_{1 - (d+1)}$.

The homomorphisms of the chain $C_{1 - (d+1)} \to R_{1 - (d+1)} \to R_{2 - (d+1)}$ in class D for each dimension $d \bmod 8$ are listed in Table~\ref{tab:AZ_chains}(a) (for class C, the real classifying-space index shifts by $+4$, obtained by shifting $d \mapsto d - 4 \bmod 8$ in Table~\ref{tab:AZ_chains}(a)).
Both the induction map $C_{1-(d+1)} \to R_{1-(d+1)}$ and the $\Sigma$-forgetting map $R_{1-(d+1)} \to R_{2-(d+1)}$ are uniquely fixed in every dimension by exactness at ${\cal M}_1$.
Specifically:
\begin{itemize}
  \item In $d = 0$, we have $\Z \xhookrightarrow{\times 2} \Z \twoheadrightarrow \Z_2$, and in $d = 4$, $\Z \xrightarrow{\sim} 2\Z \to 0$ is an isomorphism onto $2\Z$.
  On the other hand, because the forgetful map $R_4(\pi_0=2\Z) \hookrightarrow C_0(\pi_0=\Z)$ to $G_0 = \{1\}$ is injective, $\wt{\cal M}_1 = 0$, meaning that the non-onsite symmetries corresponding to nontrivial elements of $\pi_0({\cal M}_1)$ cannot be realized on a complex-fermion lattice, and no lattice anomaly exists.
  \item In $d = 6$, the surjection $\Z \twoheadrightarrow \Z_2 \to 0$ ($1 \mapsto 1 \bmod 2$) yields a $\Z_2$ enforced invertible phase, while in $d = 7$, the injection $0 \to \Z_2 \xrightarrow{\sim} \Z_2$ yields $\Z_2$ enforced gaplessness.
  On a complex-fermion lattice with $G_0 = \{1\}$, the map $\Z_2 \to C_{1-(d+1)}$ ($\pi_0 = \Z$ or $0$) always vanishes, so all of these $\Z_2$ lattice anomalies are realized on a complex-fermion lattice.
  In particular, class C in $d = 2$ enforces an odd Chern number $\ch(P^-) \in 2\Z + 1$~\cite{Shiozaki2026}.
  \item By contrast, when class D originates from the onsite real structure $G_0 = \Z_2^C$ of a real Majorana lattice (${\cal M}_{1, \Z_2^C} = {\cal M}_1$), the forgetful map is the identity, so $\wt{\cal M}_{1, \mathrm{D} \mid \Z_2^C} = 0$ and the lattice anomaly vanishes in all dimensions.
\end{itemize}

\subsubsection{Class BDI (\texorpdfstring{$\hat T^2 = +1,\ \hat C^2 = +1$}{T\textasciicircum 2 = +1, C\textasciicircum 2 = +1}) and class CII (\texorpdfstring{$\hat T^2 = -1,\ \hat C^2 = -1$}{T\textasciicircum 2 = -1, C\textasciicircum 2 = -1})}
Choosing $[\hat T, \hat C] = 0$, the chiral operator $\hat\G := \hat T\hat C$ satisfies $\hat\G^2 = +1$ and $[\hat T, \hat\G] = [\hat C, \hat\G] = 0$.
Here ${\cal M}_0$ is $R_{1 - (d+1)}$ (BDI) or $R_{5 - (d+1)}$ (CII).
Adding $\Sigma$ in the first step, $U := \hat\G\Sigma$ ($U^2 = +1$) commutes with $H(\bk)$, $\Sigma$, $\hat T$, $\hat C$, and $\hat\G$, so decomposing into the $U = \pm 1$ eigenspaces gives ${\cal M}_1$ as two copies $R_{s - (d+1)} \times R_{s - (d+1)}$ ($s = 1$ for BDI and $s = 5$ for CII).

We next add $Z$ ($[\hat T, Z] = 0$, $\{\hat C, Z\} = \{\hat\G, Z\} = 0$, $[\Sigma, Z] = 0$) in the second step to determine ${\cal M}_2$.
Because the unitary symmetries $Z$ and $U = \hat\G\Sigma$ commuting with $H(\bk)$ anticommute as $Z U = -U Z$ ($Z^2 = U^2 = +1$), the unitary symmetry group $G_{\rm unit} \cong \Z_2 \times \Z_2$ has a unique two-dimensional projective irreducible representation.
Evaluating the $T$-type and $C$-type Wigner criteria~\cite{BradleyCracknell1972,InuiTanabeOnodera1990,ShiozakiSatoGomi_kAHSS} on this irreducible representation, using $\hat a^2 = z_{a,a}\cdot 1$ for each antiunitary element $a$ and setting $\epsilon = +1$ (BDI) or $\epsilon = -1$ (CII), we find
\begin{align}
  W_T &= \frac{1}{2}\big(z_{T,T} + z_{TZ,TZ} + z_{TU,TU} + z_{TZU,TZU}\big) \notag\\
      &= \frac{\epsilon}{2}(1 + 1 + 1 - 1) = \epsilon, \\
  W_C &= \frac{1}{2}\big(z_{C,C} + z_{CZ,CZ} + z_{CU,CU} + z_{CZU,CZU}\big) \notag\\
      &= \frac{\epsilon}{2}(1 - 1 + 1 + 1) = \epsilon.
\end{align}
From $(W_T, W_C) = (\pm 1, \pm 1)$, ${\cal M}_2$ belongs to the same class BDI ($R_{1-(d+1)}$) or class CII ($R_{5-(d+1)}$) as ${\cal M}_0$; since $Z$ exchanges $U = \pm 1$ while commuting with $H(\bk)$ and $\hat T$ and anticommuting with $\hat C$ and $\hat\G$, the induction map $\pi_0({\cal M}_2) \to \pi_0({\cal M}_1)$ is $x \mapsto (x, -x)$ (Table~\ref{tab:AZ_chains}(b)).

Finally, we examine the full-lattice condition $\wt{\cal M}_{1, G \mid G_0} = \ker\big(\pi_0({\cal M}_1) \to \pi_0({\cal M}_{1, G_0})\big)$.
Whereas the $\Sigma$-forgetting map $\pi_0({\cal M}_1) \to \pi_0({\cal M}_0)$ sums the two sectors as $(n, m) \mapsto n + m$, on $U = \pm 1$ we have $\Sigma = \pm\hat\G$ with opposite signs, so the forgetful map dropping symmetries to $G_0 \subset G$ always takes the form of the \emph{difference} of the two sectors, just as in class AIII (Eq.~\eqref{eq:AIII_diagram}):
\begin{itemize}
  \item \emph{$G_0 = \{1\}$ (complex-fermion lattice, target ${\cal M}_\varnothing = C_{1-(d+1)}$)}:
  In $d = 4$, the single-sector forgetful map $R_{s-5} \to C_0(\Z)$ is injective ($2\Z \hookrightarrow \Z$ in BDI and $\Z \xhookrightarrow{\times 2} \Z$ in CII), so vanishing of the difference restricts the kernel to the diagonal $\wt{\cal M}_1 = \{(n, n)\}$.
  As a result, enforced invertible phases ($\{(x, -x)\} \cap \{(n, n)\} = 0$) vanish, and enforced gaplessness ($(n, n) \mapsto 2n$) is doubled ($4\Z$ in BDI and $2\Z$ in CII).
  By contrast, for BDI in $d = 6, 7$ and CII in $d = 2, 3$, any homomorphism from $\pi_0({\cal M}_1) = \Z_2 \oplus \Z_2$ to $\pi_0(C_{1-(d+1)})$ ($\Z$ or $0$) is automatically zero; no restriction arises, and both $\Z_2$ enforced gaplessness and $\Z_2$ enforced invertible phases are realized.
  \item \emph{Preserving $G_0 = \Z_2^C$ or $G_0 = \Z_2^T$ onsite}:
  When preserving the Majorana real structure $G_0 = \Z_2^C$ in BDI or time reversal $G_0 = \Z_2^T$ in CII, the target ${\cal M}_{1, G_0}$ coincides with a single sector $R_{s-(d+1)}$ itself.
  Thus the forgetful map in all dimensions is simply $(n, m) \mapsto n - m \in \pi_0(R_{s-(d+1)})$, whose kernel is always the diagonal $\wt{\cal M}_{1, G \mid G_0} = \{(n, n)\}$.
  In particular, in dimensions where $\pi_0(R_{s-(d+1)}) = \Z_2$ ($d = 6, 7$ for BDI and $d = 2, 3$ for CII), $\wt{\cal M}_{1, G \mid G_0} = \Z_2(1, 1)$ coincides with the image from ${\cal M}_2$ and vanishes under the sum $(1, 1) \mapsto 1 + 1 \equiv 0 \pmod 2$ into ${\cal M}_0$; hence $\Z_2$ enforced gaplessness is ruled out and only $\Z_2$ enforced invertible phases remain (for instance, enforcing a quantum spin Hall phase or a three-dimensional strong topological insulator phase in $d = 2, 3$ class CII).
\end{itemize}

\subsubsection{Class DIII (\texorpdfstring{$\hat T^2 = -1,\ \hat C^2 = +1$}{T\textasciicircum 2 = -1, C\textasciicircum 2 = +1}) and class CI (\texorpdfstring{$\hat T^2 = +1,\ \hat C^2 = -1$}{T\textasciicircum 2 = +1, C\textasciicircum 2 = -1})}
With $[\hat T, \hat C] = 0$, the chiral operator $\hat\G := i\hat T\hat C$ ($\hat\G^2 = +1$) anticommutes with both antiunitary operators $\hat T$ and $\hat C$ ($\hat T\hat\G = -\hat\G\hat T$, $\hat C\hat\G = -\hat\G\hat C$).
Here ${\cal M}_0$ is $R_{3 - (d+1)}$ (DIII) or $R_{7 - (d+1)}$ (CI).
In ${\cal M}_1$, $U = \hat\G\Sigma$ satisfies $\hat T U \hat T^{-1} = -U$ and $\hat C U \hat C^{-1} = -U$, so both $\hat T$ and $\hat C$ exchange the $U = +1$ and $U = -1$ sectors, leaving only $\Sigma$ within a single sector.
Hence ${\cal M}_1$ is $(d+1)$-dimensional class AIII ($C_{1 - (d+1)}$).

In ${\cal M}_2$ after adding $Z$, $Z U = -U Z$ again implies that $G_{\rm unit} = \{1, Z, U, ZU\}$ forms a two-dimensional projective irreducible representation.
Evaluating the Wigner criteria, noting $\hat T Z = +Z\hat T$, $\hat T U = -U\hat T$ (hence $\hat T(ZU) = -(ZU)\hat T$), and $\hat C Z = -Z\hat C$, $\hat C U = -U\hat C$, we obtain (upper sign for DIII, lower sign for CI)
\begin{align}
  W_T &= \frac{1}{2}\big(z_{T,T} + z_{ZT,ZT} + z_{UT,UT} + z_{ZUT,ZUT}\big) \notag\\
      &= \mp\frac{1}{2}(1 + 1 - 1 + 1) = \mp 1, \\
  W_C &= \frac{1}{2}\big(z_{C,C} + z_{ZC,ZC} + z_{UC,UC} + z_{ZUC,ZUC}\big) \notag\\
      &= \pm\frac{1}{2}(1 - 1 - 1 - 1) = \mp 1.
\end{align}
Thus $(W_T, W_C)$ equals $(-1, -1)$ in class DIII, namely class CII ($R_{5 - (d+1)}$), and $(+1, +1)$ in class CI, namely class BDI ($R_{1 - (d+1)}$).

The homomorphisms of the chain $R_{5 - (d+1)} \to C_{1 - (d+1)} \to R_{3 - (d+1)}$ in class DIII across dimensions are listed in Table~\ref{tab:AZ_chains}(c) (class CI is obtained by shifting $d \mapsto d - 4 \bmod 8$).
In odd dimensions $d$, $\pi_0({\cal M}_1) = 0$, so no nontrivial dynamical consequence arises.
In even dimensions, exactness at ${\cal M}_1$ yields $2\Z \xhookrightarrow{2 \mapsto 2} \Z \twoheadrightarrow \Z_2$ in $d = 0$ and $\Z \xrightarrow{\sim} \Z \to 0$ in $d = 4$.
Both $d = 2$ and $d = 6$ give $2\Z$ enforced gaplessness, but in $d = 2$ the map $\pi_0({\cal M}_1) \to \pi_0({\cal M}_0)$ is an index-$2$ injection $\Z \xhookrightarrow{\times 2} \Z$ (with cokernel $\mathrm{fGS}_{\rm AII}^3 = \Z_2$, reflecting the halving of the minimal Dirac model from $8\times 8$ to $4\times 4$), whereas in $d = 6$ we have $\mathrm{fGS}_{\rm AII}^7 = 0$ and hence an isomorphism $\Z \xrightarrow{\sim} 2\Z$ ($1 \mapsto 2$, with minimal Dirac size $32\times 32$ in both ${\cal M}_1$ and ${\cal M}_0$).

Imposing the lattice condition $\wt{\cal M}_{1, G \mid G_0} = \ker\big(\pi_0({\cal M}_1) \to \pi_0({\cal M}_{1, G_0})\big)$ gives:
\begin{itemize}
  \item \emph{$G_0 = \{1\}$ (complex-fermion lattice, target ${\cal M}_\varnothing = C_{1-(d+1)}$)}:
  In even dimensions $d = 2m$, the $\Sigma$-winding numbers of the two sectors $U = \pm 1$ exchanged by $\hat T$ satisfy $W_{2m+1}^{\Sigma}[H_-] = (-1)^m W_{2m+1}^{\Sigma}[H_+]$, so the forgetful map is $n \mapsto (1 + (-1)^m)n$.
  Consequently, in $d = 4$ ($m = 2$) the map is injective ($\times 2$), giving $\wt{\cal M}_1 = 0$ and no lattice anomaly.
  In $d = 2, 6$ ($m = 1, 3$), by contrast, it is the zero map, imposing no restriction and realizing $2\Z$ enforced gaplessness as is (likewise in class CI, $d = 4$ vanishes while $2\Z$ remains in $d = 2, 6$).
  \item \emph{$G_0 = \Z_2^C$ (Majorana lattice, target ${\cal M}_{1, \Z_2^C} = R_{1-(d+1)}$)}:
  When class DIII is considered on a real Majorana lattice, in $d = 2$ we have $\pi_0(R_{1-3}) = 0$, preserving $2\Z$ enforced gaplessness; in $d = 6$, however, the realification map $\pi_0({\cal M}_1) = \Z \twoheadrightarrow \pi_0(R_{1-7}) = \Z_2$ is surjective, narrowing the kernel to $\wt{\cal M}_{1, \mathrm{DIII} \mid \Z_2^C} = 2\Z \subset \Z$ and restricting enforced gaplessness from $2\Z$ to $4\Z$.
\end{itemize}

The homomorphisms of ${\cal M}_2 \to {\cal M}_1 \to {\cal M}_0$ are summarized in Table~\ref{tab:AZ_chains}, and the resulting dynamical consequences across the ten AZ classes are listed in Table~\ref{tab:AZ_tenfold} in the format $X\,[Y](Z)$.
Here $X$ is the classification on a detached boundary of a $(d+1)$-dimensional bulk, $[Y]$ is that on a standalone complex-fermion lattice with $G_0 = \{1\}$, and $(Z)$ is that on a standalone Majorana or BdG lattice with $G_0 = \Z_2^C$ (Sec.~\ref{subsec:triality_anomaly}).
In classes C, CI, and CII, $\hat C^2 = -1$ cannot come from the BdG redundancy alone and may be non-onsite, so only $[Y]$ appears.
In classes D, BDI, and DIII with $\hat C^2 = +1$, $[Y]$ applies when $\hat C$ is a physical symmetry of complex fermions, whereas $(Z)$ applies when $\hat C$ is the onsite BdG redundancy.

\begin{table*}[t]
  \centering
  \caption{Chains $\pi_0({\cal M}_2) \xrightarrow{\p^{-1}\circ\iota} \pi_0({\cal M}_1) \xrightarrow{\pi} \pi_0({\cal M}_0)$ of $(d+1)$-dimensional classifying spaces ($D := d + 1$) and their homomorphisms ($d = 0, \dots, 7$) for AZ classes involving real symmetries: (a) class D, (b) class BDI, and (c) class DIII; class C, class CII, and class CI are obtained by shifting $d \mapsto d - 4 \bmod 8$ in (a), (b), and (c), respectively.
  Each row is exact at the middle term $\pi_0({\cal M}_1) = \mathrm{fGU}_G^{d+1} \cong \mathrm{fGS}_G^d$.
  %The image of the first arrow gives enforced invertible phases $\im\iota \cong \mathrm{fGS}_{G_+}^d/\ker\iota$, and the image of the second arrow gives enforced gaplessness $\im\pi$.
  In column (b) (BDI), we abbreviate $\delta(x) := (x, -x)$ [$(1, 1)$ over $\Z_2$] and $\sigma(n, m) := n + m$.}
  \label{tab:AZ_chains}
  \begin{ruledtabular}
  \begin{tabular}{c|lll|lll|lll}
    & \multicolumn{3}{c|}{(a) Class D ($+4$: C)} & \multicolumn{3}{c|}{(b) Class BDI ($+4$: CII)} & \multicolumn{3}{c}{(c) Class DIII ($+4$: CI)} \\
    $d$ & $C_{1-D}$ & $\to R_{1-D}$ & $\to R_{2-D}$ & $R_{1-D}$ & $\xrightarrow{\delta} R_{1-D}^2$ & $\xrightarrow{\sigma} R_{1-D}$ & $R_{5-D}$ & $\to C_{1-D}$ & $\to R_{3-D}$ \\
    \hline
    $0$ & $\Z$ & $\xhookrightarrow{\times 2} \Z$ & $\twoheadrightarrow \Z_2$ & $\Z$ & $\xhookrightarrow{\delta} \Z \oplus \Z$ & $\twoheadrightarrow \Z$ & $2\Z$ & $\xhookrightarrow{2\mapsto 2} \Z$ & $\twoheadrightarrow \Z_2$ \\
    $1$ & $0$ & $\to 0$ & $\to \Z$ & $0$ & $\to 0$ & $\to 0$ & $0$ & $\to 0$ & $\to \Z_2$ \\
    $2$ & $\Z$ & $\xrightarrow{0} 0$ & $\to 0$ & $0$ & $\to 0$ & $\to 0$ & $\Z_2$ & $\xrightarrow{0} \Z$ & $\xhookrightarrow{\times 2} \Z$ \\
    $3$ & $0$ & $\to 0$ & $\to 0$ & $0$ & $\to 0$ & $\to 0$ & $\Z_2$ & $\to 0$ & $\to 0$ \\
    $4$ & $\Z$ & $\xrightarrow{\sim} 2\Z$ & $\to 0$ & $2\Z$ & $\xhookrightarrow{\delta} 2\Z \oplus 2\Z$ & $\twoheadrightarrow 2\Z$ & $\Z$ & $\xrightarrow{\sim} \Z$ & $\to 0$ \\
    $5$ & $0$ & $\to 0$ & $\to 2\Z$ & $0$ & $\to 0$ & $\to 0$ & $0$ & $\to 0$ & $\to 0$ \\
    $6$ & $\Z$ & $\twoheadrightarrow \Z_2$ & $\to 0$ & $\Z_2$ & $\xhookrightarrow{\delta} \Z_2 \oplus \Z_2$ & $\twoheadrightarrow \Z_2$ & $0$ & $\to \Z$ & $\xrightarrow[\sim]{1\mapsto 2} 2\Z$ \\
    $7$ & $0$ & $\to \Z_2$ & $\xrightarrow{\sim} \Z_2$ & $\Z_2$ & $\xhookrightarrow{\delta} \Z_2 \oplus \Z_2$ & $\twoheadrightarrow \Z_2$ & $0$ & $\to 0$ & $\to 0$ \\
  \end{tabular}
  \end{ruledtabular}
\end{table*}

\begin{table*}[t]
  \centering
  \caption{Strong-phase classification of dynamical consequences of non-onsite symmetries in $d$ spatial dimensions ($d = 0, \dots, 7$) across the ten AZ classes.
  For each class with $G_+ \subsetneq G$, the upper row gives enforced gaplessness $\im\pi$, and the lower row gives enforced nontrivial invertible phases $\im\iota$.
  For $d \geq 1$, the notation $X\,[Y]$ [and $X\,[Y](Z)$ in classes BDI, D, and DIII with $\hat C^2 = +1$] denotes the classification $X$ on a general detached boundary subspace $\mathrm{fGS}_G^d$, the subgroup $Y$ restricted to a full complex-fermion lattice ($G_0 = \{1\}$, $\wt{\mathrm{fGS}}_G^d = \ker f_G$), and the subgroup $Z$ subject to the onsite real structure of a Majorana lattice ($G_0 = \Z_2^C$, $\wt{\mathrm{fGS}}_{G \mid \Z_2^C}^d = \ker f_{G \to \Z_2^C}$); where brackets are omitted, all entries coincide with $X$.
  The column $d = 0$ represents zero-dimensional occupation and representation imbalances relative to a reference representation, and $2\Z, 4\Z$ follow the standard normalization of integer unit Chern and winding numbers.}
  \label{tab:AZ_tenfold}
  \begin{ruledtabular}
  \begin{tabular}{lllllllllll}
    AZ class & $G_+$ & Consequence & $d=0$ & $d=1$ & $d=2$ & $d=3$ & $d=4$ & $d=5$ & $d=6$ & $d=7$ \\
    \hline
    A, AI, AII & $G$ & Both & $0$ & $0$ & $0$ & $0$ & $0$ & $0$ & $0$ & $0$ \\
    \hline
    AIII & $\mathrm{A}$ & Gapless ($\im\pi$) & $\Z$ & $0$ & $\Z\,[2\Z]$ & $0$ & $\Z\,[2\Z]$ & $0$ & $\Z\,[2\Z]$ & $0$ \\
     & & Invertible ($\im\iota$) & $\Z$ & $0$ & $\Z\,[0]$ & $0$ & $\Z\,[0]$ & $0$ & $\Z\,[0]$ & $0$ \\
    \hline
    BDI & $\mathrm{AI}$ & Gapless ($\im\pi$) & $\Z$ & $0$ & $0$ & $0$ & $2\Z\,[4\Z](4\Z)$ & $0$ & $\Z_2\,[\Z_2](0)$ & $\Z_2\,[\Z_2](0)$ \\
     & & Invertible ($\im\iota$) & $\Z$ & $0$ & $0$ & $0$ & $2\Z\,[0](0)$ & $0$ & $\Z_2$ & $\Z_2$ \\
    \hline
    D & $\mathrm{A}$ & Gapless ($\im\pi$) & $\Z_2$ & $0$ & $0$ & $0$ & $0$ & $0$ & $0$ & $\Z_2\,[\Z_2](0)$ \\
     & & Invertible ($\im\iota$) & $\Z$ & $0$ & $0$ & $0$ & $\Z\,[0](0)$ & $0$ & $\Z_2\,[\Z_2](0)$ & $0$ \\
    \hline
    DIII & $\mathrm{AII}$ & Gapless ($\im\pi$) & $\Z_2$ & $0$ & $2\Z$ & $0$ & $0$ & $0$ & $2\Z\,[2\Z](4\Z)$ & $0$ \\
     & & Invertible ($\im\iota$) & $2\Z$ & $0$ & $0$ & $0$ & $\Z\,[0](0)$ & $0$ & $0$ & $0$ \\
    \hline
    CII & $\mathrm{AII}$ & Gapless ($\im\pi$) & $2\Z$ & $0$ & $\Z_2$ & $\Z_2$ & $\Z\,[2\Z]$ & $0$ & $0$ & $0$ \\
     & & Invertible ($\im\iota$) & $2\Z$ & $0$ & $\Z_2$ & $\Z_2$ & $\Z\,[0]$ & $0$ & $0$ & $0$ \\
    \hline
    C & $\mathrm{A}$ & Gapless ($\im\pi$) & $0$ & $0$ & $0$ & $\Z_2$ & $\Z_2\,[0]$ & $0$ & $0$ & $0$ \\
     & & Invertible ($\im\iota$) & $\Z$ & $0$ & $\Z_2$ & $0$ & $\Z\,[0]$ & $0$ & $0$ & $0$ \\
    \hline
    CI & $\mathrm{AI}$ & Gapless ($\im\pi$) & $0$ & $0$ & $2\Z$ & $0$ & $\Z_2\,[0]$ & $0$ & $2\Z$ & $0$ \\
     & & Invertible ($\im\iota$) & $\Z$ & $0$ & $0$ & $0$ & $2\Z\,[0]$ & $0$ & $0$ & $0$ \\
  \end{tabular}
  \end{ruledtabular}
\end{table*}

\subsection{Non-onsite \texorpdfstring{$U(1)$}{U(1)} symmetry}
\label{subsec:nononsite_U1_gapless}

Finally, we ask whether gapless boundary states with spectral flow, such as those of two- and three-dimensional class AII topological insulators or a single three-dimensional Weyl fermion, can be detached to enforce gaplessness on a standalone $d$-dimensional free-fermion lattice by making the particle-number symmetry $U(1)^F$ non-onsite on a Majorana lattice.
Throughout this subsection, we consider internal symmetries without charge-conjugating operations that invert the $U(1)^F$ charge.

In a Majorana fermion system, a many-body symmetry group $G_f$ is characterized by the group extension
\begin{align}
  1 \to \Z_2^F \to G_f \to G_b \to 1
\end{align}
of the bosonic symmetry group $G_b = G_f/\Z_2^F$ by fermion parity $\Z_2^F$, specified by a $2$-cocycle $\omega \in Z^2(G_b,\Z_2^F)$.
For a quadratic Majorana Hamiltonian $H = \frac{1}{4} \sum_{ij} (iA)_{ij} a_i a_j$, fermion parity is conserved automatically.
By the Majorana anticommutation relations and Hermiticity, the single-particle matrix $H_A := iA$ satisfies $H_A^\top = -H_A$ and $H_A^\dag = H_A$, giving an onsite particle-hole symmetry
\begin{align}
  \hat C H_A \hat C^{-1} = -H_A, \qquad
  \hat C = {\cal K}.
\end{align}
Since $G_f$ preserves the Majorana operators $a_i^\dag = a_i$, its single-particle representation $\hat g$ is real and commutes with $\hat C$.
The symmetry group in the single-particle description is therefore $G_{\rm free} = G_b \times \Z_2^C$, obeying
\begin{align}
  &\hat g \hat h = \omega_{g,h} \widehat{gh}, \quad c_g = 1 \quad (g,h \in G_b), \\
  &\phi_C = c_C = -1, \quad \hat C^2 = 1, \\
  &\hat C \hat g = \hat g \hat C \quad (g \in G_b).
\end{align}

Within free fermions, $U(1)^F$ conservation is equivalent to its subgroup $\Z_4^F = \langle u \rangle$ with $u^2 = (-1)^F$: for complex fermions $c = a - ib$, forbidding pairing terms $c^\dag c^\dag$ and $cc$ in a quadratic Hamiltonian is equivalent to invariance under the $\pi/2$ phase rotation $c^\dag \mapsto i c^\dag$.
We may thus take $G_f$ to be any finite internal symmetry group containing $\Z_4^F$ as a normal subgroup.
Let $\hat U$ be the real single-particle operator representing the image of $u$ in $G_b$, which satisfies $[\hat C, \hat U] = 0$ and $\hat U^2 = \omega_{u,u} = -1$.
Without charge-conjugating symmetries, unitary elements of $G_f$ commute with $u$ whereas antiunitary elements send $u \mapsto u^{-1} = (-1)^F u$.
On the single-particle space, this gives $\hat g \hat U \hat g^{-1} = \phi_g \hat U$, and hence
\begin{align}
  [i\hat U, \hat g] = 0 \qquad (g \in G_b).
\end{align}

To test whether enforced gaplessness can occur in $d$ dimensions, we evaluate $\im\pi = \ker f_c^{d+1}$ for the $(d+1)$-dimensional bulk forgetful map $f_c^{d+1}: \mathrm{fGS}_{(G_{\rm free}, c)}^{d+1} \to \mathrm{fGS}_{G_b}^{d+1}$.
On a $(d+1)$-dimensional onsite space, $(i\hat U_0)^2 = 1$ splits the Hilbert space into the $i\hat U_0 = \pm 1$ eigenspaces ${\cal H}_+ \oplus {\cal H}_-$, which are exchanged by $\hat C$ and preserved individually by every $g \in G_b$ since $[i\hat U_0, \hat g_0] = 0$.
Any $(G_{\rm free}, c)$-symmetric gapped Hamiltonian $H_A$ commutes with $i\hat U_0$ and anticommutes with $\hat C$, so it takes the form $H_A = H_+ \oplus (-\hat C H_+ \hat C^{-1})$ and is determined by $H_+$ on ${\cal H}_+$.
Forgetting $\hat C$ sends $[H_A]$ to its occupied projection $[P_A^-] = [P_+^- \oplus P_-^-] \in \mathrm{fGS}_{G_b}^{d+1}$.
Because $G_b$ does not mix ${\cal H}_+$ and ${\cal H}_-$, $[P_A^-] = 0$ implies $[P_+^-] = 0$ on ${\cal H}_+$ and hence $[H_+] = 0$, giving $[H_A] = 0$.
Therefore, in every spatial dimension $d$,
\begin{align}
  \im\pi = \ker\!\Big(f_c^{d+1}: \mathrm{fGS}_{(G_{\rm free}, c)}^{d+1} \lto \mathrm{fGS}_{G_b}^{d+1}\Big) = 0.
  \label{eq:ker_fc_invariance}
\end{align}

Consequently, without charge conjugation, making $U(1)^F$ or $\Z_4^F$ non-onsite never detaches bulk-boundary spectral flow and never enforces gaplessness on a standalone free-fermion lattice.
By Eq.~\eqref{eq:SES_anomaly}, $\im\pi = 0$ implies $\mathrm{fGS}_{G_{\rm free}}^d \cong \im\iota$, so any nontrivial lattice anomaly in this setting can only enforce a nontrivial invertible phase.

For the one-dimensional quantum spin Hall edge symmetry $G_f = (\Z_4^F \rtimes \Z_4^T)/\Z_2$, even the lattice anomaly itself vanishes since $\mathrm{fGS}_{G_{\rm free}}^1 \cong \mathrm{fGS}_{\Z_2^T}^1 = 0$ and $\mathrm{Anom}_{\rm lat}^1(G_{\rm free} \mid \Z_2^C) = 0$.

\section{Real-space formulation via quasilocal operators}
\label{sec:rigorous}

In Secs.~\ref{sec:strong_formulation} and \ref{sec:examples}, we studied the classification and dynamical consequences of non-onsite symmetries for strong phases, neglecting weak phases formed by stacking lower-dimensional phases.
In this section, we place the results of Sec.~\ref{sec:strong_formulation} on a rigorous footing in real space using quasilocal single-particle operators, without assuming lattice translation symmetry and while retaining weak phases.
We develop the theory step by step around five questions:
\begin{enumerate}
  \item Should non-onsite symmetries $\hat g$ be classified by continuous deformation (homotopy) or by quasilocal unitary conjugation, and where is the finiteness of $G$ essential (Sec.~\ref{subsec:rigorous_equiv})?
  \item How can a non-onsite symmetry be embedded as a projection $P$ in an onsite space, and how do we remove trivial onsite representations from $K_0$ to characterize $\mathrm{Anom}_{\rm lat}^d(G \mid G_0; \phi, z)$ relative to an onsite subgroup $G_0 \subset G$ (Sec.~\ref{subsec:rigorous_anomaly_iso})?
  \item Rewriting the classification of projections in terms of flattened Hamiltonians and including anticommuting symmetries ($c_g = -1$), how can enforced gaplessness and enforced invertible phases be distinguished purely in $d$ dimensions from a class $\alpha \in \wt K_0^d(G,\phi,z)$ (Sec.~\ref{subsec:rigorous_3term})?
  \item When realizing gapless-enforcing classes on the boundary of a $(d+1)$-dimensional bulk, how do weak phases produce two distinct obstructions (normal one-dimensional chains and boundary-parallel stacks), and how are they treated (Sec.~\ref{subsec:rigorous_SSH})?
  \item How do we extract an exact $d$-dimensional boundary projection from a $(d+1)$-dimensional quasilocal unitary $V$ with exponential tails, and how is the exact sequence~\eqref{eq:5term_exact} of Sec.~\ref{sec:strong_formulation} recovered after quotienting out weak phases (Sec.~\ref{subsec:rigorous_K1_unification})?
\end{enumerate}

\subsection{Equivalence relations for non-onsite symmetries: Homotopy equivalence versus unitary conjugation}
\label{subsec:rigorous_equiv}

We first set up the spatial point set and the algebra of quasilocal operators.
Let $\Lambda \subset \R^d$ be a point set with a finite-dimensional Hilbert space ${\cal H}_{\bx}$ assigned to each point $\bx \in \Lambda$.
We assume no periodicity on $\Lambda$ and impose only uniform local finiteness, so that the number of degrees of freedom per unit ball is bounded:
\begin{align}
  {\cal H}(\Lambda) := \bigoplus_{\bx \in \Lambda} {\cal H}_{\bx}, \qquad
  \sup_{\bp \in \R^d} \sum_{\bx \in \Lambda \cap B_1(\bp)} \dim_\C {\cal H}_{\bx} < \infty,
  \label{eq:ULF_def}
\end{align}
where $B_1(\bp)$ is the ball of radius $1$ centered at $\bp$.
Let $\Pi_{\bx}$ be the orthogonal projection onto ${\cal H}_{\bx}$, and let ${\cal K}$ be complex conjugation in a fixed basis at each site.
For two point sets $\Lambda, \Lambda' \subset \R^d$, a bounded complex-linear operator $T: {\cal H}(\Lambda) \to {\cal H}(\Lambda')$ is called quasilocal, written $T \in {\cal A}(\Lambda, \Lambda')$ with ${\cal A}(\Lambda) := {\cal A}(\Lambda, \Lambda)$, if there exist constants $C, \xi > 0$ such that $\|\Pi'_{\bx'} T \Pi_{\bx}\| \leq C e^{-\|\bx' - \bx\|/\xi}$ for all $\bx \in \Lambda$ and $\bx' \in \Lambda'$.
Under Eq.~\eqref{eq:ULF_def}, quasilocal operators are closed under composition and adjoints, and the flattened operator $\sgn H$ of any gapped self-adjoint $H \in {\cal A}(\Lambda)$ also belongs to ${\cal A}(\Lambda)$~\cite{ProdanSchulzBaldes2016}.
We write ${\cal U}(\Lambda, \Lambda') \subset {\cal A}(\Lambda, \Lambda')$ for the set of quasilocal unitaries, and ${\cal U}_0(\Lambda)$ for the connected component of the identity $1_\Lambda$ in ${\cal U}(\Lambda) := {\cal U}(\Lambda, \Lambda)$.
Throughout this section, $\|T\| := \sup_{\|\psi\|=1}\|T\psi\|$ denotes the operator norm, and continuity of an operator family $t \in [0,1] \mapsto T(t)$ means continuity in this norm ($\lim_{t'\to t}\|T(t')-T(t)\|=0$).

Partitioning $\R^d$ into half-open unit cubes $Q_{\bm{m}} = \prod_{j=1}^d [m_j - \frac{1}{2}, m_j + \frac{1}{2})$ ($\bm{m} \in \Z^d$), we can group $\bigoplus_{\bx \in \Lambda \cap Q_{\bm{m}}} {\cal H}_{\bx}$ onto the lattice site $\bm{m} \in \Z^d$ via a unitary $U_{\rm cube}$.
Because $U_{\rm cube}$ is a quasilocal isomorphism sending onsite operators on $\Lambda$ to onsite operators on $\Z^d$, bundling $\Lambda \subset \R^d$ onto $\Z^d$ involves no loss of generality.

Fix a discrete group $G$, a homomorphism $\phi: G \to \{\pm 1\}$ with $\epsilon(g) := \frac{1-\phi_g}{2} \in \{0, 1\}$, and a $2$-cocycle $z \in Z^2(G, U(1)_\phi)$.
A quasilocal $(G, \phi, z)$ representation on $\Lambda$ is a pair $(\Lambda, \hat g)$ where $\hat g = U_g {\cal K}^{\epsilon(g)}$ with $U_g \in {\cal U}(\Lambda)$ satisfies $\hat g \hat h = z(g,h)\wh{gh}$.
If $[\Pi_{\bx}, \hat g] = 0$ for all $\bx \in \Lambda$ and $g \in G$, the representation is called onsite and denoted by $\hat g_0$.
For any operator $T$, we write
\begin{align}
  T^{[\epsilon(g)]} := {\cal K}^{\epsilon(g)} T {\cal K}^{\epsilon(g)}
  = \begin{cases}
    T & (\epsilon(g) = 0), \\
    T^* & (\epsilon(g) = 1).
  \end{cases}
\end{align}

Our first question is which equivalence relation should identify two quasilocal representations $(\Lambda, \hat g)$ and $(\Lambda', \hat g')$.
Allowing direct sums with onsite ancillas $(\Lambda_0, \hat g_0)$ and $(\Lambda'_0, \hat g'_0)$, there are two natural candidates:
\begin{itemize}
  \item \emph{Candidate 1 (homotopy equivalence $\sim_h^{\rm anc}$)}:
  On a common space (after unit-cube bundling and onsite identification), $\hat g \oplus \hat g_0$ and $\hat g' \oplus \hat g'_0$ are connected by a path $\hat g(t)$ of quasilocal $(G,\phi,z)$ representations such that $t \in [0, 1] \mapsto U_g(t) \in {\cal U}$ is continuous for each $g \in G$.
  \item \emph{Candidate 2 (quasilocal unitary conjugation $\sim^{\rm anc}$)}:
  There exists a complex-linear quasilocal unitary $W \in {\cal U}(\Lambda \oplus \Lambda_0, \Lambda' \oplus \Lambda'_0)$, not necessarily connected to the identity, satisfying
  \begin{align}
    W\big(\hat g \oplus \hat g_0\big) = \big(\hat g' \oplus \hat g'_0\big)W \qquad (g \in G).
    \label{eq:rigorous_anom_equiv}
  \end{align}
\end{itemize}
How these two candidates relate depends on whether $G$ is finite or infinite.
We begin with $|G| < \infty$.

\begin{prop}[Equivalence of homotopy and ${\cal U}_0$ conjugation for finite groups]
\label{prop:finite_G_homotopy}
Assume $|G| < \infty$.
Two quasilocal $(G,\phi,z)$ representations $\hat g^{(0)}$ and $\hat g^{(1)}$ on the same ${\cal H}(\Lambda)$ are connected by a path $\hat g(t)$ of quasilocal representations if and only if there exists $W \in {\cal U}_0(\Lambda)$ satisfying $W\hat g^{(0)} = \hat g^{(1)}W$ ($g \in G$).
Consequently, $\sim_h^{\rm anc}\; \Longrightarrow\; \sim^{\rm anc}$ holds whenever $G$ is finite.
\end{prop}

\begin{proof}
If $W \in {\cal U}_0(\Lambda)$ satisfies $W\hat g^{(0)} = \hat g^{(1)}W$, choosing a path $W(t) \in {\cal U}_0(\Lambda)$ from $W(0) = 1_\Lambda$ to $W(1) = W$ gives the path $\hat g(t) := W(t)\hat g^{(0)}W(t)^\dag$.
Conversely, let $\hat g(t) = U_g(t){\cal K}^{\epsilon(g)}$ be a path of quasilocal representations.
Since $|G| < \infty$, subdividing $[0, 1]$ into finitely many steps reduces the claim to the case $\max_{h \in G}\|U_h^{(1)} - U_h^{(0)}\| < 1$.
For each $h \in G$, $\hat h^{(1)}(\hat h^{(0)})^{-1} = U_h^{(1)}(U_h^{(0)})^\dag \in {\cal A}(\Lambda)$ is complex linear, so the group average
\begin{align}
  V := \frac{1}{|G|}\sum_{h \in G} \hat h^{(1)}(\hat h^{(0)})^{-1} \;\in\; {\cal A}(\Lambda)
  \label{eq:G_averaging}
\end{align}
is also complex linear and quasilocal.
For any $g, h \in G$ (unitary or antiunitary), $(\hat h^{(0)})^{-1}(\hat g^{(0)})^{-1} = (\wh{gh}^{(0)})^{-1}z(g,h)^{-1}$, and complex linearity of $\wh{gh}^{(1)}(\wh{gh}^{(0)})^{-1}$ moves $z(g,h)^{-1}$ to the left unchanged, canceling the cocycle factor in $\hat g^{(1)}\hat h^{(1)} = z(g,h)\wh{gh}^{(1)}$.
Summing over $h \in G$ gives $\hat g^{(1)}V = V\hat g^{(0)}$, and taking adjoints gives $\hat g^{(0)}V^\dag V = V^\dag V \hat g^{(0)}$.
Since $\|V - 1_\Lambda\| \leq \frac{1}{|G|}\sum_{h \in G}\|U_h^{(1)} - U_h^{(0)}\| < 1$, $V^\dag V$ is positive and invertible, and the polar factor $W := V(V^\dag V)^{-1/2} \in {\cal U}_0(\Lambda)$ satisfies $W\hat g^{(0)} = \hat g^{(1)}W$.
\end{proof}

\begin{figure*}[t]
  \centering
  \begin{tikzpicture}[x=1cm, y=1cm, font=\small, >=Stealth]
    % Panel (a): Onsite T_0
    \begin{scope}[shift={(0,0)}]
      \node[font=\small\bfseries] at (2.85, 2.58) {(a) Onsite $\hat T_0$};
      \node[anchor=east] at (-0.05, 1.65) {$\ua$};
      \node[anchor=east] at (-0.05, 0.55) {$\da$};
      \node[gray!75!black] at (0.28, 1.10) {$\cdots$};
      \node[gray!75!black] at (5.42, 1.10) {$\cdots$};

      % Vertical Kramers capsules
      \foreach \x/\lbl in {0.85/-2, 1.95/-1, 3.75/0, 4.85/1} {
        \filldraw[fill=gray!11, draw=gray!65!black, rounded corners=6pt, thick] (\x-0.23, 0.30) rectangle (\x+0.23, 1.90);
        \draw[<->, thick, gray!80!black] (\x, 0.72) -- (\x, 1.48);
        \fill[blue!75!black] (\x, 1.65) circle (2.4pt);
        \fill[red!75!black] (\x, 0.55) circle (2.4pt);
        \node[font=\footnotesize, gray!80!black] at (\x, -0.02) {$\lbl$};
      }
      \node[font=\footnotesize, gray!85!black] at (1.40, 1.10) {$\hat T_0$};

      % Half-space cut x = 0
      \draw[very thick, dashed, red!75!black] (2.85, -0.22) -- (2.85, 2.22);
      \node[font=\footnotesize, red!75!black, anchor=north] at (2.85, -0.24) {Cut $x=0$};
    \end{scope}

    % Panel (b): Shifted T_1 = W T_0 W^\dagger
    \begin{scope}[shift={(7.45,0)}]
      \node[font=\small\bfseries] at (2.85, 2.58) {(b) $\hat T_1 = W \hat T_0 W^\dag$ ($W = {\rm diag}(\hat S, 1_\Z)$)};
      \node[anchor=east] at (-0.05, 1.65) {$\ua$};
      \node[anchor=east] at (-0.05, 0.55) {$\da$};
      \node[gray!75!black] at (0.28, 1.10) {$\cdots$};
      \node[gray!75!black] at (5.42, 1.10) {$\cdots$};

      % Half-space cut x = 0
      \draw[very thick, dashed, red!75!black] (2.85, -0.22) -- (2.85, 2.22);
      \node[font=\footnotesize, red!75!black, anchor=north] at (2.85, -0.24) {Cut $x=0$};

      % Diagonal Kramers pairings under T_1
      \draw[thick, orange!85!black, densely dashed] (0.38, 1.18) -- (0.85, 1.65);
      \draw[<->, very thick, orange!85!black] (0.97, 0.67) -- (1.83, 1.53);
      \draw[<->, very thick, orange!85!black] (2.09, 0.65) -- (3.61, 1.55);
      \draw[<->, very thick, orange!85!black] (3.87, 0.67) -- (4.73, 1.53);
      \draw[thick, orange!85!black, densely dashed] (4.85, 0.55) -- (5.32, 1.02);
      \node[font=\footnotesize, orange!85!black] at (4.58, 0.78) {$\hat T_1$};

      % Spin-up shift arrows W = diag(S, 1)
      \draw[->, thick, blue!70!black] (0.98, 1.76) to[bend left=28] (1.82, 1.76);
      \draw[->, very thick, blue!80!black] (2.08, 1.78) to[bend left=30]
        node[above=1pt, fill=white, inner sep=1pt, font=\footnotesize] {$\hat S$} (3.62, 1.78);
      \draw[->, thick, blue!70!black] (3.88, 1.76) to[bend left=28] (4.72, 1.76);

      % Sites
      \foreach \x/\lbl in {0.85/-2, 1.95/-1, 3.75/0, 4.85/1} {
        \fill[blue!75!black] (\x, 1.65) circle (2.4pt);
        \fill[red!75!black] (\x, 0.55) circle (2.4pt);
        \node[font=\footnotesize, gray!80!black] at (\x, -0.02) {$\lbl$};
      }
    \end{scope}
  \end{tikzpicture}
  \caption{Counterexample to $\sim^{\rm anc}\; \Longrightarrow\; \sim_h^{\rm anc}$ in one-dimensional class AII ($\hat T_0^2 = -1$).
  (a) The onsite operator $\hat T_0$ forms intrasite Kramers pairs $(\ua_x, \da_x)$, so any unitary commuting with $\hat T_0$ transports Kramers pairs together across the cut $x = 0$ and carries an even flow in $2\Z$.
  (b) Shifting only $\ua$ by one site via $W = {\rm diag}(\hat S, 1_\Z)$ sends an odd flow $I_{1{\rm D}}(W) = +1$ across the cut, leaving a single Kramers pair $(\da_x, \ua_{x+1})$ under $\hat T_1 = W\hat T_0 W^\dag$ straddling the cut; hence $\hat T_1$ cannot be deformed continuously to $\hat T_0$ (${\cal U}_0$ conjugation).}
  \label{fig:AII_counterexample}
\end{figure*}
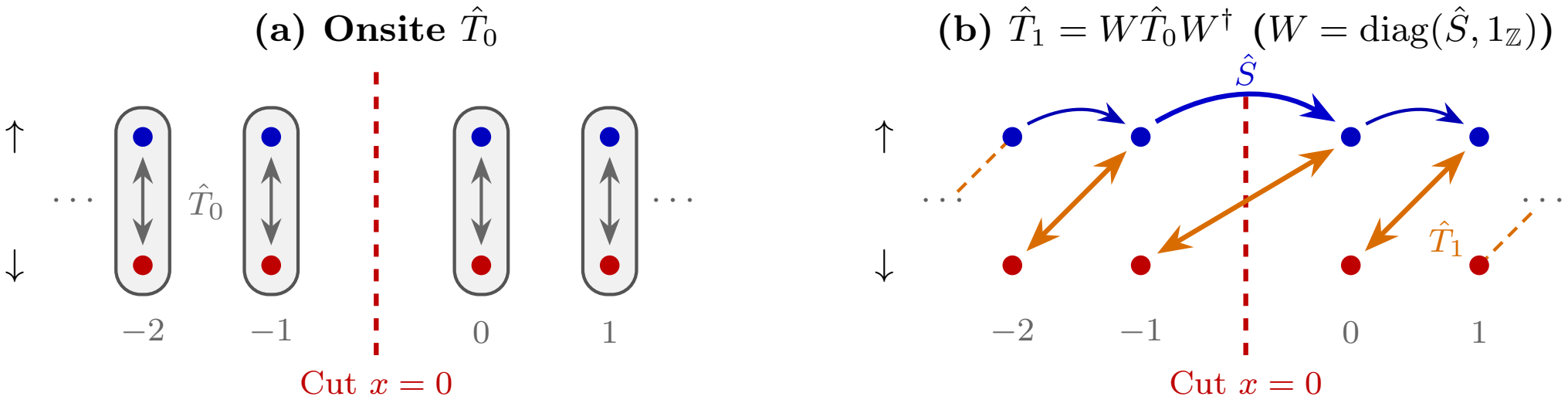

The converse implication $\sim^{\rm anc}\; \Longrightarrow\; \sim_h^{\rm anc}$ fails in general.
A simple counterexample occurs in $d = 1$ class AII ($\Lambda = \Z$, ${\cal H}_x = \C^2$) with onsite time reversal $\hat T_0 = \bigoplus_{x \in \Z} i\s_y {\cal K}$ ($\hat T_0^2 = -1$); see Fig.~\ref{fig:AII_counterexample}.
Let $W := {\rm diag}(\hat S, 1_\Z) \in {\cal U}(\Z)$ shift only the spin-up component by one site to the right, which carries the one-dimensional flow index~\cite{Kitaev2006,ProdanSchulzBaldes2016} $I_{1{\rm D}}(W) := \Tr(\Pi_{\geq 0} - W\Pi_{\geq 0}W^\dag) = +1$.
Setting $\hat T_1 := W\hat T_0 W^\dag$, we have $\hat T_1 \sim^{\rm anc} \hat T_0$ by definition.
Suppose instead that $\hat T_1 \sim_h^{\rm anc} \hat T_0$ held after adding an onsite ancilla.
Proposition~\ref{prop:finite_G_homotopy} would give some $V \in {\cal U}_0$ [so $I_{1{\rm D}}(V) = 0$] with $V\wt T_0 V^\dag = (W \oplus 1_{\rm anc})\wt T_0(W^\dag \oplus 1_{\rm anc})$.
Then $Q := V^\dag(W \oplus 1_{\rm anc})$ would commute with $\wt T_0$ while carrying $I_{1{\rm D}}(Q) = I_{1{\rm D}}(W) = 1$.
However, $[\Pi_{\geq 0}, \wt T_0] = 0$ implies that both the kernel and cokernel of the Toeplitz operator $\Pi_{\geq 0} Q \Pi_{\geq 0}$ are preserved by $\wt T_0$ ($\wt T_0^2 = -1$) and are Kramers degenerate, forcing $I_{1{\rm D}}(Q) = -\operatorname{ind}(\Pi_{\geq 0} Q \Pi_{\geq 0}) \in 2\Z$, a contradiction.

A symmetry is onsiteable if it becomes onsite under some quasilocal unitary change of basis.
We therefore adopt Candidate 2, quasilocal unitary conjugation $\sim^{\rm anc}$, rather than $\sim_h^{\rm anc}$ to classify non-onsite symmetries in free-fermion systems; under this relation, $\hat T_1$ in Fig.~\ref{fig:AII_counterexample}(b) is onsiteable.

For an infinite discrete group such as $G = \Z$, even the implication $\sim_h^{\rm anc}\; \Longrightarrow\; \sim^{\rm anc}$ of Proposition~\ref{prop:finite_G_homotopy} fails.
In $d = 1$ ($\Lambda = \Z$, ${\cal H}_x = \C^2$) with shift operator $\hat S$ and rotation matrix $R_\theta = \bigl(\begin{smallmatrix} \cos\theta & -\sin\theta \\ \sin\theta & \cos\theta \end{smallmatrix}\bigr)$, consider $\hat n^{(1)} := (\hat S \oplus \hat S^\dag)^n$ ($n \in \Z$) and set
\begin{align}
  U(\theta) := \begin{pmatrix} \hat S & 0 \\ 0 & 1_\Z \end{pmatrix} R_\theta \begin{pmatrix} 1_\Z & 0 \\ 0 & \hat S^\dag \end{pmatrix} R_\theta^\dag \qquad (\theta \in [0, \pi/2]).
\end{align}
Then $\hat n(\theta) := U(\theta)^n$ is a continuous path of quasilocal $\Z$ representations connecting $\hat n(0) = \hat n^{(1)}$ to the onsite trivial representation $\hat n(\pi/2) = 1$.
Yet for the generator $n = 1$, $\hat 1^{(1)} = \hat S \oplus \hat S^\dag$ has the continuous lattice-momentum spectrum $\{e^{ik} \mid k \in [0,2\pi)\}$, whereas the identity has spectrum $\{1\}$, so the two cannot be unitarily conjugate.

Here the range of $\hat n^{(1)} = (\hat S \oplus \hat S^\dag)^n$ grows linearly with $|n|$, but requiring the quasilocal constants $(C, \xi)$ to be uniform in $n \in \Z$ still allows a counterexample in $d = 2$.
Taking a projection $P \in {\cal A}(\Z^2)$ with Chern number $1$, $\hat n(\theta) := (1 - P) + e^{in\theta}P$ ($\theta \in [0, \pi]$) is continuous and quasilocal uniformly in $n \in \Z$, yet connects $\hat 1(0) = 1$ (spectrum $\{1\}$) to $\hat 1(\pi) = 1 - 2P$ (spectrum $\{\pm 1\}$), which are not unitarily equivalent.

Motivated by these observations, we restrict our attention to finite internal symmetry groups ($|G| < \infty$).
As in Sec.~\ref{subsec:triality_anomaly}, we fix a subgroup $G_0 \subset G$ acting onsite (such as $G_0 = \{1\}$ for complex fermions or $G_0 = \Z_2^C$ for Majorana fermions) and consider quasilocal $(G,\phi,z)$ representations $(\Lambda, \hat g)$ whose restriction to $G_0$ is onsite.
Modulo adding onsite representations of the full group $G$ and $G$-equivariant quasilocal unitary conjugation~\eqref{eq:rigorous_anom_equiv}, we define the real-space lattice-anomaly set by
\begin{widetext}
\begin{align}
  \mathrm{Anom}_{\rm lat}^d(G \mid G_0; \phi, z) := \big\{(\Lambda, \hat g) \;\big|\; [\Pi_{\bx}, \hat h] = 0\ (\forall \bx \in \Lambda,\ \forall h \in G_0)\big\}\big/{\sim^{\rm anc}}.
  \label{eq:rigorous_anom_def}
\end{align}
\end{widetext}
When $G_0 = \{1\}$, we abbreviate $\mathrm{Anom}_{\rm lat}^d(G,\phi,z) := \mathrm{Anom}_{\rm lat}^d(G \mid \{1\}; \phi, z)$.

\subsection{Regular-representation embedding and characterization via the onsite-reduced group \texorpdfstring{$\wt K_0^d(G,\phi,z)$}{K0}}
\label{subsec:rigorous_anomaly_iso}

We next show that $\mathrm{Anom}_{\rm lat}^d(G \mid G_0; \phi, z)$ forms an Abelian group and identify it with a computable $K$-group.

To see the idea, consider in $d = 2$ the non-onsite representation $\hat\gamma = (1 - P) - P = 1 - 2P$ of $G = \Z_2 = \{1, \gamma\}$ built from a projection $P \in {\cal A}(\Z^2)$ with Chern number $\ch(P) = 1$.
Here $\hat\gamma$ cannot be made onsite because its $\hat\gamma = \pm 1$ eigenspaces $\im(1-P)$ and $\im P$ carry Chern numbers $-1$ and $+1$, whereas forgetting $G$ leaves the trivial lattice space $\im(1-P) \oplus \im P = {\cal H}(\Z^2)$.
Conversely, for any non-onsite involution $\hat\gamma$ ($\hat\gamma^2 = 1$), the quasilocal unitary on ${\cal H}(\Lambda) \oplus {\cal H}(\Lambda)$,
\begin{align}
  M := \frac{1}{\sqrt{2}}\begin{pmatrix} 1_\Lambda & 1_\Lambda \\ \hat\gamma & -\hat\gamma \end{pmatrix},
  \label{eq:Z2_regular_trick}
\end{align}
conjugates $\hat\gamma \oplus (-\hat\gamma)$ into the onsite regular representation:
\begin{align}
  M \begin{pmatrix} \hat\gamma & 0 \\ 0 & -\hat\gamma \end{pmatrix} M^\dag = \begin{pmatrix} 0 & 1_\Lambda \\ 1_\Lambda & 0 \end{pmatrix} = \s_x \otimes 1_\Lambda.
\end{align}
Thus $-\hat\gamma$ is the additive inverse of $\hat\gamma$, and the first column $J = \frac{1}{\sqrt{2}}\binom{1_\Lambda}{\hat\gamma}$ of $M^\dag$ embeds $(\Lambda, \hat\gamma)$ as the invariant projection $P_{\hat\gamma} = J J^\dag$ inside the onsite space $(\Lambda \otimes \C[\Z_2], \s_x \otimes 1_\Lambda)$.

This construction extends to any finite group $(G,\phi,z)$ via the regular representation.
Given a quasilocal representation $(\Lambda, \hat g)$ with $\hat g = U_g {\cal K}^{\epsilon(g)}$, form ${\cal H}(\tilde\Lambda_0) := {\cal H}(\Lambda) \otimes \C[G]$ by tensoring each site with the group algebra $\C[G] = \bigoplus_{h \in G}\C\ket{h}$.
On ${\cal H}(\tilde\Lambda_0)$, we define the onsite $(z,\phi)$-regular representation $R_g$ and a complex-linear quasilocal isometry $J: {\cal H}(\Lambda) \to {\cal H}(\tilde\Lambda_0)$ by
\begin{align}
  (R_g f)_h &:= z(g, g^{-1}h)\,{\cal K}^{\epsilon(g)} f_{g^{-1}h}, \notag\\
  (J\psi)_h &:= \frac{1}{\sqrt{|G|}}\,U_h^\dag \psi \qquad (h \in G).
  \label{eq:regular_embedding_J}
\end{align}
Using $\hat g \wh{g^{-1}h} = z(g, g^{-1}h)\hat h$, one checks directly that $J^\dag J = 1_\Lambda$ and $J\hat g = R_g J$.
Since $\braket{J\psi | R_g f} = \braket{\psi | \hat g J^\dag f}$ holds for all $g \in G$ (including antiunitary elements), we also have $J^\dag R_g = \hat g J^\dag$.
Hence
\begin{align}
  P_{\hat g} := J J^\dag \;\in\; {\cal A}(\tilde\Lambda_0)
\end{align}
is an orthogonal projection commuting with $R_g$, and $J$ identifies the original representation with $\im P_{\hat g}$ via $\hat g = J^\dag R_g J \cong R_g|_{\im P_{\hat g}}$.
This embedding also gives inverses: choosing a quasilocal frame $J_\perp$ for $(\im J)^\perp$, $\hat g_\perp := J_\perp^\dag R_g J_\perp$ satisfies $R_g (J,J_\perp) = (J,J_\perp) (\hat g\oplus \hat g_\perp)$ with $(J,J_\perp)$ quasilocal unitary and $R_g$ onsite.
Thus $\mathrm{Anom}_{\rm lat}^d(G \mid G_0; \phi, z)$ forms an Abelian group with inverse $[(\Lambda^{\oplus(|G|-1)}, \hat g_\perp)]$.

To identify $\mathrm{Anom}_{\rm lat}^d(G \mid G_0; \phi, z)$ via $(\Lambda, \hat g) \mapsto (\tilde\Lambda_0, R_g, P_{\hat g})$ with the kernel of a forgetful map on $K_0$, note that quotienting triples $(\Lambda_0, \hat g_0, P)$ only by standard Murray--von Neumann (MvN) equivalence~\cite{RordamLarsenLaustsen2000} leaves onsite projections nonzero.
We therefore introduce an onsite-reduced $K_0$ group in which onsite projections are set to zero.

\begin{dfn}[Reduced group $\wt K_0^d(G,\phi,z)$]
\label{dfn:rigorous_K0_proj}
Consider triples $(\Lambda_0, \hat g_0, P)$ consisting of an onsite $(G,\phi,z)$ representation $(\Lambda_0, \hat g_0)$ and a quasilocal orthogonal projection $P \in {\cal A}(\Lambda_0)$ commuting with $G$ ($P^\dag = P = P^2$, $[\hat g_0, P] = 0$).
Two triples $(\Lambda_0, \hat g_0, P)$ and $(\Lambda'_0, \hat g'_0, P')$ are equivalent, written $(\Lambda_0, \hat g_0, P) \sim_P (\Lambda'_0, \hat g'_0, P')$, if there exist onsite ancillas $(\Lambda_{\rm anc}, \hat g_{0,{\rm anc}})$, $(\Lambda'_{\rm anc}, \hat g'_{0,{\rm anc}})$ and a complex-linear $G$-commuting quasilocal partial isometry $V \in {\cal A}(\Lambda_0 \oplus \Lambda_{\rm anc}, \Lambda'_0 \oplus \Lambda'_{\rm anc})$ satisfying
\begin{align}
  V^\dag V &= P \oplus 1_{\Lambda_{\rm anc}}, \qquad
  V V^\dag = P' \oplus 1_{\Lambda'_{\rm anc}}, \notag\\
  V(\hat g_0 \oplus \hat g_{0,{\rm anc}}) &= (\hat g'_0 \oplus \hat g'_{0,{\rm anc}})V.
  \label{eq:MvN_anc_equiv}
\end{align}
We define $\wt K_0^d(G,\phi,z) := \{(\Lambda_0, \hat g_0, P)\}/\allowbreak{\sim_P}$, and write $\wt K_0^d := \wt K_0^d(\{1\},1,1)$ when $G = \{1\}$.
\end{dfn}

In Definition~\ref{dfn:rigorous_K0_proj}, any onsite projection $P_0$ ($[\Pi_{\bx}, P_0] = 0$) satisfies $[(\Lambda_0, \hat g_0, P_0)] = 0$ because $\Lambda_{\rm anc} := \im P_0$ is itself an onsite representation.
In particular, the partial isometry $\bigl(\begin{smallmatrix} P & 1_{\Lambda_0}-P \\ 0 & 0 \end{smallmatrix}\bigr)$ shows $P \oplus (1_{\Lambda_0} - P) \sim_P 1_{\Lambda_0} \oplus 0 \sim_P 0$.
Hence $\wt K_0^d(G,\phi,z)$ is already an Abelian group without Grothendieck completion, with inverse $-[(\Lambda_0, \hat g_0, P)] = [(\Lambda_0, \hat g_0, 1_{\Lambda_0} - P)]$.

\begin{thm}
\label{thm:rigorous_anomaly_iso}
For any finite group $G$, subgroup $G_0 \subset G$, $\phi: G \to \{\pm 1\}$, $z \in Z^2(G, U(1)_\phi)$, and $d \geq 0$, let $F_{G \to G_0}: \wt K_0^d(G,\phi,z) \to \wt K_0^d(G_0, \phi|_{G_0}, z|_{G_0})$ be the forgetful homomorphism $[(\Lambda_0, \hat g_0, P)] \mapsto [(\Lambda_0, \hat g_0|_{G_0}, P)]$ (with $F_G := F_{G \to \{1\}}$).
Then $\Phi_{G \mid G_0}([(\Lambda, \hat g)]) := [(\tilde\Lambda_0, R_g, P_{\hat g})]$ is an isomorphism of Abelian groups:
\begin{widetext}
\begin{align}
  \Phi_{G \mid G_0}: \mathrm{Anom}_{\rm lat}^d(G \mid G_0; \phi, z) \xrightarrow{\;\;\sim\;\;} \ker\!\Big(F_{G \to G_0}: \wt K_0^d(G,\phi,z) \lto \wt K_0^d(G_0, \phi|_{G_0}, z|_{G_0})\Big).
  \label{eq:rigorous_Phi_iso}
\end{align}
\end{widetext}
\end{thm}

\begin{proof}
The embedding $J$ ($P_{\hat g} = J J^\dag$) in Eq.~\eqref{eq:regular_embedding_J} preserves direct sums ($P_{\hat g_1 \oplus \hat g_2} = P_{\hat g_1} \oplus P_{\hat g_2}$), and sends any onsite representation $\hat g_0$ to an onsite projection $P_{\hat g_0}$ with $[(\tilde\Lambda_0, R_g, P_{\hat g_0})] = 0$.
If $W\hat g = \hat g' W$ for $W \in {\cal U}(\Lambda, \Lambda')$, the partial isometry $V := J' W J^\dag$ gives $(\tilde\Lambda_0, R_g, P_{\hat g}) \sim_P (\tilde\Lambda'_0, R'_g, P_{\hat g'})$, so $\Phi_{G \mid G_0}$ is a well-defined homomorphism into $\wt K_0^d(G,\phi,z)$.
Since $(\Lambda, \hat g|_{G_0})$ is onsite, the partial isometry $J^\dag$ gives $F_{G \to G_0}([(\tilde\Lambda_0, R_g, P_{\hat g})]) = [(\Lambda, \hat g|_{G_0}, 1_\Lambda)] = 0$, so $\im\Phi_{G \mid G_0} \subset \ker F_{G \to G_0}$.

For injectivity, suppose $\Phi_{G \mid G_0}([(\Lambda, \hat g)]) = 0$.
By Eq.~\eqref{eq:MvN_anc_equiv}, there exist onsite $G$-representations $(\Lambda_{\rm anc}, \hat g_{0,{\rm anc}})$, $(\Lambda'_0, \hat g'_0)$ and a $G$-commuting quasilocal partial isometry $V$ with $V^\dag V = P_{\hat g} \oplus 1_{\Lambda_{\rm anc}}$ and $V V^\dag = 1_{\Lambda'_0}$.
Then $W := V(J \oplus 1_{\Lambda_{\rm anc}})$ is unitary ($W W^\dag = 1_{\Lambda'_0}$, $W^\dag W = 1_{\Lambda \oplus \Lambda_{\rm anc}}$) and satisfies $W(\hat g \oplus \hat g_{0,{\rm anc}}) = \hat g'_0 W$ for all $g \in G$, so $[(\Lambda, \hat g)] = 0$.

For surjectivity, let $[(\Lambda_0, \hat g_0, P)] \in \ker F_{G \to G_0}$.
As $G_0$ representations, $(\Lambda_0, P) \sim_P (\Lambda'_0, 1_{\Lambda'_0})$, so there exist onsite $G_0$-spaces $\Lambda_{0,{\rm anc}}, \Lambda'_0$ and a $G_0$-commuting quasilocal partial isometry $V \in {\cal A}(\Lambda_0 \oplus \Lambda_{0,{\rm anc}}, \Lambda'_0)$ with $V^\dag V = P \oplus 1_{\Lambda_{0,{\rm anc}}}$ and $V V^\dag = 1_{\Lambda'_0}$.
Adding a complementary onsite $G_0$-space to both $\Lambda_{0,{\rm anc}}$ and $\Lambda'_0$ if needed to embed into $\Lambda_{0,{\rm anc}} \otimes \C[G]$, we may take $(\Lambda_{0,{\rm anc}}, \hat g_{0,{\rm anc}})$ to be an onsite representation of the full group $G$.
Define $\hat g := V\big(\hat g_0 \oplus \hat g_{0,{\rm anc}}\big)V^\dag$ ($g \in G$) on $\Lambda'_0$.
Since $V^\dag V = P \oplus 1_{\Lambda_{0,{\rm anc}}}$ commutes with $\hat g_0 \oplus \hat g_{0,{\rm anc}}$ and $V V^\dag = 1_{\Lambda'_0}$, $\hat g$ obeys $\hat g \hat h = z(g,h)\wh{gh}$, and its restriction to $G_0$ is onsite because $V$ commutes with $G_0$.
Finally, $\hat g V = V(\hat g_0 \oplus \hat g_{0,{\rm anc}})$ implies $\Phi_{G \mid G_0}([(\Lambda'_0, \hat g)]) = [(\Lambda_0 \oplus \Lambda_{0,{\rm anc}},\, \hat g_0 \oplus \hat g_{0,{\rm anc}},\, P \oplus 1_{\Lambda_{0,{\rm anc}}})] = [(\Lambda_0, \hat g_0, P)]$.
\end{proof}

\begin{rem}[On weak phases]
\label{rem:weak_roe}
Under Eq.~\eqref{eq:ULF_def}, the norm closure of ${\cal A}(\Z^d)$ is the uniform Roe $C^*$-algebra, and $\wt K_0^d$ is the quotient of its $K_0$ group by the image of the site-diagonal onsite subalgebra~\cite{Roe2003,Kubota2017,WillettYu2020}.
Without translation symmetry, zero-dimensional components vanish by definition, and stacks of lower-dimensional $\Z_2$ phases are trivialized by dimerization.
By contrast, trivializing a $\Z$-valued $p$-dimensional phase ($1 \leq p < d$) requires an infinite-multiplicity Eilenberg swindle that violates Eq.~\eqref{eq:ULF_def}~\cite{Roe2003}, so such stacks survive as nontrivial weak phases.
\end{rem}

\begin{rem}[On the Wigner criterion]
\label{rem:Wigner}
For general $(G,\phi,z)$, $\wt K_0^d(G,\phi,z)$ decomposes into irreducible sectors of class A ($W = 0$), class AI ($W = +1$), and class AII ($W = -1$).
Each sector is determined by the Frobenius--Schur--Wigner indicator $W(\lambda) := \frac{1}{|G_{\rm unit}|}\sum_{a \in G \setminus G_{\rm unit}} z(a,a)\chi_\lambda(a^2) \in \{0, +1, -1\}$ of the $z|_{G_{\rm unit}}$-projective irreducible character $\chi_\lambda$ of the unitary subgroup $G_{\rm unit} := \ker\phi$~\cite{BradleyCracknell1972,InuiTanabeOnodera1990}.
Strong phases in each sector then follow the periodic table~\cite{Schnyder2008,Kitaev2009,Ryu2010} (for example, $\Z$, $0$, and $\Z_2$ in $d = 2$).
\end{rem}

\subsection{Anticommuting symmetries and the \texorpdfstring{$d$}{d}-dimensional three-term exact sequence}
\label{subsec:rigorous_3term}

We now include symmetries that anticommute with the Hamiltonian.
Given a homomorphism $c: G \to \{\pm 1\}$ with $G_+ := \ker c$, we study the ground states of $(G,c)$-symmetric Hamiltonians $\hat g H \hat g^{-1} = c_g H$ on a quasilocal representation $(\Lambda, \hat g)$.

When $c_g \equiv +1$ ($G_+ = G$), $H = +1_\Lambda$ gives a trivial gapped ground state.
When $G_+ \subsetneq G$, any $\gamma \in G \setminus G_+$ exchanges the occupied and unoccupied projections $P^-$ and $P^+$.
If $P^-$ could be made onsite while preserving $G_+$, then $(\Lambda, \hat g)$ itself would be onsiteable, giving $[(\Lambda, \hat g)] = 0$.
Hence, whenever $[(\Lambda, \hat g)] \neq 0$, every $(G,c)$-symmetric Hamiltonian is either gapless or gapped with nontrivial $G_+$ topology.

To distinguish enforced gaplessness from enforced invertible phases directly from a $d$-dimensional class $\alpha \in \wt K_0^d(G,\phi,z)$ without invoking a $(d+1)$-dimensional bulk, we rewrite $\wt K_0^d(G,\phi,z)$ in terms of flattened Hamiltonians and extend it to general $c: G \to \{\pm 1\}$.

\begin{dfn}[Reduced group $\wt K_0^d(G,\phi,z,c)$]
\label{dfn:rigorous_K0}
Consider triples $(\Lambda_0, \hat g_0, H)$ consisting of an onsite $(G,\phi,z)$ representation $(\Lambda_0, \hat g_0)$ and a quasilocal flattened $(G,c)$-symmetric Hamiltonian $H \in {\cal A}(\Lambda_0)$ ($H^\dag = H$, $H^2 = 1_{\Lambda_0}$, $\hat g_0 H \hat g_0^{-1} = c_g H$).
Two triples $(\Lambda_0, \hat g_0, H)$ and $(\Lambda'_0, \hat g'_0, H')$ are equivalent, written $(\Lambda_0, \hat g_0, H) \sim_H (\Lambda'_0, \hat g'_0, H')$ (or $H \sim_H H'$), if there exist onsite triples $(\Lambda_{\rm anc}, \hat g_{0,{\rm anc}}, H_0)$ and $(\Lambda'_{\rm anc}, \hat g'_{0,{\rm anc}}, H'_0)$ ($[\Pi_{\bx}, H_0] = [\Pi_{\bx}, H'_0] = 0$) such that $H \oplus H_0$ and $H' \oplus H'_0$ are connected by a continuous path of gapped $(G,c)$-symmetric quasilocal Hamiltonians.
We set
\begin{align}
  \wt K_0^d(G,\phi,z,c) := \{(\Lambda_0, \hat g_0, H)\}/{\sim_H}.
  \label{eq:wtK0_def}
\end{align}
\end{dfn}

On the doubled space $(\Lambda_0 \oplus \Lambda_0, \hat g_0 \oplus c_g\hat g_0)$, the linear path $\cos\theta\,{\rm diag}(H, -H) + \sin\theta\,\tau_x$ ($\theta \in [0, \pi/2]$) connects ${\rm diag}(H, -H)$ to the onsite $(G,c)$-symmetric Hamiltonian $\tau_x = \bigl(\begin{smallmatrix} 0 & 1 \\ 1 & 0 \end{smallmatrix}\bigr)$.
Thus $\wt K_0^d(G,\phi,z,c)$ forms an Abelian group without formal differences, with inverse
\begin{align}
  -\big[(\Lambda_0, \hat g_0, H)\big] = \big[(\Lambda_0, c_g \hat g_0, -H)\big].
  \label{eq:rigorous_inverse}
\end{align}

When $c_g \equiv +1$, Definition~\ref{dfn:rigorous_K0} coincides with Definition~\ref{dfn:rigorous_K0_proj}:
\begin{prop}
  \label{prop:flat_hamiltonian}
  When $c_g \equiv +1$, $(\Lambda_0, \hat g_0, P) \sim_P (\Lambda'_0, \hat g'_0, P')$ holds if and only if $H = 1_{\Lambda_0} - 2P$ and $H' = 1_{\Lambda'_0} - 2P'$ satisfy $H \sim_H H'$.
  The map $P \leftrightarrow 1_{\Lambda_0} - 2P$ therefore gives $\wt K_0^d(G,\phi,z,1) \cong \wt K_0^d(G,\phi,z)$.
\end{prop}
\begin{proof}
  Any onsite $G$-commuting flattened ancilla $H_{\rm anc} = 1 - 2P_{\rm anc}$ splits sitewise into $\im P_{\rm anc} \oplus \im(1 - P_{\rm anc})$ and satisfies $P \oplus P_{\rm anc} \sim_P P$.

  ($\Rightarrow$) Absorbing the ancillas $1_{\Lambda_{\rm anc}}$ and $1_{\Lambda'_{\rm anc}}$ (corresponding to onsite $-1$ for the Hamiltonians) into $P$ and $P'$, we may assume that a $G$-commuting quasilocal partial isometry $V \in {\cal A}(\Lambda_0, \Lambda'_0)$ satisfies $V^\dag V = P$ and $V V^\dag = P'$.
  Since the unoccupied onsite Hamiltonian $+1$ also commutes with $G$ when $c_g \equiv +1$, the rotation operator on $\Lambda_0 \oplus \Lambda'_0$,
  \begin{align}
    W_\theta := \begin{pmatrix}
      (1_{\Lambda_0} - P) + \cos\theta\,P & -\sin\theta\,V^\dag \\
      \sin\theta\,V & (1_{\Lambda'_0} - P') + \cos\theta\,P'
    \end{pmatrix},
    \label{eq:MvN_rotation}
  \end{align}
  is a $G$-commuting quasilocal unitary for each $\theta \in [0, \pi/2]$, and $H(\theta) := W_\theta\,{\rm diag}(H,\, +1_{\Lambda'_0})W_\theta^\dag$ connects $H \oplus (+1_{\Lambda'_0})$ to $(+1_{\Lambda_0}) \oplus H'$, giving $H \sim_H H'$.

  ($\Leftarrow$) Absorbing the onsite ancillas into $P$ and $P'$ and flattening the gapped path via $\sgn H(t)$, we may assume that $H(0) = H$ and $H(1) = H'$ are joined on a common $(\Lambda_0, \hat g_0)$ by a $G$-commuting continuous path with $H(t)^2 = 1_{\Lambda_0}$.
  Subdivide $[0, 1]$ so that each adjacent pair satisfies $\|H_1 - H_0\| < 2$, and set
  \begin{align}
    X := \frac{1}{2}\big(1_{\Lambda_0} + H_1 H_0\big) \;\in\; {\cal A}(\Lambda_0).
    \label{eq:polar_parallel_X}
  \end{align}
  Then $X H_0 = \frac{1}{2}(H_0 + H_1) = H_1 X$, $X^\dag X = X X^\dag = 1_{\Lambda_0} - \frac{1}{4}(H_1 - H_0)^2 > 0$, and $[\hat g_0, X] = 0$, so $U := X(X^\dag X)^{-1/2} \in {\cal U}(\Lambda_0)$ commutes with $G$ and satisfies $U H_0 U^\dag = H_1$.
  Multiplying these unitaries across all steps yields $U_{\rm tot} \in {\cal U}(\Lambda_0)$ with $[\hat g_0, U_{\rm tot}] = 0$ and $U_{\rm tot} P U_{\rm tot}^\dag = P'$, so $P \sim_P P'$ via $V := U_{\rm tot} P$.
\end{proof}

Assume henceforth that $G_+ = \ker c \subsetneq G$, write $(\phi_+, z_+) := (\phi|_{G_+}, z|_{G_+})$, and fix $\gamma \in G \setminus G_+$.
We define two homomorphisms among $\wt K_0^d(G,\phi,z,c)$, $\wt K_0^d(G_+,\phi_+,z_+)$, and $\wt K_0^d(G,\phi,z)$:
\begin{enumerate}
  \item \emph{Forgetful map $F_c: \wt K_0^d(G,\phi,z,c) \to \wt K_0^d(G_+,\phi_+,z_+)$}:
  Forgetting $G \setminus G_+$, we send $[(\Lambda_0, \hat g_0, H)] \mapsto [(\Lambda_0, \hat g_0|_{G_+}, P^-)]$ with $P^- := \frac{1_{\Lambda_0} - H}{2}$.
  \item \emph{Induction map $\operatorname{Ind}_{G_+}^G: \wt K_0^d(G_+,\phi_+,z_+) \to \wt K_0^d(G,\phi,z)$}:
  Given $[(\Lambda_0, \hat g_0, Q)]$ with $\hat g_0 = U_{g,0}{\cal K}^{\epsilon(g)}$ ($g \in G_+$), define the onsite induced $(G,\phi,z)$ representation $\tilde\rho$ on $\Lambda_0 \oplus \Lambda_0$ by
  \begin{widetext}
  \begin{align}
    \tilde\rho(g) := \begin{pmatrix}
      \hat g_0 & 0 \\
      0 & \frac{z(g,\gamma)}{z(\gamma, \gamma^{-1}g\gamma)} U_{\gamma^{-1}g\gamma, 0}^{[\epsilon(\gamma)]} {\cal K}^{\epsilon(g)}
    \end{pmatrix} \;\; (g \in G_+), \qquad
    \tilde\rho(\gamma) := \begin{pmatrix}
      0 & z(\gamma,\gamma) U_{\gamma^2, 0} \\
      1_{\Lambda_0} & 0
    \end{pmatrix}{\cal K}^{\epsilon(\gamma)},
    \label{eq:rigorous_induced_rep}
  \end{align}
  \end{widetext}
  with $\tilde\rho(g\gamma) := z(g,\gamma)^{-1}\tilde\rho(g)\tilde\rho(\gamma)$ ($g \in G_+$), and set $\operatorname{Ind}_{G_+}^G([(\Lambda_0, \hat g_0, Q)]) := [(\Lambda_0 \oplus \Lambda_0, \tilde\rho, Q \oplus Q^{[\epsilon(\gamma)]})]$.
  For any $G_+$-commuting partial isometry $V$, $V \oplus V^{[\epsilon(\gamma)]}$ intertwines $\tilde\rho$, and changing $\gamma \in G \setminus G_+$ changes $\tilde\rho$ only by an onsite $G$-unitary, so $\operatorname{Ind}_{G_+}^G$ is well defined.
\end{enumerate}

\begin{thm}[$d$-dimensional three-term exact sequence and dynamical consequences]
\label{thm:rigorous_3term}
When $G_+ = \ker c \subsetneq G$, the sequence
\begin{align}
  \wt K_0^d(G,\phi,z,c) \xrightarrow{F_c}
  \wt K_0^d(G_+,\phi_+,z_+) \xrightarrow{\operatorname{Ind}_{G_+}^G}
  \wt K_0^d(G,\phi,z)
  \label{eq:rigorous_3term}
\end{align}
is exact at $\wt K_0^d(G_+,\phi_+,z_+)$, i.e., $\ker\operatorname{Ind}_{G_+}^G = \im F_c$.
Furthermore, for every $\alpha \in \wt K_0^d(G,\phi,z)$:
\begin{enumerate}
  \item A flattened $(G,c)$-symmetric Hamiltonian $H_P$ ($H_P = P H_P P = H_P^\dag \in {\cal A}(\Lambda_0)$, $H_P^2 = P$, $\hat g_0 H_P \hat g_0^{-1} = c_g H_P$) exists on $\im P$ for some representative $(\Lambda_0, \hat g_0, P)$ of $\alpha$ if and only if $\alpha \in \im\operatorname{Ind}_{G_+}^G$.
  Hence, when $\alpha \notin \im\operatorname{Ind}_{G_+}^G$, every $(G,c)$-symmetric quasilocal Hamiltonian on $\im P$ for any representative is gapless.
  \item When $\alpha \in \im\operatorname{Ind}_{G_+}^G$, for any representative $(\Lambda_0, \hat g_0, P)$ and any flattened $(G,c)$-symmetric Hamiltonian $H_P$ on $\im P$, the occupied class $[P_H^-] := [(\Lambda_0, \hat g_0|_{G_+}, P_H^-)] \in \wt K_0^d(G_+,\phi_+,z_+)$ with $P_H^- := \frac{P - H_P}{2}$ satisfies $\operatorname{Ind}_{G_+}^G([P_H^-]) = \alpha$.
  Its coset
  \begin{align}
    [P_H^-] + \im F_c \;\in\; \coker F_c := \frac{\wt K_0^d(G_+,\phi_+,z_+)}{\im F_c}
    \label{eq:rigorous_coset_pinning}
  \end{align}
  is uniquely determined by $\alpha$, independently of the representative or $H_P$.
  In particular, if $\alpha \neq 0$, then $[P_H^-] \notin \im F_c$, so every symmetric gapped ground state has $[P_H^-] \neq 0$ even under arbitrary quasilocal disorder without translation symmetry.
\end{enumerate}
\end{thm}

\begin{proof}
First, let $[(\Lambda_0, \hat g_0, H)] \in \wt K_0^d(G,\phi,z,c)$, and write $P^\pm := \frac{1_{\Lambda_0} \pm H}{2}$ and $\hat\gamma_0 = U_{\gamma,0}{\cal K}^{\epsilon(\gamma)}$.
From $\hat\gamma_0 H \hat\gamma_0^{-1} = -H$, we have $U_{\gamma,0}(P^-)^{[\epsilon(\gamma)]}U_{\gamma,0}^\dag = P^+$ and $P^- P^+ = 0$.
The partial isometry
\begin{align}
  V := \begin{pmatrix} P^- & U_{\gamma,0}(P^-)^{[\epsilon(\gamma)]} \end{pmatrix} \;\in\; {\cal A}(\Lambda_0 \oplus \Lambda_0, \Lambda_0)
  \label{eq:folding_V}
\end{align}
satisfies $V^\dag V = P^- \oplus (P^-)^{[\epsilon(\gamma)]}$, $V V^\dag = P^- + P^+ = 1_{\Lambda_0}$, and $V\tilde\rho(g) = \hat g_0 V$ ($g \in G$), so $\operatorname{Ind}_{G_+}^G([P^-]) = [(\Lambda_0, \hat g_0, 1_{\Lambda_0})] = 0$ and $\im F_c \subset \ker\operatorname{Ind}_{G_+}^G$.

Conversely, let $[(\Lambda_0, \hat g_0, Q)] \in \ker\operatorname{Ind}_{G_+}^G$.
By Eq.~\eqref{eq:MvN_anc_equiv}, there exist onsite $G$-representations $(\Lambda_{\rm anc}, \hat g_{0,{\rm anc}})$, $(\Lambda'_0, \hat g'_0)$ and a $G$-commuting quasilocal partial isometry $V_1$ such that $V_1^\dag V_1 = (Q \oplus Q^{[\epsilon(\gamma)]}) \oplus 1_{\Lambda_{\rm anc}}$ and $V_1 V_1^\dag = 1_{\Lambda'_0}$.
Note that $(\Lambda_{\rm anc}, \hat g_{0,{\rm anc}}) \oplus (\Lambda_{\rm anc}, c_g \hat g_{0,{\rm anc}})$ is isomorphic to $\operatorname{Ind}_{G_+}^G((\Lambda_{\rm anc}, \hat g_{0,{\rm anc}}|_{G_+}))$ via the onsite unitary ${\rm diag}(1, U_{\gamma,{\rm anc}}^\dag)\frac{1}{\sqrt{2}}\bigl(\begin{smallmatrix} 1 & 1 \\ 1 & -1 \end{smallmatrix}\bigr)$.
Taking the direct sum of $V_1$ with $(\Lambda_{\rm anc}, c_g \hat g_{0,{\rm anc}}, 1_{\Lambda_{\rm anc}})$ and setting $Q_1 := Q \oplus 1_{\Lambda_{\rm anc}}$ ($[Q_1] = [Q]$) and $(\wt\Lambda'_0, \tilde g'_0) := (\Lambda'_0 \oplus \Lambda_{\rm anc},\, \hat g'_0 \oplus c_g \hat g_{0,{\rm anc}})$ yields a $G$-commuting quasilocal partial isometry $V$ with $V^\dag V = Q_1 \oplus Q_1^{[\epsilon(\gamma)]}$ and $V V^\dag = 1_{\wt\Lambda'_0}$.
Since $\tau_z = {\rm diag}(1, -1)$ satisfies $\tilde\rho(g)\tau_z\tilde\rho(g)^{-1} = c_g \tau_z$, the operator
\begin{align}
  H' := V\,{\rm diag}(-Q_1,\, +Q_1^{[\epsilon(\gamma)]})V^\dag \;\in\; {\cal A}(\wt\Lambda'_0)
\end{align}
obeys $(H')^2 = 1_{\wt\Lambda'_0}$ and $\tilde g'_0 H'(\tilde g'_0)^{-1} = c_g H'$, defining $[(\wt\Lambda'_0, \tilde g'_0, H')] \in \wt K_0^d(G,\phi,z,c)$.
Its occupied projection $P'^- := (1_{\wt\Lambda'_0} - H')/2 = V\,{\rm diag}(Q_1, 0)V^\dag$ is $G_+$-equivariantly MvN equivalent to $Q_1$ via $V\binom{Q_1}{0}$, so $F_c([H']) = [Q_1] = [Q]$.

For statements (1) and (2), if a flattened $(G,c)$-symmetric $H_P$ ($H_P^2 = P$) exists on $\im P$, then for $P_H^\pm := \frac{P \pm H_P}{2}$ the partial isometry $V = (P_H^-\;\; U_{\gamma,0}(P_H^-)^{[\epsilon(\gamma)]})$ gives $V^\dag V = P_H^- \oplus (P_H^-)^{[\epsilon(\gamma)]}$ and $V V^\dag = P$.
Hence $\operatorname{Ind}_{G_+}^G([P_H^-]) = [P] = \alpha$, and $\ker\operatorname{Ind}_{G_+}^G = \im F_c$ fixes the coset~\eqref{eq:rigorous_coset_pinning}.
Conversely, if $\alpha = \operatorname{Ind}_{G_+}^G([(\Lambda_0, \hat g_0, Q)])$, setting $H_{\wt Q} := {\rm diag}(-Q, +Q^{[\epsilon(\gamma)]})$ on $\im\wt Q$ for $\wt Q = Q \oplus Q^{[\epsilon(\gamma)]}$ gives the required gapped Hamiltonian.
\end{proof}

\subsection{Generalized SSH map and weak phases}
\label{subsec:rigorous_SSH}

By Theorem~\ref{thm:rigorous_3term}(1), gaplessness is enforced in $d$ dimensions whenever $\alpha \notin \im\operatorname{Ind}_{G_+}^G$.
We next ask which $(d+1)$-dimensional topological phases host boundary states corresponding to this enforced gaplessness, and how the three-term exact sequence~\eqref{eq:rigorous_3term} extends to $(d+1)$ dimensions.

For any triple $(\Lambda_0, \hat g_0, P)$, form a $(d+1)$-dimensional onsite space with two sublattices carrying $c_g \hat g_0$ and $\hat g_0$ in each layer $x_{d+1} = m \in \Z$:
\begin{align}
  {\cal H}_{\rm bulk} &:= \big({\cal H}(\Lambda_0)_+ \oplus {\cal H}(\Lambda_0)_-\big) \otimes \ell^2(\Z), \notag\\
  \tilde g_0 &:= \begin{pmatrix}
    c_g \hat g_0 & 0 \\
    0 & \hat g_0
  \end{pmatrix} \otimes 1_\Z.
  \label{eq:SSH_bulk_rep}
\end{align}
Using the right shift $\hat S\ket{m} = \ket{m+1}$ and $U(P) := (1_{\Lambda_0} - P)\otimes 1_\Z + P\otimes \hat S$ from Eq.~\eqref{eq:SSH_unitary}, we define the generalized Su--Schrieffer--Heeger (SSH) Hamiltonian
\begin{align}
  \wt H(P) := \begin{pmatrix}
    0 & U(P)^\dag \\
    U(P) & 0
  \end{pmatrix},
  \label{eq:rigorous_H_SSH}
\end{align}
which satisfies $\wt H(P)^\dag = \wt H(P)$, $\wt H(P)^2 = 1$, and $\tilde g_0 \wt H(P) \tilde g_0^{-1} = c_g \wt H(P)$.
Here the sublattice operator $\mu_z = {\rm diag}(1, -1)$ is not imposed as a symmetry; we take the class of $\wt H(P)$ in $\wt K_0^{d+1}(G,\phi,z,c)$ under $(G,\phi,z,c)$ alone.

\begin{figure*}[t]
  \centering
  \begin{tikzpicture}[x=1cm, y=1cm, font=\small, >=Stealth]
    % L-shaped shaded contour for Pi_rest = Pi_{[0,L]} - P_{bdy,0}
    \filldraw[fill=blue!7, draw=blue!70!black, thick, rounded corners=6pt]
      (3.05, 1.48) -- (3.05, 2.38) -- (10.05, 2.38) -- (10.05, 0.32) -- (4.35, 0.32) -- (4.35, 1.48) -- cycle;
    \node[font=\footnotesize\bfseries, blue!75!black] at (6.55, 2.68) {$\Pi_{\rm rest} = \Pi_{[0,L]} - P_{{\rm bdy},0}$};

    % Top regime annotations
    \node[font=\footnotesize, gray!80!black] at (1.35, 2.68) {$\wt H(P)$ ($t=0$)};
    \node[font=\footnotesize, teal!75!black] at (11.35, 2.68) {$H_{\rm onsite}$ ($t=1$)};

    % Sublattice labels on left
    \node[anchor=east, font=\footnotesize] at (0.15, 1.95) {$+$ ($c_g\hat g_0$)};
    \node[anchor=east, font=\footnotesize] at (0.15, 0.75) {$-$ ($\hat g_0$)};

    % Cut lines at m = 0 and m = L
    \draw[very thick, dashed, red!75!black] (2.68, -0.15) -- (2.68, 2.48);
    \draw[very thick, dashed, teal!75!black] (10.48, -0.15) -- (10.48, 2.48);

    % Bonds on im P:
    % m <= 0: diagonal SSH dimers
    \draw[very thick, gray!85!black] (0.65, 1.95) -- (1.95, 0.75);
    \draw[thick, dashed, red!75!black] (1.95, 1.95) -- (3.45, 0.75);
    \node[red!80!black, fill=white, inner sep=0.6pt, font=\scriptsize\bfseries] at (2.68, 1.35) {$\times$};

    % Inside Pi_rest: smooth transition from diagonal to vertical dimers
    \draw[very thick, blue!75!black] (3.45, 1.95) -- (4.90, 0.75);
    \draw[thick, blue!65!black] (4.90, 1.95) -- (6.30, 0.75);
    \draw[thick, blue!65!black] (6.30, 1.95) -- (6.30, 0.75);
    \node[blue!70!black] at (7.25, 1.35) {$\cdots$};
    \draw[thin, blue!45!black] (7.55, 1.65) -- (8.25, 0.75);
    \draw[very thick, teal!75!black] (8.25, 1.95) -- (8.25, 0.75);
    \draw[very thick, teal!80!black] (9.60, 1.95) -- (9.60, 0.75);

    % Right of m = L: strictly vertical onsite dimers (zero bonds cut!)
    \draw[very thick, teal!80!black] (11.25, 1.95) -- (11.25, 0.75);

    % Lattice nodes (except isolated zero mode at (-, 0))
    \foreach \x in {0.65, 1.95, 3.45, 4.90, 6.30, 8.25, 9.60, 11.25} {
      \filldraw[fill=white, draw=black, thick] (\x, 1.95) circle (2.6pt);
    }
    \foreach \x in {0.65, 1.95, 4.90, 6.30, 8.25, 9.60, 11.25} {
      \fill[blue!75!black] (\x, 0.75) circle (2.6pt);
    }

    % Isolated boundary zero mode at (-, m=0)
    \filldraw[fill=red!80!black, draw=red!50!black, thick] (3.45, 0.75) circle (3.6pt);
    \node[font=\footnotesize\bfseries, red!80!black, anchor=east] at (2.52, 0.42) {$P_{{\rm bdy},0}$};
    \draw[->, thin, red!80!black] (2.56, 0.46) -- (3.30, 0.69);

    % Axis along x_{d+1} = m
    \draw[->, thick, gray!75!black] (0.25, -0.15) -- (11.95, -0.15) node[right, black, font=\footnotesize] {$x_{d+1}=m$};
    \foreach \x/\lbl in {0.65/-2, 1.95/-1, 3.45/0, 4.90/1, 6.30/2, 8.25/L\!-\!1, 9.60/L, 11.25/L\!+\!1} {
      \node[font=\footnotesize, anchor=north] at (\x, -0.18) {$\lbl$};
    }
  \end{tikzpicture}
  \caption{Half-space zero mode $P_{{\rm bdy},0}$ and textured Hamiltonian $H_{\rm text}$ in the proof of Theorem~\ref{thm:rigorous_SSH} (schematic of the $\im P$ sector).
  At the left cut $m = 0$, cutting the diagonal dimer $(+, -1)$--$(-, 0)$ of $\wt H(P)$ leaves an isolated zero mode $P_{{\rm bdy},0}$ on the lower sublattice $(-, 0)$, while the remaining half-space $\wt\Pi_{\geq 0}$ commutes with $H(0)$.
  Varying the bulk path $H(t)$ slowly across $0 \leq m \leq L$ reaches the layer-diagonal onsite coupling $H_{\rm onsite}$ at the right cut $m = L$, which can be truncated without cutting bonds, confining a gapped $d$-dimensional $(G,c)$-symmetric Hamiltonian onto the finite-slab subspace $\Pi_{\rm rest} = \Pi_{[0, L]} - P_{{\rm bdy},0}$ enclosed in blue.}
  \label{fig:SSH_slab_interp}
\end{figure*}
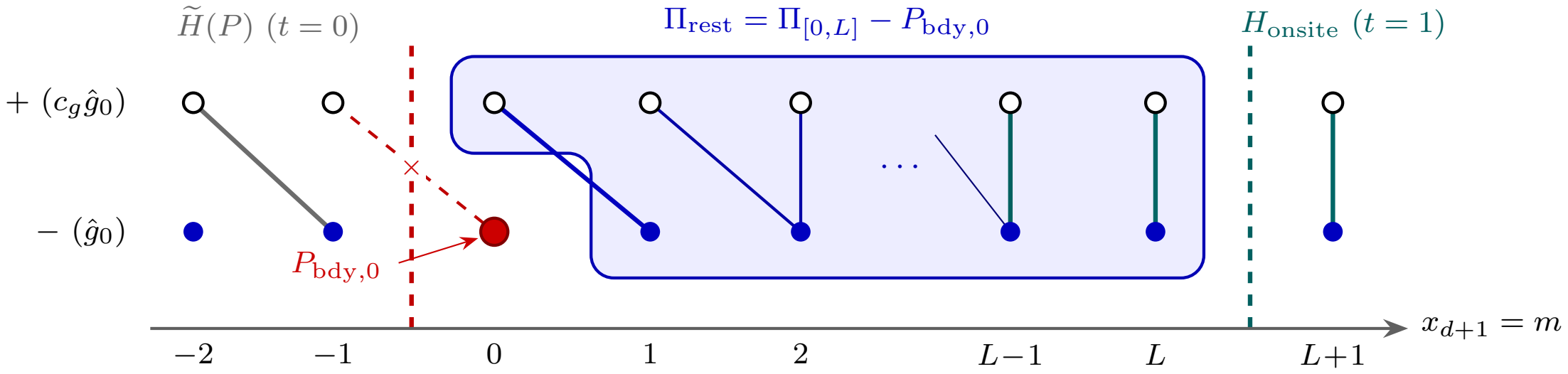

Truncating $\wt H(P)$ to the half-space $x_{d+1} \geq 0$ gives $H_{\rm half}(P) := \Pi_{\geq 0} \wt H(P) \Pi_{\geq 0}$.
Since $U_{\rm half}(P) := \Pi_{\geq 0} U(P) \Pi_{\geq 0}$ satisfies $U_{\rm half}(P)^\dag U_{\rm half}(P) = \Pi_{\geq 0}$ and $U_{\rm half}(P) U_{\rm half}(P)^\dag = \Pi_{\geq 0} - P\otimes\ket{0}\bra{0}$, we obtain
\begin{align}
  H_{\rm half}(P)^2 = \begin{pmatrix}
    \Pi_{\geq 0} & 0 \\
    0 & \Pi_{\geq 0} - P \otimes \ket{0}\bra{0}
  \end{pmatrix}.
  \label{eq:SSH_half_sq}
\end{align}
Thus $H_{\rm half}(P)$ hosts a zero-mode subspace $\ker H_{\rm half}(P) = \im P_{{\rm bdy},0}$ with $P_{{\rm bdy},0} := {\rm diag}(0,\, P \otimes \ket{0}\bra{0})$, localized on the lower sublattice at the boundary $x_{d+1} = 0$ and detached from the bulk spectrum at $\pm 1$ (left side of Fig.~\ref{fig:SSH_slab_interp}), on which $\tilde g_0$ restricts to $\hat g_0|_{\im P}$.

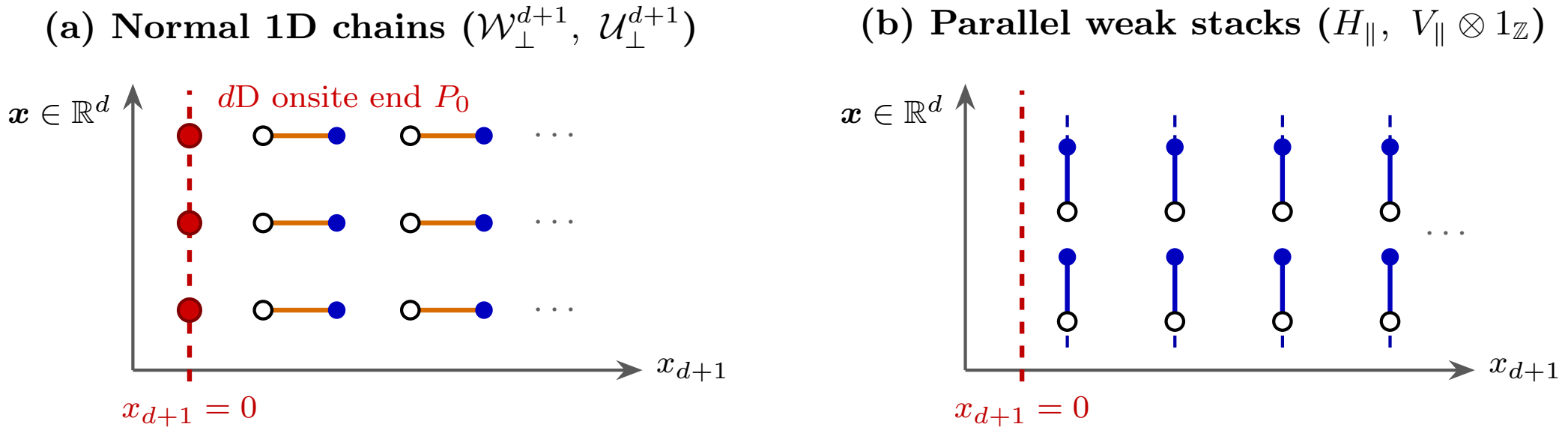
\begin{figure*}[t]
  \centering
  \begin{tikzpicture}[x=1cm, y=1cm, font=\small, >=Stealth]
    % Panel (a): Boundary-normal 1D chains W_perp / U_perp
    \begin{scope}[shift={(0,0)}]
      \node[font=\small\bfseries] at (2.55, 3.18) {(a) Normal 1D chains (${\cal W}_\perp^{d+1},\ {\cal U}_\perp^{d+1}$)};
      \draw[->, gray!70!black, thick] (0.45, 0.15) -- (4.95, 0.15) node[right, black, font=\footnotesize] {$x_{d+1}$};
      \draw[->, gray!70!black, thick] (0.45, 0.15) -- (0.45, 2.68);
      \node[anchor=east, font=\footnotesize] at (0.38, 2.45) {$\bx \in \R^d$};
      \draw[very thick, dashed, red!75!black] (0.95, 0.05) -- (0.95, 2.62);
      \node[font=\footnotesize, red!75!black, anchor=north] at (0.95, 0.03) {$x_{d+1}=0$};

      \foreach \y in {0.68, 1.45, 2.22} {
        % Horizontal decoupled 1D SSH chains along x_{d+1}
        \filldraw[fill=red!80!black, draw=red!50!black, thick] (0.95, \y) circle (2.8pt);
        \draw[very thick, orange!85!black] (1.60, \y) -- (2.25, \y);
        \filldraw[fill=white, draw=black, thick] (1.60, \y) circle (2.2pt);
        \fill[blue!75!black] (2.25, \y) circle (2.2pt);

        \draw[very thick, orange!85!black] (2.90, \y) -- (3.55, \y);
        \filldraw[fill=white, draw=black, thick] (2.90, \y) circle (2.2pt);
        \fill[blue!75!black] (3.55, \y) circle (2.2pt);
        \node[gray!75!black] at (4.20, \y) {$\cdots$};
      }
      \node[font=\footnotesize, red!80!black, anchor=west] at (1.08, 2.55) {$d$D onsite end $P_0$};
    \end{scope}

    % Panel (b): Boundary-parallel weak stacks H_parallel / V_parallel \otimes 1_Z
    \begin{scope}[shift={(7.35,0)}]
      \node[font=\small\bfseries] at (2.55, 3.18) {(b) Parallel weak stacks ($H_\parallel,\ V_\parallel \otimes 1_\Z$)};
      \draw[->, gray!70!black, thick] (0.45, 0.15) -- (4.95, 0.15) node[right, black, font=\footnotesize] {$x_{d+1}$};
      \draw[->, gray!70!black, thick] (0.45, 0.15) -- (0.45, 2.68);
      \node[anchor=east, font=\footnotesize] at (0.38, 2.45) {$\bx \in \R^d$};
      \draw[very thick, dashed, red!75!black] (0.95, 0.05) -- (0.95, 2.62);
      \node[font=\footnotesize, red!75!black, anchor=north] at (0.95, 0.03) {$x_{d+1}=0$};

      \foreach \x in {1.35, 2.30, 3.25, 4.20} {
        % Vertical decoupled chains parallel to the boundary
        \draw[thick, densely dashed, blue!65!black] (\x, 0.35) -- (\x, 0.58);
        \draw[very thick, blue!75!black] (\x, 0.58) -- (\x, 1.15);
        \draw[very thick, blue!75!black] (\x, 1.55) -- (\x, 2.12);
        \draw[thick, densely dashed, blue!65!black] (\x, 2.12) -- (\x, 2.42);
        \filldraw[fill=white, draw=black, thick] (\x, 0.58) circle (2.2pt);
        \fill[blue!75!black] (\x, 1.15) circle (2.2pt);
        \filldraw[fill=white, draw=black, thick] (\x, 1.55) circle (2.2pt);
        \fill[blue!75!black] (\x, 2.12) circle (2.2pt);
      }
      \node[gray!75!black] at (4.72, 1.35) {$\cdots$};
    \end{scope}
  \end{tikzpicture}
  \caption{Contrast between the two types of weak phases appearing in the $(d+1)$-dimensional real-space classification.
  (a) Bundles of decoupled one-dimensional chains along the normal direction $x_{d+1}$ generated from a $d$-dimensional onsite projection $P_0$ via $\wt H(P_0)$ (${\cal W}_\perp^{d+1}$ and ${\cal U}_\perp^{d+1}$), quotiented out in the first step to make $\delta$ and $\varsigma$ well defined.
  (b) Stacks of lower-dimensional phases running parallel to the boundary inside each layer $x_{d+1} = {\rm const.}$ ($H_\parallel$ and $V_\parallel \otimes 1_\Z$), which do not intersect the boundary cut at $x_{d+1} = 0$, hence never appear in $\im\delta$ (and satisfy $\overline{\beta} = 0$), and are removed when passing to the strong-phase quotient.}
  \label{fig:weak_obstructions}
\end{figure*}

Let us check whether $(\Lambda_0, \hat g_0, P) \mapsto [\wt H(P)]$ defines a homomorphism from $\wt K_0^d(G,\phi,z)$ to $\wt K_0^{d+1}(G,\phi,z,c)$:
\begin{itemize}
  \item \emph{Invariance under MvN equivalence}:
  If $V^\dag V = P$ and $V V^\dag = P'$, the rotation $W_\theta$ in Eq.~\eqref{eq:MvN_rotation} gives a continuous path of projections $P(\theta) = W_\theta(P \oplus 0)W_\theta^\dag$ from $P \oplus 0$ to $0 \oplus P'$.
  Since $\wt H(0) = \mu_x \otimes 1_\Z$ is onsite in $(d+1)$ dimensions ($[\wt H(0)] = 0$), we obtain $[\wt H(P)] = [\wt H(P')] \in \wt K_0^{d+1}(G,\phi,z,c)$.
  \item \emph{Nonvanishing on $d$-dimensional onsite projections $P_0$}:
  In Definition~\ref{dfn:rigorous_K0_proj}, any $d$-dimensional onsite projection $P_0$ ($[\Pi_{\bx}^{\R^d}, P_0] = 0$) satisfies $[P_0] = 0 \in \wt K_0^d(G,\phi,z)$.
  However, $\wt H(P_0)$ is a stack of decoupled one-dimensional SSH chains running along $x_{d+1}$ from each site $\bx$ [Fig.~\ref{fig:weak_obstructions}(a)].
  For $c_\gamma = -1$, $\tilde\gamma_0$ in Eq.~\eqref{eq:SSH_bulk_rep} commutes with $\mu_z$, forbidding the onsite mass $\mu_z \otimes 1_\Z$.
  Hence, whenever the one-dimensional classification contains $\Z$ (as in classes AIII, BDI, and CII), $\wt H(P_0)$ remains nonzero in $\wt K_0^{d+1}(G,\phi,z,c)$ as a weak phase (Remark~\ref{rem:weak_roe}).
\end{itemize}

To obtain a well-defined map from $\wt K_0^d(G,\phi,z)$, we quotient out these normal-direction one-dimensional SSH chains from the target group.
By Eq.~\eqref{eq:rigorous_inverse} and $\mu_z(-\wt H(P_0))\mu_z^\dag = \wt H(P_0)$, we have $-[\wt H(\Lambda_0, \hat g_0, P_0)] = [\wt H(\Lambda_0, c_g\hat g_0, P_0)]$, so
\begin{align}
  {\cal W}_\perp^{d+1} &:= \Big\{\big[\wt H(\Lambda_0, \hat g_0, P_0)\big] \;\Big|\; [\Pi_{\bx}^{\R^d}, P_0] = 0\Big\} \notag\\
  &\;\subset\; \wt K_0^{d+1}(G,\phi,z,c)
  \label{eq:W_perp_def}
\end{align}
is already a subgroup of $\wt K_0^{d+1}(G,\phi,z,c)$.
Restricted to $G_+$, $\tilde g_0|_{G_+}$ commutes with $\mu_z \otimes 1_\Z$, so the path $\cos\theta\,\wt H(P) + \sin\theta\,(\mu_z \otimes 1_\Z)$ gives $F_c^{d+1}([\wt H(P)]) = 0$ for every $P$; in particular, ${\cal W}_\perp^{d+1} \subset \ker F_c^{d+1}$.
Under a general equivalence $P \sim_P P'$ with ancillas, the ancilla piece of $\wt H(P \oplus 1_{\Lambda_{\rm anc}}) \cong \wt H(P) \oplus \wt H(1_{\Lambda_{\rm anc}})$ lies in ${\cal W}_\perp^{d+1}$.
Setting $\overline{K}_0^{d+1}(G,\phi,z,c) := \wt K_0^{d+1}(G,\phi,z,c) / {\cal W}_\perp^{d+1}$ with induced forgetful map $\overline{F}_c: \overline{K}_0^{d+1}(G,\phi,z,c) \to \wt K_0^{d+1}(G_+,\phi_+,z_+)$, we obtain a well-defined homomorphism
\begin{align}
  \delta: \wt K_0^d(G,\phi,z) &\lto \overline{K}_0^{d+1}(G,\phi,z,c), \notag\\
  \delta([(\Lambda_0, \hat g_0, P)]) &:= [\wt H(P)] \bmod {\cal W}_\perp^{d+1}.
\end{align}

\begin{thm}[Four-term exact sequence and $(d+1)$-dimensional bulk-boundary correspondence]
\label{thm:rigorous_SSH}
When $G_+ = \ker c \subsetneq G$, in the sequence
\begin{widetext}
\begin{align}
  \wt K_0^d(G,\phi,z,c) \xrightarrow{F_c}
  \wt K_0^d(G_+,\phi_+,z_+) \xrightarrow{\operatorname{Ind}_{G_+}^G}
  \wt K_0^d(G,\phi,z) \xrightarrow{\;\delta\;}
  \overline{K}_0^{d+1}(G,\phi,z,c) \xrightarrow{\overline{F}_c}
  \wt K_0^{d+1}(G_+,\phi_+,z_+),
  \label{eq:rigorous_4term}
\end{align}
\end{widetext}
we have $\ker\delta = \im\operatorname{Ind}_{G_+}^G$ and $\overline{F}_c \circ \delta = 0$.
In particular, $\alpha \in \wt K_0^d(G,\phi,z)$ enforces gaplessness in $d$ dimensions if and only if $\delta(\alpha) \neq 0 \in \overline{K}_0^{d+1}(G,\phi,z,c)$.
\end{thm}

\begin{proof}
We already showed $\overline{F}_c \circ \delta = 0$.
For an induced projection $\wt Q = Q \oplus Q^{[\epsilon(\gamma)]}$, the Pauli matrix $\tau_z$ on the two blocks satisfies $\tilde\rho(g)\tau_z\tilde\rho(g)^{-1} = c_g\tau_z$, so $(\mu_z \otimes \tau_z) \otimes 1_\Z$ is an onsite $(G,c)$-symmetric mass anticommuting with $\wt H(\wt Q)$.
This deforms $\wt H(\wt Q)$ to an onsite Hamiltonian without closing the gap, giving $\im\operatorname{Ind}_{G_+}^G \subset \ker\delta$.

Conversely, suppose $\delta([(\Lambda_0, \hat g_0, P)]) = 0$.
Adding a $d$-dimensional onsite projection $(c_g\hat g'_0, P_0)$ to $P$ if needed [Eq.~\eqref{eq:W_perp_def}], we may take $[\wt H(P)] = 0 \in \wt K_0^{d+1}(G,\phi,z,c)$.
After adding a $(d+1)$-dimensional onsite ancilla $H_{0,{\rm anc}}$, there is a continuous flattened $(G,c)$-symmetric path $t \in [0, 1] \mapsto H(t)$, $H(t)^2 = 1$, from $H(0) = \wt H(P) \oplus H_{0,{\rm anc}}$ to a layer-diagonal onsite Hamiltonian $H(1) = H_{\rm onsite}$.
Varying $t$ slowly across a wide slab $0 \leq m \leq L$, we form a gapped $(G,c)$-symmetric textured Hamiltonian $H_{\rm text}$ (Fig.~\ref{fig:SSH_slab_interp}).
For $m \leq 0$, $H_{\rm text}$ agrees with $H(0)$, where only the diagonal dimer $(+, -1)$--$(-, 0)$ crosses $m = 0$; removing the zero mode $P_{{\rm bdy},0}$ at $(-, 0)$ leaves $\wt\Pi_{\geq 0} := \Pi_{\geq 0} - P_{{\rm bdy},0}$ commuting with $H_{\rm text}$.
For $m \geq L$, $H_{\rm text}$ agrees with the layer-diagonal $H_{\rm onsite}$ and commutes with $\Pi_{\leq L}$ without cutting any bonds~\footnote{Explicitly, choose $0 = t_0 < t_1 < \dots < t_N = 1$ with $\|H(t_k) - H(t_{k-1})\| < \frac{1}{4}$, a step width $\Delta L$ ($L := N\Delta L$), and slowly varying real functions $\{\chi_k(m)\}_{k=0}^N$ satisfying $\sum_{k=0}^N \chi_k(m)^2 = 1$, $\chi_0(m) = 1$ for $m \leq 0$, $\chi_N(m) = 1$ for $m \geq L$, and $\chi_j$ supported so that only $\chi_{j-1}$ and $\chi_j$ are nonzero on $[(j-1)\Delta L, j\Delta L]$. With $\Pi_m$ the projection onto layer $x_{d+1} = m$ and $\hat\chi_k := \sum_{m \in \Z} \chi_k(m)\Pi_m$, define $H_{\rm text} := \sum_{k=0}^N \hat\chi_k H(t_k) \hat\chi_k$. Since $\|[H(t_k), \hat\chi_k]\| = O(1/\Delta L)$, $\hat\chi_k\hat\chi_l = 0$ for $|k-l| \geq 2$, $\|H(t_k)H(t_l) - 1\| < \frac{1}{4}$ for $|k-l| \leq 1$, and $\sum_{k,l}\hat\chi_k^2\hat\chi_l^2 = 1$, we have $H_{\rm text}^2 \geq \frac{1}{2}$ for large $\Delta L$. Moreover, $\hat\chi_k$ ($1 \leq k \leq N-1$) is supported on $1 \leq m \leq L-1$, so $[H(0), \wt\Pi_{\geq 0}] = 0$ and $[H_{\rm onsite}, \Pi_{\leq L}] = 0$ imply $[H_{\rm text}, \wt\Pi_{\geq 0}] = [H_{\rm text}, \Pi_{\leq L}] = 0$.}.
Inside the finite-thickness $d$-dimensional onsite slab $\Pi_{[0, L]} = P_{{\rm bdy},0} + \Pi_{\rm rest}$, the projection $\Pi_{\rm rest} := \wt\Pi_{\geq 0}\Pi_{\leq L}$ (blue region in Fig.~\ref{fig:SSH_slab_interp}) therefore commutes with $H_{\rm text}$, and $\sgn(H_{\rm text})\Pi_{\rm rest}$ defines a flattened $(G,c)$-symmetric Hamiltonian on $\im\Pi_{\rm rest}$.
Theorem~\ref{thm:rigorous_3term}(1) gives $[\Pi_{\rm rest}] \in \im\operatorname{Ind}_{G_+}^G$, and $[\Pi_{[0, L]}] = 0 \in \wt K_0^d(G,\phi,z)$ then yields $[P] = [P_{{\rm bdy},0}] = -[\Pi_{\rm rest}] \in \im\operatorname{Ind}_{G_+}^G$.
\end{proof}

Is Eq.~\eqref{eq:rigorous_4term} also exact at $\overline{K}_0^{d+1}(G,\phi,z,c)$, i.e., $\im\delta = \ker\overline{F}_c$?
Here a second obstruction from weak phases appears [Fig.~\ref{fig:weak_obstructions}(b)].
Quotienting by ${\cal W}_\perp^{d+1}$ removes only one-dimensional chains along the normal direction $x_{d+1}$, leaving weak phases parallel to the boundary inside $\overline{K}_0^{d+1}(G,\phi,z,c)$.
For example, in class AIII ($G = \Z_2^\G$, $c_\G = -1$, $G_+ = \{1\}$) for $d = 1$, stacking one-dimensional SSH chains along $x_1$ across $x_2$, $H_\parallel = \bigl(\begin{smallmatrix} 0 & \hat S_1^\dag \\ \hat S_1 & 0 \end{smallmatrix}\bigr) \otimes 1_{x_2}$, becomes trivial in class A after forgetting $\hat\G$, so $\overline{F}_c([H_\parallel]) = 0 \in \wt K_0^2$.
Yet $\wt K_0^1(\Z_2^\G) = 0$ implies $\im\delta = 0$, so $[H_\parallel] \notin \im\delta$.
With weak phases retained, one generally has $\im\delta \subsetneq \ker\overline{F}_c$, and restoring exactness at $\overline{K}_0^{d+1}$ requires quotienting out boundary-parallel weak phases as well.

\subsection{The \texorpdfstring{$(d+1)$}{(d+1)}-dimensional quasilocal unitary group \texorpdfstring{$\wt K_1^{d+1}$}{K1} and derivation of the exact sequence in \texorpdfstring{Sec.~\ref{sec:strong_formulation}}{Sec. III}}
\label{subsec:rigorous_K1_unification}

Finally, we generalize $U(P)$ in Eq.~\eqref{eq:rigorous_H_SSH} to arbitrary $(d+1)$-dimensional quasilocal unitaries to define $\wt K_1^{d+1}(G,\phi,z)$, extract its boundary projection, and recover the boundary isomorphism $\p$, the relation $\im\pi = \ker f_c$, and the exact sequence~\eqref{eq:5term_exact} of Sec.~\ref{sec:strong_formulation} modulo weak phases.

Consider triples $(\Lambda_0, \hat g_0, V)$ of a $(d+1)$-dimensional onsite $(G,\phi,z)$ representation $(\Lambda_0, \hat g_0)$ and a $G$-commuting quasilocal unitary $V \in {\cal U}(\Lambda_0)$ ($\hat g_0 V \hat g_0^{-1} = V$).
Modulo adding $(d+1)$-dimensional onsite $G$-commuting unitaries $(\Lambda_{\rm anc}, \hat g_{0,{\rm anc}}, V_0)$ ($[\Pi_x, V_0] = 0$) and continuous paths of $G$-commuting quasilocal unitaries, these triples form an Abelian group $\wt K_1^{d+1}(G,\phi,z)$ under direct sum, with inverse $-[(\Lambda_0, \hat g_0, V)] = [(\Lambda_0, \hat g_0, V^\dag)]$.
As in Sec.~\ref{subsec:calc_method}, the map $V \leftrightarrow \wt H_V = \bigl(\begin{smallmatrix} 0 & V^\dag \\ V & 0 \end{smallmatrix}\bigr)$ identifies $\wt K_1^{d+1}(G,\phi,z)$ with the $(d+1)$-dimensional reduced $K_0$ group with sublattice chiral symmetry $\Sigma = \mu_z$.
As in Eq.~\eqref{eq:W_perp_def}, for a $d$-dimensional onsite projection $P_0$ ($[\Pi_{\bx}^{\R^d}, P_0] = 0$), the shift unitary $U(P_0) = (1_{\Lambda_0} - P_0)\otimes 1_\Z + P_0\otimes \hat S$ can remain nonzero in $\wt K_1^{d+1}(G,\phi,z)$ as a stack of normal-direction one-dimensional shifts.
We therefore quotient out the subgroup ${\cal U}_\perp^{d+1} := \big\langle [U(\Lambda_0, \hat g_0, P_0)] \;\big|\; [\Pi_{\bx}^{\R^d}, P_0] = 0 \big\rangle$ and set $\overline{K}_1^{d+1}(G,\phi,z) := \wt K_1^{d+1}(G,\phi,z) / {\cal U}_\perp^{d+1}$, obtaining the suspension map
\begin{align}
  \varsigma: \wt K_0^d(G,\phi,z) &\lto \overline{K}_1^{d+1}(G,\phi,z), \notag\\
  \varsigma([(\Lambda_0, \hat g_0, P)]) &:= [(\Lambda_0 \times \Z, \hat g_0 \otimes 1_\Z, U(P))] \bmod {\cal U}_\perp^{d+1}.
\end{align}

\begin{figure*}[t]
  \centering
  \begin{tikzpicture}[x=1cm, y=1cm, font=\small, >=Stealth]
    % Panel (a): Spatial profiles of Pi_{>=0}, V Pi_{>=R} V^\dagger, and \tilde P_R
    \begin{scope}[shift={(0,0)}]
      \node[font=\small\bfseries] at (2.85, 2.98) {(a) Spatial profile and slab $[0, 2R]$};

      % Shaded slab [0, 2R]
      \fill[orange!12] (0.80, 0.35) rectangle (4.60, 2.45);
      \draw[dotted, thick, gray!75!black] (2.70, 0.35) -- (2.70, 2.45);
      \draw[dashed, thick, orange!80!black] (4.60, 0.35) -- (4.60, 2.45);

      % Axes
      \draw[->, thick, gray!75!black] (-0.65, 0.35) -- (6.15, 0.35) node[right, black, font=\footnotesize] {$x_{d+1}$};
      \draw[->, thick, gray!75!black] (0.80, 0.05) -- (0.80, 2.65);
      \node[anchor=east, font=\footnotesize] at (0.74, 2.25) {$1$};
      \node[anchor=north east, font=\footnotesize] at (0.78, 0.34) {$0$};
      \node[anchor=north, font=\footnotesize] at (2.70, 0.32) {$R$};
      \node[anchor=north, font=\footnotesize, orange!85!black] at (4.60, 0.32) {$2R$};

      % Step function Pi_{>=0}
      \draw[thick, densely dashed, gray!70!black] (-0.55, 0.35) -- (0.80, 0.35) -- (0.80, 2.25) -- (5.95, 2.25);
      \node[font=\footnotesize, gray!80!black] at (1.52, 2.46) {$\Pi_{\geq 0}$};

      % Smoothed shifted projection V Pi_{>=R} V^\dagger
      \draw[very thick, blue!75!black, smooth, domain=-0.55:5.95, samples=55]
        plot (\x, {0.35 + 1.90/(1 + exp(-2.1*(\x - 2.70)))});
      \node[font=\footnotesize, blue!80!black, anchor=west] at (4.82, 1.65) {$V\Pi_{\geq R}V^\dag$};
      \draw[->, thin, blue!80!black] (5.25, 1.84) -- (5.05, 2.18);

      % Difference \tilde P_R = Pi_{>=0} - V Pi_{>=R} V^\dagger
      \draw[very thick, red!80!black, smooth, domain=-0.55:0.80, samples=20]
        plot (\x, {0.35 - 1.90/(1 + exp(-2.1*(\x - 2.70)))});
      \draw[very thick, red!80!black] (0.80, {0.35 - 1.90/(1 + exp(2.1*1.90))}) -- (0.80, {2.25 - 1.90/(1 + exp(2.1*1.90))});
      \draw[very thick, red!80!black, smooth, domain=0.80:5.95, samples=45]
        plot (\x, {2.25 - 1.90/(1 + exp(-2.1*(\x - 2.70)))});
      \node[font=\footnotesize\bfseries, red!80!black] at (1.78, 1.58) {$\wt P_R$};
      \node[font=\scriptsize, red!75!black] at (-0.08, 0.82) {$O(e^{-R/2\xi})$};
      \draw[->, thin, red!75!black] (0.06, 0.65) -- (0.62, 0.33);
    \end{scope}

    % Panel (b): Spectrum of P_{R,slab} and spectral projection at 1/2
    \begin{scope}[shift={(8.15,0)}]
      \node[font=\small\bfseries] at (2.35, 2.98) {(b) Spectral projection of $P_{R,{\rm slab}}$};

      % Shaded selection window (1/2, \infty)
      \filldraw[fill=red!8, draw=red!70!black, rounded corners=4pt, thick] (2.25, 0.68) rectangle (4.48, 2.08);
      \node[font=\footnotesize\bfseries, red!80!black] at (3.38, 1.80) {$P_{{\rm bdy},R}$};

      % Threshold line at 1/2
      \draw[very thick, dashed, red!75!black] (2.25, 0.18) -- (2.25, 2.38);

      % Eigenvalue axis
      \draw[->, thick, gray!75!black] (-0.25, 1.15) -- (4.78, 1.15) node[right, black, font=\footnotesize] {$\lambda$};
      \foreach \x/\lbl in {0.55/0, 2.25/\frac{1}{2}, 3.95/1} {
        \draw[thick] (\x, 1.07) -- (\x, 1.23);
        \node[font=\footnotesize, anchor=north] at (\x, 0.18) {$\lbl$};
      }

      % Eigenvalue clusters near 0 and near 1
      \foreach \x in {0.32, 0.44, 0.53, 0.61, 0.74, 0.88} {
        \fill[gray!75!black] (\x, 1.15) circle (2.0pt);
      }
      \foreach \x in {3.58, 3.74, 3.86, 3.94, 4.03, 4.14} {
        \fill[red!80!black] (\x, 1.15) circle (2.2pt);
      }

      % Spectral gap arrow
      \draw[<->, thick, blue!75!black] (1.05, 1.42) -- (3.40, 1.42);
      \node[font=\scriptsize, blue!80!black, fill=white, inner sep=1pt] at (2.25, 1.42) {Gap};
    \end{scope}
  \end{tikzpicture}
  \caption{Extraction of a $d$-dimensional boundary projection $P_{{\rm bdy},R}$ from a general $(d+1)$-dimensional quasilocal unitary $V$.
  (a) Because of exponential tails, $V\Pi_{\geq R}V^\dag$ leaks into $x_{d+1} < 0$ by $O(e^{-R/(2\xi)})$ so that $\wt P_R = \Pi_{\geq 0} - V\Pi_{\geq R}V^\dag$ deviates slightly from an exact projection, while its tails outside the finite-thickness slab $[0, 2R]$ decay exponentially in $R$.
  (b) For sufficiently large $R$, the slab truncation $P_{R,{\rm slab}} = \Pi_{[0, 2R]}\wt P_R \Pi_{[0, 2R]}$ satisfies $\|P_{R,{\rm slab}}^2 - P_{R,{\rm slab}}\| < \frac{1}{4}$, separating its eigenvalues $\lambda$ into clusters near $0$ and $1$ with a gap around $\lambda = \frac{1}{2}$ so that $\mathbf{1}_{(1/2,\infty)}(P_{R,{\rm slab}})$ defines an exact $d$-dimensional orthogonal projection $P_{{\rm bdy},R}$.}
  \label{fig:quasilocal_Pbdy}
\end{figure*}
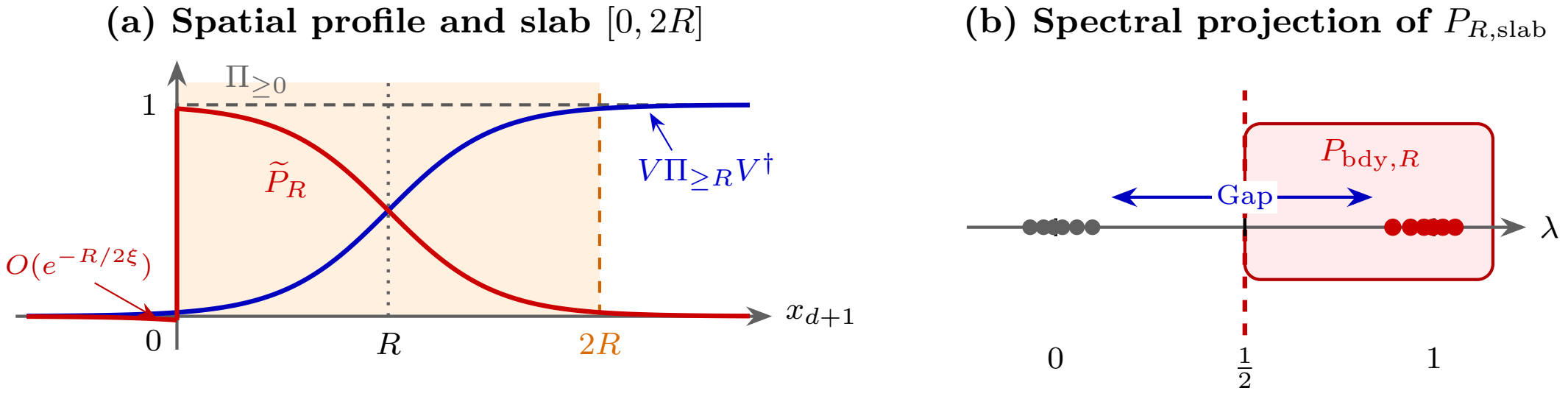

Conversely, we construct a boundary map $\beta$ extracting a $d$-dimensional projection from any $[(\Lambda_0, \hat g_0, V)] \in \wt K_1^{d+1}(G,\phi,z)$, corresponding to $\partial$ in Sec.~\ref{subsec:exact_sequence}.
Whereas $U(P)$ has range $1$ along $x_{d+1}$ so that $\Pi_{\geq 0} - U(P)\Pi_{\geq 0}U(P)^\dag = P\otimes\ket{0}\bra{0}$ is already an exact projection, a general quasilocal unitary $V$ has exponential tails, $\|\Pi_{\bm{x}} V \Pi_{\bm{y}}\| \leq C e^{-\|\bm{x}-\bm{y}\|/\xi}$.
For an integer $R \geq 0$, the difference $\wt P_R := \Pi_{\geq 0} - V\Pi_{\geq R}V^\dag$ of the projections $P_1 := \Pi_{\geq 0}$ and $Q_R := V\Pi_{\geq R}V^\dag$ satisfies
\begin{align}
  (\wt P_R)^2 - \wt P_R = (1 - P_1)Q_R + Q_R(1 - P_1),
\end{align}
and is not an exact projection unless $\Pi_{< 0} V \Pi_{\geq R} = 0$ (finite range $< R$).
Still, $\|\wt P_R^2 - \wt P_R\| \leq 2\|\Pi_{< 0} V \Pi_{\geq R}\|$, and since $\|x - y\| \geq \frac{1}{2}R + \frac{1}{2}\|x - y\|$ for $x_{d+1} < 0$ and $y_{d+1} \geq R$, Eq.~\eqref{eq:ULF_def} gives $\|\Pi_{< 0} V \Pi_{\geq R}\| \leq C' e^{-R/(2\xi)}$ for some constant $C' > 0$.
Leakage into $x_{d+1} > 2R$ obeys the same bound $\|\Pi_{> 2R}\wt P_R\| = \|\Pi_{> 2R} V \Pi_{< R} V^\dag\| \leq C' e^{-R/(2\xi)}$, so the truncation $P_{R,{\rm slab}} := \Pi_{[0, 2R]} \wt P_R \Pi_{[0, 2R]}$ to the finite slab $[0, 2R]$ satisfies $\|P_{R,{\rm slab}}^2 - P_{R,{\rm slab}}\| < \frac{1}{4}$ for large $R$.
Its spectrum therefore has a gap at $\frac{1}{2}$ (Fig.~\ref{fig:quasilocal_Pbdy}), and the spectral projection $P_{{\rm bdy},R} := \mathbf{1}_{(1/2, \infty)}(P_{R,{\rm slab}})$ defines a $G$-commuting quasilocal projection on the $d$-dimensional slab.
Increasing $R \to R + 1$ changes $\wt P_R$ by $V\Pi_{\{R\}}V^\dag$, which is equivalent via $V\Pi_{\{R\}}$ to the onsite layer $\Pi_{\{R\}} \sim_P 0$, while for an onsite unitary $V_0$ we have $\wt P_R = \Pi_{[0, R-1]} \sim_P 0$.
Hence
\begin{align}
  \beta: \wt K_1^{d+1}(G,\phi,z) &\lto \wt K_0^d(G,\phi,z), \notag\\
  \beta([V]) &:= [(\Lambda_{[0, 2R]}, \hat g_0, P_{{\rm bdy},R})]
\end{align}
is a well-defined homomorphism independent of sufficiently large $R$.

For any $(\Lambda_0, \hat g_0, P)$, the first term in $\Pi_{\geq 0} - U(P)\Pi_{\geq R}U(P)^\dag = 1_{\Lambda_0}\otimes \Pi_{[0, R-1]} + P\otimes \ket{R}\bra{R}$ is onsite in $d$ dimensions and vanishes, so $\beta([U(P)]) = [P]$.
In particular, ${\cal U}_\perp^{d+1} \subset \ker\beta$, and $\beta$ induces $\overline{\beta}: \overline{K}_1^{d+1}(G,\phi,z) \to \wt K_0^d(G,\phi,z)$ satisfying $\overline{\beta} \circ \varsigma = {\rm id}$.
The reverse composition $\varsigma \circ \overline{\beta}$ is not the identity because boundary-parallel stacks $V_\parallel \otimes 1_\Z$ commute with $\Pi_{\geq 0}$ and lie in $\ker\overline{\beta}$ [Fig.~\ref{fig:weak_obstructions}(b)].

Finally, for $d \geq 1$, quotienting out all weak phases from lower-dimensional stacks produces the strong-phase groups $\wt K_0^d(G,\phi,z,c) \twoheadrightarrow \mathrm{fGS}_{(G,c)}^d$, $\wt K_0^d(G,\phi,z) \twoheadrightarrow \mathrm{fGS}_G^d$, and $\overline{K}_1^{d+1}(G,\phi,z) \twoheadrightarrow \mathrm{fGU}_G^{d+1}$ of Sec.~\ref{sec:strong_formulation} (for $d = 0$, $\mathrm{fGS}_G^0 \cong \mathrm{fGU}_G^1$ is $\wt K_1^1(G,\phi,z)$ without quotienting by ${\cal U}_\perp^1$).
Once boundary-parallel weak phases are quotiented out, $\overline{\beta}$ and $\varsigma$ become mutually inverse isomorphisms, giving $\p: \mathrm{fGU}_G^{d+1} \xrightarrow{\sim} \mathrm{fGS}_G^d$.
For an onsite $(G,c)$-symmetric reference $H_0$, under $\tilde g_0 = {\rm diag}(c_g\hat g_0, \hat g_0)$ in Eq.~\eqref{eq:SSH_bulk_rep}, $\wt H_V = \bigl(\begin{smallmatrix} 0 & V^\dag \\ V & 0 \end{smallmatrix}\bigr)$ anticommutes with ${\rm diag}(-H_0, V H_0 V^\dag)$.
The linear path $\cos\theta\,\wt H_V + \sin\theta\,{\rm diag}(-H_0, V H_0 V^\dag)$ and Eq.~\eqref{eq:rigorous_inverse} then give $[\wt H_V] = [V H_0 V^\dag] - [H_0] = \pi([V])$, confirming that ${\cal M}_1 \hookrightarrow {\cal M}_0$ in Sec.~\ref{subsec:calc_method} induces $\pi$ and that $\delta = \pi \circ \p^{-1}$ upon setting $V = U(P)$.
Lastly, if $[H] \in \ker f_c \subset \mathrm{fGS}_{(G,c)}^{d+1}$ relative to $H_0 = P_0^+ - P_0^-$ ($P_0^+ = \hat\gamma_0 P_0^- \hat\gamma_0^{-1}$), then after stabilization $P^-$ and $P_0^-$ are connected by a $G_+$-symmetric path, so Proposition~\ref{prop:flat_hamiltonian} [Eq.~\eqref{eq:polar_parallel_X}] yields a $G_+$-commuting unitary $U_+$ with $P^- = U_+ P_0^- U_+^\dag$.
Setting $W_- := U_+ P_0^-$, the unitary $V = \hat\gamma_0 W_- \hat\gamma_0^{-1} + W_- \in \mathrm{fGU}_G^{d+1}$ of Sec.~\ref{subsec:triality_anomaly} satisfies $V H_0 V^\dag = \sgn H$, which proves $\ker f_c = \im\pi$ and, together with Theorems~\ref{thm:rigorous_3term} and \ref{thm:rigorous_SSH}, completes the proof of the long exact sequence~\eqref{eq:5term_exact}.

\section{Discussion}
\label{sec:conclusion}

Building on the free-fermion long exact sequence~\eqref{eq:5term_exact} and the real-space formulation of Sec.~\ref{sec:rigorous}, we outline several directions for future work.

A first problem is to determine the natural homomorphism from the free-fermion exact sequence~\eqref{eq:5term_exact} to the corresponding exact sequence for interacting fermionic QCAs and invertible phases~\cite{Shirley2025,CzajkaGeikoThorngren2025,ChavdaKobayashi2026,JonesSopenkoThorngren2026}.
Some free-fermion constraints, such as enforced invertible phases with half-integer shifts of the chiral central charge $c_- \in \Z + 1/2$~\cite{KobayashiInamuraShiozaki2026}, persist under interactions.
At the same time, interactions modify both the classification and the dynamical consequences: free-fermion $\Z$ classifications can collapse to finite cyclic groups~\cite{FidkowskiKitaev2010}, and non-Gaussian interactions can evade the spectral-flow obstruction ($\im\pi = \ker f_c^{d+1} = 0$) under non-onsite $U(1)^F$ symmetry (cf.~Ref.~\cite{Metlitski2019}).
Computing the kernel and image of this homomorphism will separate free-fermion constraints from genuinely many-body anomalies.

A second direction is extending our framework to crystalline and magnetic translation symmetries that permute spatial sites.
Generalizing the real-space formulation of Sec.~\ref{sec:rigorous} from finite internal groups $G$ to space groups could unify conventional gapless-enforcing LSM theorems~\cite{LiebSchultzMattis1961,Oshikawa2000,Hastings2004,Parameswaran2013,WatanabePoVishwanathZaletel2015,PoWatanabeJianZaletel2017,ShiozakiXiongGomi2023,ElseThorngren2020,YaoKobayashi2026} with LSM-type constraints enforcing symmetry-protected topological or invertible phases~\cite{PoWatanabeZaletelVishwanath2016,Lu2017,LuRanOshikawa2020,ShiozakiXiongGomi2023,ElseThorngren2020,JiangChengQiLu2021,YaoKobayashi2026,ChavdaKobayashi2026,KobayashiInamuraShiozaki2026,Shiozaki2026}.
However, space groups with translations are infinite discrete groups, so finite-group averaging (Proposition~\ref{prop:finite_G_homotopy}) and the embedding into the group algebra $\C[G]$ (Sec.~\ref{subsec:rigorous_anomaly_iso}) do not apply directly.
Formulating local reference representations on Wyckoff positions in place of onsite representations, together with their quotient structure under site-permuting actions, remains an open problem.

A third direction is investigating the dynamical consequences of non-onsite symmetries in lattice gauge theories coupled to matter.
In the presence of dynamical gauge fields, link-dependent non-onsite matter charges generally fail to commute with electric-field terms~\cite{CreutzHorvathNeuberger2002,HayataNakayamaYamamoto2023}, while lattice anomalies obstruct gauging or require nonlocal canonical transformations to relocalize the symmetry~\cite{Seifnashri2024,Shirley2025,Su2026}.
Moreover, Gauss's law and flux conservation give rise to higher-form symmetries whose onsiteability is itself nontrivial~\cite{FengChenHsinKobayashi2026}.
Determining what low-energy and ground-state constraints non-onsite symmetries impose on gauge theories with dynamical matter and gauge fields remains an important open problem.

\begin{acknowledgments}
\label{sec:acknowledgments}
The author thanks Kansei~Inamura, Ryohei~Kobayashi, and Kenji~Shimomura for helpful discussions.
In this study, Gemini (4 Carbon) was used under the author's direction to assist with theoretical discussions, organizing and verifying formulations, mathematical proofs, literature surveys, drafting and polishing the manuscript, and creating verification code and figures.
The author bears full responsibility for the content and conclusions of this paper.
This work was supported by JSPS KAKENHI Grant Nos.~JP22H05118, JP26H01305, and JP26K00629.
\end{acknowledgments}

\makeatletter
\def\b@REVTEX42Control{}
\makeatother
\nocite{REVTEX42Control}
\bibliographystyle{apsrev4-2}
\bibliography{refs}
\end{document}